\documentclass[11pt,onecolumn]{IEEEtran}
\usepackage[utf8]{inputenc}
\usepackage[T1]{fontenc}
\usepackage{amsmath,amssymb,amsthm}
\usepackage[noadjust]{cite}
\usepackage{booktabs,array}
\usepackage{microtype}
\usepackage{needspace}
\usepackage[colorlinks=true,allcolors=blue]{hyperref}
\usepackage[capitalise,noabbrev,nameinlink]{cleveref}

\newtheoremstyle{mainthm}{}{}{\itshape}{}{\bfseries}{.}{5pt plus 1pt minus 1pt}
  {\thmname{\hyperlink{proof.#2}{\textcolor{black}{#1\thmnumber{ #2}}}}%
   \thmnote{ \normalfont(#3)}}
\theoremstyle{mainthm}
\newtheorem{theorem}{Theorem}
\theoremstyle{plain}
\newcommand{\prooftarget}[1]{%
  \ifcsname r@#1\endcsname
    \MakeLinkTarget*{proof.\getrefnumber{#1}}%
  \fi}

\newtheorem{lemma}{Lemma}
\newtheorem{remark}{Remark}
\newtheorem{proposition}{Proposition}
\newtheorem{corollary}{Corollary}

\newcommand{\F}{\mathbb{F}}
\DeclareMathOperator{\wt}{wt}
\DeclareMathOperator{\supp}{supp}
\DeclareMathOperator{\ord}{ord}

\newcommand{\id}{\mathrm{id}}
\newcommand{\step}[1]{\par\smallskip\noindent\emph{#1.}\enspace\ignorespaces}
\hypersetup{pdfsubject={Cyclic Singleton-optimal locally repairable codes, v61},pdfauthor={Weijun Fang and Hao Zhang},pdftitle={How Long Can Cyclic Singleton-Optimal Locally Repairable Codes Be?},bookmarksnumbered,bookmarksdepth=4}
\begin{document}

\title{How Long Can Cyclic Singleton-Optimal\\ Locally Repairable Codes Be?}
\author{Weijun~Fang and Hao~Zhang%
\thanks{Weijun Fang is with the State Key Laboratory of Cryptography and Digital Economy Security, Shandong University, Qingdao, 266237, China, the Key Laboratory of Cryptologic Technology and Information Security, Ministry of Education, Shandong University, Qingdao, 266237, China, and the School of Cyber Science and Technology, Shandong University, Qingdao, 266237, China (e-mail: fwj@sdu.edu.cn).}%
\thanks{Hao Zhang is with the School of Mathematics and Shing-Tung Yau Center,
Southeast University, Nanjing 211189, China
(e-mail: hzhang21@seu.edu.cn).}
\thanks{This work was supported in part by the National Key Research and Development Program of China under Grant No. 2022YFA1004900 and in part by the National Natural Science Foundation of China under Grant No. 62571301. \textit{(Corresponding author: Hao Zhang.)}}}
\maketitle

\begin{abstract}
	The maximum length of Singleton-optimal locally repairable
	codes (LRCs) has been extensively studied. Much less is known
	about how cyclicity restricts the code length \(n\).
	In this paper, we initiate a systematic study of the maximum
	length of \(q\)-ary cyclic Singleton-optimal LRCs with minimum
	distance \(d\ge5\), locality \(r\ge2\), and a cyclically invariant
	partition of the coordinates into repair groups of size \(r+1\).
	We first establish a structural connection between these
	codes and constacyclic maximum distance separable codes.
	Using this connection, we derive divisibility conditions
	and upper bounds on \(n\) for general \(d\) and \(r\).
	We prove that \(\gcd(n,q)=1\) unless \((d,r)=(6,2)\).
	Moreover, if \(r\ge4\) or \(r+1\nmid d\), then
	\(\ord_n(q)=\ord_{r+1}(q)\).
	Consequently, \(n\mid q^e-1\), where \(e\) is the common
	multiplicative order. If, in addition, \(d\ge r+3\), we
	obtain the refined bound \(n=O_r(q^{\varphi(e)})\),
	where \(\varphi\) is Euler's totient function.
	For odd \(r\), we establish a linear upper bound in \(q\)
	for every fixed \(d\), except possibly when
	\((d,r)=(8,3)\) and \(q\equiv3\pmod4\).
	If \(d\) is also odd, then \(n\mid q-1\).
	For \(r\ge4\) and \(d\not\equiv1\pmod{r+1}\), we show that
	the maximum length is \(q-1\) whenever \(r+1\mid q-1\)
	and \(q\ge d+r\). For fixed \(d\) and \(r\) with
	\(5\le d\le r+1\), cyclicity thus reduces the maximum
	length from superlinear to linear in \(q\) over these fields.
	Finally, for \(d\in\{5,6\}\), we characterize the localities
	that admit superlinear lengths. For every such pair \((d,r)\),
	we construct an infinite family with \(n=\Theta(q^2)\)
	over extensions of a fixed prime field.
	When \(r=6\), our constructions attain the maximum possible
	length over infinitely many fields for each of the two distances.
	To the best of our knowledge, we present the first infinite
	families of cyclic Singleton-optimal LRCs of quadratic length
	in \(q\) with fixed \(d\ge5\) and \(r\ge2\).
\end{abstract}


\section{Introduction}

Locally repairable codes (LRCs) allow a failed node in a distributed
storage system to be repaired by accessing only a few other nodes.
Let \(C\) be an \([n,k,d]_q\) linear code. A symbol \(c_i\) can
be recovered from at most \(r\) other symbols if there is a set
\(R\) of at most \(r+1\) coordinates containing \(i\) and there
are coefficients \(a_j\in\F_q\) such that
\[
 c_i=\sum_{j\in R\setminus\{i\}}a_jc_j
 \qquad\text{for every }(c_0,c_1,\ldots,c_{n-1})\in C.
\]
We call \(R\) a repair group for \(c_i\). The locality of \(C\)
is the smallest \(r\) for which every symbol can be recovered in
this way. We refer to \(C\) as an \((n,k,d;r)_q\)-LRC.

By the Singleton-type bound of Gopalan et al.\ \cite{Gopalan12},
any \((n,k,d;r)_q\)-LRC satisfies
\begin{equation}\label{eq:singleton}
 d\le n-k-\lceil k/r\rceil+2 .
\end{equation}
An LRC is called \emph{Singleton-optimal} if equality holds
in \eqref{eq:singleton}. The classical MDS conjecture suggests
a related question for Singleton-optimal LRCs. For fixed \(d\)
and \(r\), how long can a Singleton-optimal LRC over \(\F_q\) be?

\subsection{Related Work}

For \(d\in\{3,4\}\) and \(r\ge d-1\), Luo et al.\
\cite{LXY19} constructed arbitrarily long cyclic Singleton-optimal
LRCs over any fixed field \(\F_q\) with \(r+1\mid q-1\).
For the same \(d\) and \(r\), Guruswami et al.\
\cite[Theorem~15]{GXY19} proved that if cyclicity is not required,
then arbitrarily long Singleton-optimal LRCs exist over \(\F_q\)
whenever \(q\ge r+1\). For \(d\ge5\), they proved that the
length is bounded in terms of \(q\), \(d\), and \(r\).
Their bounds for fixed \(d\) and \(r\) are
\[
n=\begin{cases}
	O(q^{3-4/(d-1)}),& d\equiv1\pmod4,\\
	O(q^3),& d\equiv2\text{ or }3\pmod4,\\
	O(q^{3+4/(d-4)}),& d\equiv0\pmod4.
\end{cases}
\]
In particular, \(n=O_r(q^2)\) for \(d=5\) and \(n=O_r(q^3)\)
for \(d\in\{6,7\}\).
For \(d\ge6\) and \(r+1\mid n\), Xing and Yuan
\cite[Theorem~24]{XY19} obtained \(n=O_{d,r}(q^3)\),
improving the preceding bound when \(4\mid d\).
They sharpened this to \(n=O_{d,r}(q^2)\) when
\(d\bmod(r+1)\in\{2,3,4,5\}\).
The lower thresholds on \(n\) in these results depend only on
\(d\) and \(r\) and hence do not affect the asymptotic bounds.
For two further residue classes of \(d\) modulo \(r+1\),
Liu et al.\ \cite{LWXY24} proved \(n=O_{d,r}(q^{5/2})\)
under the conditions in rows~3 and~4 of Table~\ref{tab:main}.

Tamo and Barg \cite{TamoBarg14} constructed Singleton-optimal
LRCs of length up to \(q\) as subcodes of Reed--Solomon codes.
Using automorphisms of
rational function fields, Jin et al.\ \cite{JMX20}
attained length \(q+1\) when \(r+1\mid q+1\).
For certain square prime powers \(q\) and localities \(r\),
Li et al.\ \cite{LMX19} constructed Singleton-optimal LRCs
of length up to \(q+2\sqrt q\) via elliptic curves.
Ma and Xing \cite{MX23} extended this approach to a wider
range of localities.

For \(5\le d\le r+1\), the length can grow superlinearly
in \(q\). Guruswami et al.\ \cite{GXY19} constructed
Singleton-optimal LRCs with disjoint repair groups and length
\[
n=\Omega_{d,r}\bigl(q^{1+1/\lfloor(d-3)/2\rfloor}\bigr).
\]
For \(d\in\{5,6\}\) and \(r\ge d-1\), the exponent is \(2\).
Thus \(n=\Omega_r(q^2)\), matching the order of their upper
bound for \(d=5\).
Using binary constant-weight codes, Jin \cite{Jin19} obtained
explicit constructions of quadratic length for \(d=5\)
in arbitrary characteristic and for \(d=6\) in
characteristic two. Xing and Yuan \cite{XY19} showed that
quadratic lengths are also attainable for \(d=6\) in odd
characteristic. Using techniques from extremal hypergraph
theory, they further constructed Singleton-optimal LRCs of
length \(n=q^{2-o(1)}\)
for \(d\in\{7,8\}\) and \(r\ge d-1\).
In an \((r,\delta)\)-LRC, every coordinate lies in a set of
at most \(r+\delta-1\) coordinates on which the punctured code
has minimum distance at least \(\delta\) \cite{CMST20}.
The case \(\delta=2\) corresponds to ordinary locality.
Ma et al.\
\cite[Proposition~IV.2 and Theorem~IV.3]{MQW26} used Kummer
extensions to construct optimal \((r,\delta)\)-LRCs of
quadratic length with \(r\) fixed and \(\delta=\Theta(q)\).

For Singleton-optimal LRCs with \(d=6\) and disjoint repair
groups, Chen et al.\ \cite[Theorem~9(ii)]{CFXHF21} and Fang et
al.\ \cite[Theorem~5]{FTFCX24} proved that \(n=O(q^{3/2})\) for
\(r=2\) and \(r=3\), respectively.
For \(r=3\), Xiong and Lu \cite{XL26} constructed such LRCs
with \(n\ge2q-6\) for every \(q\ge7\).
Using the geometric characterization in \cite[Theorem~6]{FTFCX24},
Ihringer and Zhou \cite{IZ26} constructed families with
\(n/q\to\infty\) for the same \(d\) and \(r\).

Much less is known about the maximum length of cyclic
Singleton-optimal LRCs. In most early constructions,
\(n\) divides \(q-1\) or \(q+1\).
For \(n\mid q-1\), Tamo et al.\ \cite{TBGC16}
characterized a class of cyclic Singleton-optimal LRCs in
terms of their zeros. Chen et al.\ \cite{CXHF18} and
Qiu et al.\ \cite{QZF21} constructed optimal cyclic
\((r,\delta)\)-LRCs for \(n\mid q-1\) or \(n\mid q+1\),
and Chen et al.\ \cite{CFXF19} used constacyclic codes
to construct further classes of optimal \((r,\delta)\)-LRCs.
Longer cyclic codes are known for small minimum distances.
Fang and Fu \cite{FF20} and Tian and Zhu \cite{TZ22} constructed
families of optimal cyclic \((r,\delta)\)-LRCs of unbounded length
with \(d\le2\delta\). For these families, \(d\le4\) when
\(\delta=2\).
Qian and Zhang \cite{QZ20} constructed optimal cyclic
\((r,\delta)\)-LRCs of length \(2(q+1)\) with
\(r+\delta-1\) equal to \(q+1\) or \((q+1)/2\).
Thus \(r\) grows with \(q\) for fixed \(\delta\).
Mesnager et al.\ \cite{MZZ26} used cyclic codes to construct
\((r,\delta)\)-LRCs whose lengths are multiples of \(q+1\).
For cyclic LRCs of small locality with lengths divisible by
\(q+1\) or \(q-1\), see \cite{ZK26}.

To the best of our knowledge, the first infinite families of
\(q\)-ary cyclic Singleton-optimal LRCs with disjoint repair groups,
\(n>q+1\), \(d\ge5\) and \(r\ge2\) were constructed by
Fang et al.\ \cite[Theorems~1 and~2]{FFCX23}.
Their two families have \(d=6\), \(r=2\), and lengths
\[
n=\begin{cases}
	3(q+1),& q=4^s\text{ with }s\ge1,\\[2pt]
	\dfrac{3(q+1)}{2},& q\equiv1\pmod{12}.
\end{cases}
\]
Both lengths exceed \(q+1\) but grow only linearly in \(q\).
It is natural to ask whether these lengths are the largest
possible for the respective values of \(q\) and whether
cyclicity permits superlinear growth in \(q\).
More generally, we consider the following three questions
concerning \(q\)-ary Singleton-optimal LRCs with minimum distance
\(d\ge5\), locality \(r\ge2\), and the repair groups specified
in \eqref{eq:groups} below.

\smallskip\noindent
\emph{Question 1.} What restrictions does cyclicity impose
on the code length \(n\) for given \(q\), \(d\), and \(r\)?

\smallskip\noindent
\emph{Question 2.} For which triples \((q,d,r)\) can we
determine the exact maximum length of a cyclic
Singleton-optimal LRC?

\smallskip\noindent
\emph{Question 3.} For which fixed pairs \((d,r)\) do there
exist cyclic Singleton-optimal LRCs with \(n/q\to\infty\)
along a sequence of prime powers \(q\to\infty\)?

\subsection{Main Results}\label{sec:main-results}

Throughout, \(d\ge5\) and \(r\ge2\). We assume that the
\(n=(r+1)\ell\) coordinates of a cyclic Singleton-optimal
LRC \(C\) are partitioned into the repair groups
\begin{equation}\label{eq:groups}
 R_i=i+\langle\ell\rangle
 =\{i,i+\ell,\ldots,i+r\ell\},\qquad 0\le i<\ell,
\end{equation}
where each \(R_i\) is the support of a codeword of \(C^\perp\).
Write \(k=ur+v\) with \(1\le v\le r\).
For fixed \(q,d,r\), let \(N_{\rm cyc}\) denote the maximum
length of such a code whenever one exists.

This partition is automatic when \(n>r(2r+1)+d-1\).
Indeed, if \(u\ge2(r-v+1)\), Cai and Schwartz
\cite[Theorem~7 and Corollary~6]{CS23} show that the sets
in \eqref{eq:groups} form a partition into repair groups.
Otherwise, \(u\le2r-2v+1\), so by \eqref{eq:singleton},
\[
 n=(r+1)u+v+d-1
 \le (r+1)(2r-2v+1)+v+d-1
 \le r(2r+1)+d-1.
\]

We summarize our main results as follows.

\subsubsection{Structure of cyclic Singleton-optimal LRCs}

Suppose that \(\gcd(q,r+1)=1\).
We prove that exactly one of the \(r+1\) constacyclic
components of \(C\) is zero and that the remaining \(r\)
are maximum distance separable (MDS) codes of length \(\ell\)
over their respective fields. Of these, \(v\) have dimension
\(u+1\) and \(r-v\) have dimension \(u\)
(see \cref{prop:components}(i)).

Under the same assumption, we shorten \(C\) to the union of
any \(\ell-u\) repair groups and project onto one of them.
We show that the resulting cyclic \([r+1,v,r-v+2]_q\) MDS code
is independent of both choices. The roots of its check polynomial
index precisely the \(v\) constacyclic components of dimension
\(u+1\) (see \cref{prop:components}(ii)).

We also prove that \(\gcd(n,q)=1\) unless \((d,r)=(6,2)\)
(see \cref{prop:char}).

\subsubsection{Divisibility conditions and upper bounds}

Suppose that \(r\ge4\) or \(r+1\nmid d\), and let
\(e=\ord_{r+1}(q)\).
We prove that \(\ord_n(q)=e\) and hence \(n\mid q^e-1\).
If, in addition, \(d\ge r+3\), then
\(n/g\mid\Phi_e(q)\) for some divisor \(g\le r\) of \(n\),
where \(\Phi_e\) is the \(e\)th cyclotomic polynomial.
Consequently, \(n=O_r(q^{\varphi(e)})\), where \(\varphi\)
is Euler's totient function (see \cref{thm:general}).
We further derive linear and quadratic upper bounds for
several residue classes of \(d\) modulo \(r+1\)
(see \cref{cor:linear,cor:quadratic}).

For odd \(r\ge3\), we establish a linear upper bound on \(n\)
in \(q\) for every fixed \(d\), except possibly when
\((d,r)=(8,3)\) and \(q\equiv3\pmod4\).
If \(d\) is also odd, then \(n\mid q-1\)
(see \cref{thm:odd-length}).

For even \(r\ge6\), we prove \(n=O_r(q^2)\) for \(d=5\)
and \(n=O_r(q^{5/2})\) for \(d=6\) (see \cref{thm:small}(ii)
and~(iii)). Table~\ref{tab:main} compares our bounds with
those for general Singleton-optimal LRCs and specifies when
our bound for \(d=6\) is also quadratic.

\begin{table}[!htb]
	\centering\small
	\caption{Selected upper bounds on the length of Singleton-optimal
		LRCs with disjoint repair groups of size \(r+1\)}
	\label{tab:main}
	\renewcommand{\arraystretch}{1.04}
	\setlength{\tabcolsep}{4pt}
	\begin{tabular*}{\linewidth}{@{\extracolsep{\fill}}llcc@{}}
		\toprule
		Distance & Additional conditions & General LRCs
		& Cyclic LRCs (this paper)\\
		\midrule
		\(d\equiv3\pmod{r+1}\)
		& \(r\ge4\) and \(d\ge r+3\)
		& \(O(q^2)\)~\cite{XY19}
		& \(q-1\)~(\cref{cor:linear}(i))\\
		\(d\equiv4\pmod{r+1}\)
		& \(r\ge4\) and \(d\ge r+3\)
		& \(O(q^2)\)~\cite{XY19}
		& \(2(q+1)\)~(\cref{cor:linear}(ii))\\
		\(d\equiv6\pmod{r+1}\)
		& \(r\ge8\) and \(d\ge r+3\)
		& \(O(q^{5/2})\)~\cite{LWXY24}
		& \(q^2+1\)~(\cref{cor:quadratic}(i))\\
		\(d\equiv8\pmod{r+1}\)
		& \(r\ge8\) and \(d\ge r+3\)
		& \(O(q^{5/2})\)~\cite{LWXY24}
		& \(3(q^2+q+1)\)~(\cref{cor:quadratic}(ii))\\
		\midrule
		odd \(d\ge7\)
		& odd \(r\)
		& \(O(q^3)\)~\cite{XY19}
		& \(q-1\)~(\cref{thm:odd-length})\\
		\(d\equiv2\pmod4\)
		& odd \(r\) and \(d\ge10\)
		& \(O(q^3)\)~\cite{XY19}
		& \(2q+d-4\)~(\cref{thm:odd-length})\\
		\(4\mid d\)
		& odd \(r\) and \(d\ge8\)
		& \(O(q^3)\)~\cite{XY19}
		& \((d/2)(q+1)\)~(\cref{thm:odd-length})\textsuperscript{*}\\
		\midrule
		\(d=5\)
		& \(r\ge4\) and \(s\not\equiv1\pmod3\) for some \(s\)
		& \(O(q^2)\)~\cite{GXY19}
		& \(q-1\)~(\cref{thm:small}(i))\\
		& \(r\ge6\) and \(s\equiv1\pmod3\) for every \(s\)
		& \(O(q^2)\)~\cite{GXY19}
		& \((q^2+q+1)/7\)~(\cref{thm:small}(ii))\\
		\addlinespace[2.5pt]
		\(d=6\)
		& \(r=2\)
		& \(O(q^{3/2})\)~\cite{CFXHF21}
		& \(3(q+1)\)~(\cref{cor:basefield}(ii))\\
		& \(r=3\)
		& \(O(q^{3/2})\)~\cite{FTFCX24}
		& \(2(q+1)\)~(\cref{thm:odd-length})\\
		& odd \(r\ge5\)
		& \(O(q^3)\)~\cite{GXY19}
		& \(2(q+1)\)~(\cref{thm:odd-length})\\
		& even \(r\ge6\) with \(r+1\nmid q^2+1\)
		& \(O(q^3)\)~\cite{GXY19}
		& \(2(q^2-1)/r\)~(\cref{thm:small}(iii))\\
		& even \(r\ge6\) with \(r+1\mid q^2+1\)
		& \(O(q^3)\)~\cite{GXY19}
		& \(O(q^{5/2})\)~(\cref{thm:small}(iii))\\
		\addlinespace[2.5pt]
		\(d=7\)
		& \(r\ge6\) and \(s\not\equiv1\pmod5\) for some \(s\)
		& \(O(q^3)\)~\cite{GXY19}
		& \(q-1\)~(\cref{thm:small}(i))\\
		\bottomrule
	\end{tabular*}
	\par\smallskip
	\parbox{\linewidth}{\footnotesize
		Here \(d\) and \(r\) are fixed, and \(s\) ranges over the prime
		divisors of \(r+1\). The cyclic LRCs have the repair groups
		in \eqref{eq:groups}.\par
		In rows~3 and~4, the bounds for general LRCs follow from
		\cite[Theorem~4.7]{LWXY24} with \((t,i)=(2,2)\) and \((2,0)\),
		respectively. The condition \(t\le r/4\) requires \(r\ge8\).
		The cyclic bounds hold under the hypotheses of
		\cref{cor:quadratic} without this restriction.\par
		\textsuperscript{*}\,The only case excluded from this bound is
		\((d,r)=(8,3)\) with \(q\equiv3\pmod4\).}
\end{table}

\subsubsection{Exact results on code lengths}

Suppose that \(r+1\mid q-1\), \(d\not\equiv1\pmod{r+1}\),
and either \(r\ge4\) or \(r+1\nmid d\).
We prove that \(n\) is attainable if and only if
\[
r+1\mid n\mid q-1 \qquad\text{and}\qquad n\ge d+r-1.
\]
In particular, \(N_{\rm cyc}=q-1\) whenever \(q\ge d+r\)
(see \cref{thm:split}).
For fixed \(d,r\) with \(5\le d\le r+1\), cyclicity thus
reduces the maximum length from superlinear to linear in
\(q\) over these fields (see \eqref{eq:gap}).

Suppose that \(e=2\), \(d\ge r+3\), and
\(d\bmod(r+1)\notin\{0,1\}\).
For even \(d\), assume also that \(q\not\equiv3\pmod4\).
We prove that \(N_{\rm cyc}\), whenever defined, is \(q+1\)
for even \(d\) and the largest odd divisor of \(q+1\)
for odd \(d\) (see \cref{thm:quad}).

For \(r=2\), we characterize all attainable lengths over
every finite field for \(d=5\) and \(d=6\)
(see \cref{prop:char,thm:split,thm:quad,prop:six-two}).
For \(d=6\), the two families of Fang et al.\
\cite[Theorems~1 and~2]{FFCX23} attain the maximum over
their respective fields except for primes
\(q\equiv1\pmod{12}\). For these primes, we attain
\(N_{\rm cyc}=3q\) using repeated-root codes.

For \(d=6\) and odd \(r\ge3\), we prove that either
\(n\mid q-1\) or \(n\mid2(q+1)\).
For each such \(r\), we attain the upper bound \(2(q+1)\)
over infinitely many prime fields
(see \cref{thm:odd-length,thm:odd}).
For \(r=3\), cyclicity thus rules out the superlinear
growth achieved by Ihringer and Zhou \cite{IZ26}
for general Singleton-optimal LRCs.

For \(d\in\{5,7\}\) and \(r\ge d-1\), we combine
\cref{thm:small}(i) with \cref{thm:split} to determine all
possible lengths when \(r+1\) has a prime divisor
\(s\not\equiv1\pmod{d-2}\).

\subsubsection{Superlinear code lengths for \(d=5\) and \(d=6\)}

For \(d\in\{5,6\}\), we characterize the localities \(r\) for
which there exist families of cyclic Singleton-optimal LRCs with
\(n/q\to\infty\) as \(q\to\infty\) (see \cref{thm:allfive}).
For \(d=5\), this is possible if and only if every prime divisor
of \(r+1\) is congruent to \(1\) modulo \(3\). For \(d=6\),
it is possible if and only if \(r\) is even and at least \(6\).

For every such pair \((d,r)\), we construct an infinite family
of length \(\Theta(q^2)\) in fixed characteristic. We multiply
\(X^\ell-1\) by one irreducible cubic for \(d=5\) or by two
irreducible quadratics for \(d=6\). We then reduce the distance
tests for infinitely many extensions to a computation over
a fixed finite field.

To the best of our knowledge, these are the first infinite
families of cyclic Singleton-optimal LRCs of quadratic length
in \(q\) with fixed \(d\ge5\) and \(r\ge2\).
For \(r=6\), we attain the quadratic bounds in
\cref{thm:small}(ii) and~(iii).
The maximum length is \((q^2+q+1)/7\) for \(d=5\) over infinitely
many extensions of \(\F_{263}\) and \((q^2-1)/3\) for \(d=6\)
over infinitely many extensions of \(\F_{13}\) (see \cref{cor:sharp}).

\step{Organization of the paper}
Section~\ref{sec:structure} describes the structure of cyclic
Singleton-optimal LRCs. Section~\ref{sec:upper} derives general upper bounds on the
code length and determines the maximum length in several cases.
Section~\ref{sec:small} sharpens these bounds for \(5\le d\le7\)
and identifies all attainable lengths for certain localities.
Section~\ref{sec:classification} characterizes the localities that
admit superlinear lengths for \(d=5\) and \(d=6\) and constructs
families of quadratic length.
Section~\ref{sec:conclusion} concludes with open questions.

\section{Structure of Cyclic Singleton-Optimal LRCs}\label{sec:structure}
Throughout this paper, unless otherwise stated, we assume that
\(C\) is a cyclic Singleton-optimal \((n,k,d;r)_q\)-LRC with
the repair groups given in \eqref{eq:groups}.
In this section, we establish several structural properties
of \(C\) through shortening and constacyclic decomposition.

\subsection{Local Parity Checks and Shortening on Repair Groups}\label{sec:checks}

Let \(p\) be the characteristic of \(\F_q\). We identify
\(z\in\F_q^n\) with \(z(X)=\sum_{j=0}^{n-1}z_jX^j\) modulo
\(X^n-1\) and write \(\supp(z)\) and \(\wt(z)\) for its support
and Hamming weight, respectively. Multiplication by \(X\)
induces the cyclic shift \((\tau z)_j=z_{j-1}\), with indices
in \(\mathbb Z_n\). Let \(\rho_i(z)=(z_i,z_{i+\ell},\ldots,z_{i+r\ell})\)
be the restriction to \(R_i\). Then \(\Gamma=\tau^\ell\)
preserves each \(R_i\) and shifts \(\rho_i(z)\) cyclically
one place to the right.

For each \(i\), choose a parity check with support \(R_i\)
and normalize its coefficient at \(i\) to \(1\).
Let \(A\) be the space of words satisfying these local checks,
and put \(U_i=\{z\in A:\supp(z)\subseteq R_i\}\).
Each \(U_i\) has dimension \(r\), since its \(r+1\) coordinates
satisfy one nonzero linear equation. As the groups are disjoint,
\(A=\bigoplus_{i=0}^{\ell-1}U_i\) and \(\dim A=r\ell\).
The local checks belong to \(C^\perp\), so \(C\subseteq A\).
For \(z\in A\), we call the coset \(z+C\) its syndrome in
\(A/C\). Put \(h=\dim(A/C)=r\ell-k=n-k-\ell\).

Write \(h=ar+b\) with \(0\le b<r\). Then \(k=r(\ell-a)-b\)
and \(\lceil k/r\rceil=\ell-a\). By Singleton optimality,
we obtain
\begin{equation}\label{eq:h}
	d-2=n-k-\lceil k/r\rceil=h+a=a(r+1)+b.
\end{equation}
In particular, \(d\not\equiv1\pmod{r+1}\).
Comparing \(k=r(\ell-a)-b\) with \(k=ur+v\), we have
\(u=\ell-a-1\) and \(v=r-b\).
Since \(d\ge2\), each symbol can be recovered from
an information set of size \(k\) excluding its own coordinate.
Thus \(r\le k\) and \(h=r\ell-k\le r(\ell-1)\).

Recall that \(d(C^\perp)=r+1\) for a cyclic code \(C\)
of locality \(r\). Indeed, since \(C^\perp\) is cyclic,
the shifts of a minimum-weight codeword of \(C^\perp\)
cover all coordinates, so \(r\le d(C^\perp)-1\).
Conversely, each local parity check has weight \(r+1\),
so \(d(C^\perp)\le r+1\).

We next determine the normalized local parity checks and
construct a basis of each \(U_i\) consisting of words of weight two.
For the local codes under the dimension condition in
Section~\ref{sec:main-results}, see also \cite[Corollary~7]{CS23}.

\begin{lemma}\label{lem:local-check}
	\pdfbookmark[3]{Lemma \thelemma. Local parity checks}{nav-lem:local-check}
	The following hold.
	\begin{enumerate}
		\setlength{\itemsep}{2pt}
		\item[(i)] Each \(R_i\) supports a unique normalized parity
		check. In the order specified by \(\rho_i\), its coefficients
		are \((1,\lambda,\ldots,\lambda^r)\), where
		\(\lambda\in\F_q^*\) is independent of \(i\) and satisfies
		\(\lambda^{r+1}=1\).
		
		\item[(ii)] For \(w_i=X^i(X^\ell-\lambda)\), the vectors
		\(w_i,\Gamma w_i,\ldots,\Gamma^{r-1}w_i\) form a basis
		of \(U_i\).
	\end{enumerate}
\end{lemma}

\begin{proof}
	\emph{(i)}
	If two distinct normalized parity checks had support \(R_i\),
	their difference would be a nonzero codeword of \(C^\perp\)
	of weight at most \(r\), contradicting \(d(C^\perp)=r+1\).
	
	Write the coefficients of the normalized parity check on
	\(R_0\) as \((1,s_1,\ldots,s_r)\), where \(s_j\in\F_q^*\)
	for \(1\le j\le r\).
	Since \(\Gamma^{-1}\) preserves both \(C^\perp\) and \(R_0\),
	it maps this check to one with coefficients
	\((s_1,\ldots,s_r,1)\).
	By uniqueness,
	\[
	(s_1,\ldots,s_r,1)=s_1(1,s_1,\ldots,s_r).
	\]
	Setting \(\lambda=s_1\), we obtain \(s_j=\lambda^j\)
	for \(1\le j\le r\) and \(\lambda^{r+1}=1\).
	The shift \(\tau^i\) maps the normalized parity check on
	\(R_0\) to that on \(R_i\) with the same ordered coefficients.
	Thus \(\lambda\) is independent of \(i\).
	
	\emph{(ii)}
	For \(0\le j<r\), we have
	\[
	\Gamma^j w_i=X^{i+(j+1)\ell}-\lambda X^{i+j\ell}.
	\]
	This word is supported on \(R_i\) and satisfies the local
	parity check in part~(i), since
	\(\lambda^{j+1}-\lambda\cdot\lambda^j=0\).
	Hence \(\Gamma^j w_i\in U_i\).
	These \(r\) polynomials have distinct degrees
	\(i+(j+1)\ell<n\) and are therefore linearly independent
	over \(\F_q\).
	Since \(\dim U_i=r\), they form a basis of \(U_i\).
\end{proof}

We next shorten \(C\) to a union of repair groups.
For \(I\subseteq\{0,\ldots,\ell-1\}\), let
\(A_I=\bigoplus_{i\in I}U_i\) and \(C_I=C\cap A_I\).
By deleting the coordinates outside
\(\bigcup_{i\in I}R_i\), we regard \(C_I\) as a shortened
code of length \((r+1)|I|\).
Set \(\eta=\lceil h/r\rceil\).
Since \(h\le r(\ell-1)\), we have \(\eta<\ell\).
\begin{lemma}\label{lem:shortening}
	\pdfbookmark[3]{Lemma \thelemma. Shortening and projection}{nav-lem:shortening}
	Let \(I\subseteq\{0,\ldots,\ell-1\}\). Then the following hold.
	\begin{enumerate}
		\setlength{\itemsep}{3pt}
		\item[(i)] The dimension of \(C_I\) is given by
		\begin{equation}\label{eq:short-dim}
			\dim C_I=\max\{0,r|I|-h\}.
		\end{equation}
		In particular, if \(|I|=a+1\), then \(C_I\) is an
		\([(a+1)(r+1),r-b,d]_q\) MDS code.
		
		\item[(ii)] We have \(A=C+A_I\) if and only if \(|I|\ge\eta\).
		
		\item[(iii)] If \(|I|=a+1\) and \(i\in I\), then
		\(\rho_i\) maps \(C_I\) isomorphically onto a cyclic
		\([r+1,r-b,b+2]_q\) MDS code.
	\end{enumerate}
\end{lemma}

\begin{proof}
	\emph{(i)}
	Since \(C_I=C\cap A_I\) and \(\dim A_I=r|I|\), we have
	\[
	\dim(C+A_I)=k+r|I|-\dim C_I\le\dim A=r\ell.
	\]
	Thus \(\dim C_I\ge r|I|-h\), with equality if and only if
	\(C+A_I=A\).

	If \(|I|\le a\), then \(r|I|\le h\) and
	\((r+1)|I|\le a(r+1)<d\), so \(C_I=\{0\}\).
	If \(|I|=a+1\), then \(r|I|-h=r-b>0\). Since shortening
	cannot decrease the minimum distance, the Singleton bound
	and \eqref{eq:h} imply
	\[
	r-b\le\dim C_I\le(a+1)(r+1)-d+1=r-b.
	\]
	Thus \(C_I\) is an \([(a+1)(r+1),r-b,d]_q\) MDS code
	(see also \cite[Theorem~1, part~1]{Hao20} for \(k>r\)),
	and \(C+A_I=A\).

	If \(|I|>a+1\), choose \(J\subset I\) with \(|J|=a+1\).
	Then \(A=C+A_J\subseteq C+A_I\subseteq A\), so
	\(\dim C_I=r|I|-h\). This proves \eqref{eq:short-dim}.

	\emph{(ii)}
	By the equality condition in part~(i), \(C+A_I=A\) if and
	only if \(\dim C_I=r|I|-h\). By \eqref{eq:short-dim}, this
	is equivalent to \(r|I|\ge h\), that is,
	\(|I|\ge\lceil h/r\rceil=\eta\).
	
	\emph{(iii)}
	Suppose \(|I|=a+1\) and \(i\in I\). Since \(|R_i|=r+1\ge r-b\),
	we may choose any \(r-b\) coordinates in \(R_i\). Projection
	onto these coordinates is bijective on \(C_I\) by part~(i).
	As it factors through \(\rho_i\), the map \(\rho_i\) is injective
	on \(C_I\). Its image has dimension \(r-b\), and any \(r-b\)
	coordinates of the image form an information set.
	Thus \(\rho_i(C_I)\) is an \([r+1,r-b,b+2]_q\) MDS code.
	It is cyclic because \(\Gamma\) preserves \(C_I\) and shifts
	the coordinates of \(R_i\) cyclically.
\end{proof}

\subsection{The Generator Polynomial and Constacyclic Components}\label{sec:roots}

Group the terms of \(z(X)\) according to their repair groups.
Writing \(f_i(Y)=\sum_{j=0}^r z_{i+j\ell}Y^j\), we obtain
\[
 z(X)=\sum_{i=0}^{\ell-1} X^if_i(X^\ell)
 \equiv\sum_{i=0}^{\ell-1} X^if_i(\lambda)\pmod{X^\ell-\lambda}.
\]
By \cref{lem:local-check}(i), \(f_i(\lambda)\) is the local check on
\(R_i\) evaluated at \(z\). Hence \(A\) is the cyclic code
generated by \(X^\ell-\lambda\).
Put 
\[Q_\lambda(Y)=(Y^{r+1}-1)/(Y-\lambda).\]
Since \(C\subseteq A\), its generator \(g_C\) is divisible by
\(X^\ell-\lambda\) and divides
\(X^n-1=(X^\ell-\lambda)Q_\lambda(X^\ell)\).
Thus for some monic
polynomial \(F\) of degree \(n-k-\ell=h\),
\begin{equation}\label{eq:factor}
 g_C(X)=(X^\ell-\lambda)F(X)
 \qquad\text{and}\qquad F(X)\mid Q_\lambda(X^\ell).
\end{equation}
Cancelling \(X^\ell-\lambda\) in \(\F_q[X]\) shows that
\((X^\ell-\lambda)f\) represents a word of \(C\) if and only
if \(F\mid f\), even when \(X^n-1\) has repeated roots.

We next use words of weight two in \(A\) to determine
the order of \(F\).

\begin{lemma}\label{lem:pair-period}
\pdfbookmark[3]{Lemma \thelemma. Syndromes of words of weight two
and the order of F}{nav-lem:pair-period}
The following hold.
\begin{enumerate}
    \setlength{\itemsep}{2pt}
    \item[(i)] Two words of weight two in \(A\) have proportional
    syndromes if and only if their supports coincide.

    \item[(ii)] For every positive integer \(j\) and every
    \(c\in\F_q^*\),
    \begin{equation}\label{eq:order}
      F\mid X^j-c
      \quad\Longleftrightarrow\quad
      n\mid j \text{ and } c=1.
    \end{equation}
    In particular, \(\ord(F)=n\).
\end{enumerate}
\end{lemma}

\begin{proof}
\emph{(i)}
Every word of weight two in \(A\) has nonzero syndrome
since \(d\ge5\).
Let \(u,v\in A\) have weight two.
If \(u+C=c(v+C)\) for some \(c\in\F_q^*\), then
\(u-cv\in C\) has weight at most four, so \(u=cv\).
Conversely, if \(u\) and \(v\) have the same support,
their two nonzero positions lie in one repair group,
since no local check allows a single nonzero entry.
That check determines the ratio of the two entries, so
\(u\) and \(v\) are proportional and hence so are their syndromes.

\emph{(ii)}
Let \(w_0=X^\ell-\lambda\).
By \eqref{eq:factor}, if \(F\mid X^j-c\), then
\(\tau^jw_0-cw_0\in C\), so \(\tau^jw_0+C=c(w_0+C)\).
By part~(i), translation by \(j\) preserves
\(\{0,\ell\}\) in \(\mathbb Z_n\).
Since \(2\ell<n\), it cannot interchange the two positions.
Hence \(n\mid j\), and \(c=1\) since \(w_0+C\ne0\) in \(A/C\).
The converse follows from \(F\mid X^n-1\).
For \(c=1\), the least such \(j\) is \(n\), so \(\ord(F)=n\).
\end{proof}

For each root \(\gamma\) of \(Q_\lambda\), let
\(F_\gamma=\gcd(F,X^\ell-\gamma)\) and let \(D_\gamma\)
be the \(\gamma\)-constacyclic code of length \(\ell\) over
\(\F_q(\gamma)\) generated by \(F_\gamma\).
The following redundancy bound holds even when \(p\mid n\).

\begin{lemma}\label{lem:lift}
\pdfbookmark[3]{Lemma \thelemma. Redundancy of the associated constacyclic codes}{nav-lem:lift}
For every root \(\gamma\) of \(Q_\lambda\), we have
\(\deg F_\gamma\le\eta<\ell\). If \(\deg F_\gamma=\eta\),
then \(D_\gamma\) is MDS.
\end{lemma}

\begin{proof}
Let \(I\) be any \(\eta\)-element subset of
\(\{0,\ldots,\ell-1\}\) and let \(J\) be its complement.
By \cref{lem:shortening}(ii), \(A=C+A_I\).
For each \(j\in J\), we can therefore use the bases in
\cref{lem:local-check}(ii) to choose \(u_i\in\F_q[Y]\) such that
\(w_j-\sum_{i\in I}u_i(\Gamma)w_i\in C\).
Cancelling \(X^\ell-\lambda\) by \eqref{eq:factor}, we obtain
\(F\mid X^j-\sum_{i\in I}X^iu_i(X^\ell)\).
Since \(F_\gamma\) divides both \(F\) and \(X^\ell-\gamma\),
\[
 X^j-\sum_{i\in I}u_i(\gamma)X^i\in D_\gamma.
\]
The projection of \(D_\gamma\) onto \(J\) therefore contains
the standard basis of \(\F_q(\gamma)^J\), so
\(\ell-\deg F_\gamma=\dim D_\gamma\ge\ell-\eta\).
If equality holds, every such \(J\) is an information set,
so \(D_\gamma\) is MDS.
\end{proof}

Suppose now that \(p\nmid(r+1)\). For each \((r+1)\)st root
of unity \(\gamma\), we have \(X^\ell-\gamma\mid X^n-1\).
Hence reduction modulo \(X^\ell-\gamma\) defines a ring
homomorphism
\[
 \pi_\gamma:\F_q[X]/(X^n-1)\longrightarrow
 \F_q(\gamma)[X]/(X^\ell-\gamma).
\]
For \(z\in C\), we have
\(\pi_\gamma(z)=\sum_{i=0}^{\ell-1}X^if_i(\gamma)\).
Identifying this residue with its coefficient vector, we call
\[
 C_\gamma=\pi_\gamma(C)
 =\left\{(f_i(\gamma))_{0\le i<\ell}:z\in C\right\}
\]
the \(\gamma\)-component of \(C\).
These components arise from the standard decomposition
of quasi-cyclic codes \cite{LS01}, with Frobenius conjugates
indexed separately.

By \cref{lem:local-check}(i), \(f_i(\lambda)=0\) for every
\(i\) and \(z\in C\), so \(C_\lambda=\{0\}\).
For \(\gamma\ne\lambda\), the next proposition shows that the
image \(C_\gamma\) coincides with the constacyclic code
\(D_\gamma\) generated by \(F_\gamma\). It also relates the
dimensions of these components to the projections in
\cref{lem:shortening}(iii).

\begin{proposition}\label{prop:components}
	\pdfbookmark[3]{Proposition \theproposition. Constacyclic components and the common projection}{nav-prop:components}
	Suppose \(p\nmid(r+1)\). Then the following hold.
	\begin{enumerate}
		\setlength{\itemsep}{2pt}
		\item[(i)] For each root \(\gamma\) of \(Q_\lambda\), we have
		\(C_\gamma=D_\gamma\). This component is a nonzero
		\([\ell,\ell-j_\gamma,j_\gamma+1]\) MDS code over
		\(\F_q(\gamma)\), where \(j_\gamma=\deg F_\gamma\).
		Exactly \(b\) of these components have redundancy \(a+1\),
		and the remaining \(r-b\) have redundancy \(a\).
		
		\item[(ii)] The projections \(\rho_i(C_I)\) with
		\(|I|=a+1\) and \(i\in I\) all coincide.
		Their common image \(P\) is a cyclic \([r+1,r-b,b+2]_q\)
		MDS code with generator polynomial \((Y-\lambda)G(Y)\)
		and check polynomial \(D(Y)=Q_\lambda(Y)/G(Y)\), where
		\(G\in\F_q[Y]\) is monic of degree \(b\). Moreover,
		\begin{equation}\label{eq:degrees}
			F=\prod_{Q_\lambda(\gamma)=0}F_\gamma
			\qquad\text{and}\qquad
			j_\gamma=
			\begin{cases}
				a,&D(\gamma)=0,\\
				a+1,&G(\gamma)=0.
			\end{cases}
		\end{equation}
	\end{enumerate}
\end{proposition}

\begin{proof}
\emph{(i)}
Fix a root \(\gamma\) of \(Q_\lambda\) and put \(K=\F_q(\gamma)\).
Since \(\pi_\gamma(X^\ell)=\gamma\), the image of \(\pi_\gamma\)
contains \(\F_q[\gamma]=K\). It also contains the class of \(X\),
so \(\pi_\gamma\) is surjective. Thus \(C_\gamma\) is the ideal
generated by \(\pi_\gamma(g_C)\) in \(K[X]/(X^\ell-\gamma)\).

Since \(Y^{r+1}-1\) is square-free, \(\gamma\ne\lambda\).
By \eqref{eq:factor}, \(\pi_\gamma(g_C)=(\gamma-\lambda)\pi_\gamma(F)\),
so \(C_\gamma\) is generated by the residue class of \(F\).
By B\'ezout's identity in \(K[X]\),
\[
 \langle F,X^\ell-\gamma\rangle
 =\langle\gcd(F,X^\ell-\gamma)\rangle
 =\langle F_\gamma\rangle.
\]
Reducing modulo \(X^\ell-\gamma\) yields \(C_\gamma=D_\gamma\).
This code is nonzero since \(j_\gamma\le\eta<\ell\)
by \cref{lem:lift}.

To bound \(d(D_\gamma)\), take \(0\ne x\in D_\gamma\) and
choose \(z\in C\) with \(\pi_\gamma(z)=x\).
Even if \(x_i=f_i(\gamma)=0\), the polynomial \(f_i\) need
not be zero. We therefore construct a word of \(C\) that
vanishes on \(R_i\) exactly when \(x_i=0\).
Let \(M_\gamma\) be the minimal polynomial of \(\gamma\)
over \(\F_q\) and put
\[
 B_\gamma(Y)=\frac{Y^{r+1}-1}{M_\gamma(Y)}\in\F_q[Y]
 \qquad\text{and}\qquad z'=B_\gamma(\Gamma)z.
\]
Since \(C\) is cyclic, \(z'\in C\).
On each \(R_i\), the shift \(\Gamma\) acts as multiplication
by \(Y\) modulo \(Y^{r+1}-1\). Hence
\[
 \begin{aligned}
  \rho_i(z')=0
   &\iff Y^{r+1}-1\mid B_\gamma(Y)f_i(Y)\\
   &\iff M_\gamma(Y)\mid f_i(Y)\\
   &\iff f_i(\gamma)=0
    \iff x_i=0.
 \end{aligned}
\]
Thus \(0\ne z'\in C_I\) for \(I=\supp(x)\).
By \cref{lem:shortening}(i), \(r|I|>h=ar+b\), so
\(\wt(x)=|I|\ge a+1\).

Combining this lower bound with the Singleton bound
and \cref{lem:lift}, we obtain
\[
 a+1\le d(D_\gamma)\le j_\gamma+1\le\eta+1\le a+2.
\]
Hence \(j_\gamma\in\{a,a+1\}\).
If \(j_\gamma=a\), then \(D_\gamma\) meets the Singleton bound.
If \(j_\gamma=a+1\), then \(j_\gamma=\eta\), so \(D_\gamma\)
is MDS by \cref{lem:lift}.

By \eqref{eq:factor}, \(F\mid Q_\lambda(X^\ell)\).
The factors \(X^\ell-\gamma\) of \(Q_\lambda(X^\ell)\) are
pairwise coprime even when \(p\mid\ell\), since any two differ
by a nonzero constant. Thus \(F=\prod_{Q_\lambda(\gamma)=0}F_\gamma\).
Since \(\sum_\gamma j_\gamma=\deg F=ar+b\), exactly \(b\)
of the \(r\) roots satisfy \(j_\gamma=a+1\).

\emph{(ii)}
Fix \(I\) with \(|I|=a+1\) and \(i\in I\).
By \cref{lem:shortening}(iii), \(\rho_i(C_I)\) is a cyclic
\([r+1,r-b,b+2]_q\) MDS code. Its monic generator has
degree \(b+1\) and vanishes at \(\lambda\) by
\cref{lem:local-check}(i).

Extending \(z\in C_I\) by zero outside \(\bigcup_{j\in I}R_j\)
identifies it with a word of \(C\). Since \(f_j(Y)\) represents
the restriction of \(z\) to \(R_j\), we have \(f_j=0\) for
\(j\notin I\).
Thus \(\pi_\gamma(z)=(f_j(\gamma))_{0\le j<\ell}\) is
supported on \(I\). If \(j_\gamma=a+1\), then \(C_\gamma=D_\gamma\)
has minimum distance \(a+2>|I|\) by part~(i), so
\(\pi_\gamma(z)=0\).
In particular, \(f_i(\gamma)=0\) for every \(z\in C_I\).

The generator therefore vanishes at these \(b\) distinct roots
as well as at \(\lambda\). Since it is monic of degree \(b+1\),
it equals \((Y-\lambda)G(Y)\), where
\[
 G(Y)=\prod_{\substack{Q_\lambda(\gamma)=0\\j_\gamma=a+1}}
 (Y-\gamma).
\]
Dividing the generator by \(Y-\lambda\) shows that \(G\in\F_q[Y]\).
The generator is independent of \(I\) and \(i\), so all the
projections coincide. Since \(Q_\lambda\) is square-free,
the roots of the check polynomial \(D=Q_\lambda/G\) of \(P\)
are precisely the \(\gamma\) with \(j_\gamma=a\).
This proves \eqref{eq:degrees}.
\end{proof}

We now consider the repeated-root case \(p\mid n\), allowing
\(p\) to divide \(r+1\).

\begin{proposition}\label{prop:char}
	\pdfbookmark[3]{Proposition \theproposition. The repeated-root case}{nav-prop:char}
	Suppose that \(p\mid n\). Then \((d,r)=(6,2)\), and the
	following restrictions hold.
	\begin{enumerate}
		\setlength{\itemsep}{1pt}
		\item[(i)] If \(p=3\), then \(n\mid3(q-1)\).
		\item[(ii)] If \(p\ne3\), then \(n=3p\).
	\end{enumerate}
	In either case, \(n\le3q\).
\end{proposition}

We prove \cref{prop:char} in Appendix~\ref{app:struct}.

We next use the MDS components in \cref{prop:components} to
bound \(n\). In particular, the following corollary covers
all cases excluded from \cref{thm:general}, namely
\(r\in\{2,3\}\) and \(r+1\mid d\).

\begin{corollary}\label{cor:basefield}
	\pdfbookmark[3]{Corollary \thecorollary. Length bounds from constacyclic components}{nav-cor:basefield}
	The following bounds hold.
	\begin{enumerate}
		\setlength{\itemsep}{2pt}
		\item[(i)] Suppose \(d>2(r+1)\).
		If \(\gcd(r+1,q-1)>1\), then \(n\le(r+1)(q+a)\).
		If \(r+1\mid d\), then
		\[
		n\le(r+1)(q+a-1)=d+(r+1)(q-2).
		\]
		
		\item[(ii)] Suppose \(d=2(r+1)\).
		If \(r\) is even or \(\gcd(r+1,q-1)\ge3\), then
		\(n\le(r+1)(q+1)\).
		If \(r=3\) and \mbox{\(q\equiv3\pmod4\)}, then
		\[
		n\mid q^2-1 \qquad\text{or}\qquad n\mid2(q^2+1).
		\]
		In this case, \(n\le2(q^2+1)\).
	\end{enumerate}
\end{corollary}

\begin{proof}
	If \(p\mid n\), then \((d,r)=(6,2)\) and \(n\le3q<3(q+1)\)
	by \cref{prop:char}. We may therefore assume \(p\nmid n\).
	Let \(s=\gcd(r+1,q-1)\), the number of \((r+1)\)st roots
	of unity in \(\F_q\).
	If \(r+1\mid d\), then \eqref{eq:h} implies \(b=r-1\) and
	\(d=(a+1)(r+1)\). In this case, \(\deg D=r-b=1\), and its root
	\(\beta\in\F_q\) satisfies \(\beta\ne\lambda\) and
	\(j_\beta=a\) by \eqref{eq:degrees}.
	
	\emph{(i)}
	Since \(2(r+1)<d\le(a+1)(r+1)\), we have \(a\ge2\).
	For each root \(\gamma\) of \(Q_\lambda\),
	\cref{prop:components}(i) and duality imply that
	\(C_\gamma^\perp\) is an \([\ell,j_\gamma]\) MDS code over
	\(\F_q(\gamma)\), where \(a\le j_\gamma\le a+1\).
	Shorten \(C_\gamma^\perp\) on \(j_\gamma-2\) coordinates.
	The resulting \([\ell-j_\gamma+2,2]\) code is MDS.
	Since any two columns of a generator matrix are linearly
	independent, the columns represent distinct points of the
	projective line over \(\F_q(\gamma)\). Hence
	\[
	\ell-j_\gamma+2\le|\F_q(\gamma)|+1.
	\]
	If \(s>1\), we may choose \(\gamma\in\F_q\) distinct from
	\(\lambda\), so \(\ell\le q+a\).
	If \(r+1\mid d\), choose \(\gamma=\beta\). Since \(j_\beta=a\),
	we have \(\ell\le q+a-1\).
	
	\emph{(ii)}
	Here \(a=1\) and \(b=r-1\). For any root \(\gamma\) of \(G\),
	we have \(j_\gamma=2\) and \(d(C_\gamma)=3\).
	Put \(Q=|\F_q(\gamma)|\) and let \(\alpha,\alpha'\) be the
	roots of \(F_\gamma\), which are distinct because \(p\nmid n\).
	Since \(\alpha^\ell=(\alpha')^\ell=\gamma\), the order \(t\)
	of \(\xi=\alpha'/\alpha\) divides \(\ell\).
	If \(t<\ell\), then \(\alpha^t=(\alpha')^t\in\F_Q\) because
	the map \(x\mapsto x^Q\) permutes the two roots.
	Thus \(F_\gamma\mid X^t-\alpha^t\), so \(C_\gamma\) contains a
	word of weight two, a contradiction. Hence \(\ord(\xi)=\ell\).
	
	If \(F_\gamma\) splits over \(\F_Q\), then \(\ell\mid Q-1\)
	and \(\gamma^{(Q-1)/\ell}=\alpha^{Q-1}=1\).
	Otherwise \(\alpha'=\alpha^Q\), so \(\xi^Q=\xi^{-1}\)
	and \(\ell\mid Q+1\). In the latter case, if \(\ell\) is even,
	then \(Q\) is odd and \(-1=\xi^{\ell/2}=\gamma^{(Q-1)/2}\).
	
	Since \(\lambda\) and \(\beta\) are distinct, \(s\ge2\).
	For even \(r\), \(s\) is odd, so \(s\ge3\).
	Whenever \(s\ge3\), the factorization \(Y^{r+1}-1=(Y-\lambda)DG\)
	ensures that \(G\) has a root \(\gamma\in\F_q\). Thus \(\ell\mid q-1\)
	or \(\ell\mid q+1\), and \(n\le(r+1)(q+1)\).
	
	Finally, if \(r=3\) and \(q\equiv3\pmod4\), then
	\(\{\lambda,\beta\}=\{1,-1\}\) and \(G(Y)=Y^2+1\).
	Thus \(\gamma\) has order four and \(Q=q^2\).
	In the split case, \(4\mid(Q-1)/\ell\), so \(n\mid q^2-1\).
	In the nonsplit case, \(8\mid Q-1\) implies
	\(\gamma^{(Q-1)/2}=1\), so \(\ell\) is odd.
	Since \(\ell\mid Q+1\), we obtain
	\(\ell\mid(q^2+1)/2\) and hence \(n\mid2(q^2+1)\).
\end{proof}

\section{Divisibility Conditions and Exact Maximum Lengths}
\label{sec:upper}

In this section, we derive divisibility conditions on \(n\)
and use them to establish upper bounds and determine the
exact maximum length in several cases.

Suppose that \(r\ge4\) or \(r+1\nmid d\).
By \cref{prop:char}, we have \(\gcd(n,q)=1\).
Since \(r+1\mid n\), it follows that
\(\ord_{r+1}(q)\mid\ord_n(q)\).
Our first main result shows that these two orders are equal.

\begin{theorem}\label{thm:general}
\pdfbookmark[2]{Theorem \thetheorem. Divisibility conditions on the length}{nav-thm:general}
Let \(C\) be a cyclic Singleton-optimal \((n,k,d;r)_q\)-LRC
with \(d\ge5\), \(r\ge2\), and the repair groups in \eqref{eq:groups}.
Suppose \(r\ge4\) or \(r+1\nmid d\).
Let \(\F_{q^e}\) be the splitting field of \(X^{r+1}-1\)
over \(\F_q\), and let \(\Phi_e\) be the \(e\)th cyclotomic
polynomial. Then the following hold.
\begin{enumerate}
\setlength{\itemsep}{2pt}
\item[(i)] We have \(\ord_n(q)=\ord_{r+1}(q)=e\) and hence
\(n\mid q^e-1\).

\item[(ii)] Suppose \(d\ge r+3\) and \(e>1\). Let \(p_e\)
be the largest prime divisor of \(e\) and put
\(g=\gcd(n,q^{e/p_e}-1)\).
The \(n\)th roots of unity of degree less than \(e\) over
\(\F_q\) are precisely the \(g\)th roots of unity. Moreover,
\[
 \frac{n}{g}\mid\Phi_e(q)
 \qquad\text{and}\qquad
 g\le
 \begin{cases}
  p_e,& r+1\nmid d,\\
  4,& r+1\mid d.
 \end{cases}
\]
\end{enumerate}
In particular, if \(d\ge r+3\), then \(n=O_r(q^{\varphi(e)})\).
\end{theorem}

Part~(i) shows that \(X^n-1\) and \(X^{r+1}-1\) have the
same splitting field over \(\F_q\). In particular, if
\(r+1\mid q-1\), then \(n\mid q-1\).
For \(d\ge r+3\) and \(e>1\), part~(ii) shows that \(n/g\)
divides a single cyclotomic factor of \(q^e-1\), with \(g\le r\).
Thus \(n\le r\Phi_e(q)\), reducing the exponent of \(q\)
in the upper bound from \(e\) to \(\varphi(e)\).

The hypotheses of \cref{cor:linear} force \(e=1\) in part~(i)
and \(e\le2\) in part~(ii), yielding linear bounds on \(n\).

\begin{corollary}\label{cor:linear}
\pdfbookmark[2]{Corollary \thecorollary. Linear bounds}{nav-cor:linear}
Under the hypotheses of \cref{thm:general}, the following hold.
\begin{enumerate}
\setlength{\itemsep}{2pt}
\item[(i)] If \(d\equiv3\pmod{r+1}\) or if \(d\) and \(r\) are
both odd, then \(n\mid q-1\).

\item[(ii)] Suppose \(d\ge r+3\) and \(r+1\nmid d\).
If \(d\equiv4\pmod{r+1}\), \(3\mid(r+1)\), or
\(4\mid(r+1)\), then \(n\mid q-1\) or \(n\mid2(q+1)\).
\end{enumerate}
\end{corollary}

\Needspace{6\baselineskip}
The congruences in \cref{cor:quadratic}(i) and~(ii) force
\(e\mid4\) and \(e\mid6\), respectively. In both cases,
\(\varphi(e)\le2\), so the bound is at most quadratic in \(q\).

\begin{corollary}\label{cor:quadratic}
\pdfbookmark[2]{Corollary \thecorollary. Divisibility conditions and quadratic bounds}{nav-cor:quadratic}
Under the hypotheses of \cref{thm:general}, suppose
\(d\ge r+3\). Then the following hold.
\begin{enumerate}
\setlength{\itemsep}{2pt}
\item[(i)] If \(d\equiv6\pmod{r+1}\), then
\(n\mid q^2-1\) or \(n\mid q^2+1\).
In particular, \(n\le q^2+1\).

\item[(ii)] Suppose \(d\equiv8\pmod{r+1}\). Then
\(n\le3(q^2+q+1)\).
If \(n\nmid q^2-1\), then \(6\nmid n\) and
\[
 \frac{n}{\gcd(n,6)}\mid q^2+\varepsilon q+1
 \qquad\text{for some }\varepsilon\in\{1,-1\}.
\]
\end{enumerate}
\end{corollary}

We prove \cref{thm:general} and
Corollaries~\ref{cor:linear}--\ref{cor:quadratic} in
Section~\ref{sec:proofone}. Throughout
Sections~\ref{sec:automorphisms} and~\ref{sec:orbits}, we
assume the hypotheses of \cref{thm:general}.

\subsection{Multiplier Automorphisms and the Splitting Field}
\label{sec:automorphisms}

To prove \cref{thm:general}(i), we show that restricting a
multiplier automorphism of \(C\) to \(R_0\) preserves its order.

For \(T\in\mathbb Z_n^\times\), the multiplier
\(\sigma_T\colon j\mapsto Tj\bmod n\) sends \(x(X)\) to
\(x(X^T)\) modulo \(X^n-1\). We call it a multiplier automorphism
of \(C\) if \(\sigma_T(C)=C\). In particular, \(\sigma_q\)
preserves \(C\), since \(\gcd(n,q)=1\) by \cref{prop:char} and
\(x(X^q)=x(X)^q\) belongs to the ideal \(C\) for every \(x\in C\).

On \(R_0\), the multiplier fixes \(j\ell\) precisely when
\((T-1)j\equiv0\pmod{r+1}\), so it fixes \(\gcd(r+1,T-1)\) positions
there. If \(\ord_{r+1}(T)<\ord_n(T)\), then \(\sigma_T^{\ord_{r+1}(T)}\)
is a nonidentity multiplier fixing \(R_0\) pointwise.
We rule this out for multiplier automorphisms of \(C\) by
bounding the number of fixed positions in \(R_0\).

For \(I\subseteq\mathbb Z_\ell\), put \(B_I=\bigcup_{i\in I}R_i\).
Since \(\sigma_T(R_i)=R_{Ti}\), a multiplier automorphism maps
\(C_I\) onto \(C_{TI}\). If \(TI=I\), its restriction to \(B_I\)
is a permutation automorphism of \(C_I\).

For a nontrivial simple-root cyclic MDS code, Luo et al.\
\cite[Lemma~3.1]{LCLL26} showed that a nonidentity multiplier
preserving its Fourier support fixes at most two positions.
The shortenings we use need not be cyclic and may have Singleton
defect one. We prove a bound that also applies to the monomial
automorphisms of constacyclic MDS codes in Section~\ref{sec:orbits}.

\begin{lemma}\label{lem:fixed}
\pdfbookmark[3]{Lemma \thelemma. Fixed positions and cycle lengths}{nav-lem:fixed}
Let \(V\) be an \([N,k_0]\) linear code over a field \(\F\), and let
\(\sigma\) be a monomial automorphism of \(V\) given by
\((\sigma x)_{\pi(i)}=c_i x_i\), where \(c_i\in\F^*\) and
\(\pi\) is a permutation of order \(t\).
Let \(s\ge0\) be an integer and put \(K=k_0+s\).
Suppose that \(\pi\) moves at least \(2s+1\) positions and that
\[
 N-k_0+1-d(V)\le s
 \qquad\text{and}\qquad
 2s+2\le K\le N-2s-2.
\]
Then the following hold.
\begin{enumerate}
\setlength{\itemsep}{2pt}
\item[(i)] For each \(\beta\in\F^*\), at most \(2s+2\) fixed
positions \(i\) of \(\pi\) satisfy \(c_i=\beta\).

\item[(ii)] If equality holds in part~(i) for some \(\beta\),
then \(\pi\) has no other fixed positions, every nontrivial
cycle has length \(t\), and \(K\equiv1\pmod t\).
In this case, \(t=2\) whenever \(s>0\).
\end{enumerate}
\end{lemma}

\begin{proof}
	Fix \(\beta\in\F^*\) and suppose that at least \(2s+2\) fixed
	positions of \(\pi\) have scalar \(\beta\).
	Let \(J\) consist of any \(2s+2\) of them.
	We show that all cycles outside \(J\) have the same length
	\(L\ge2\), thereby ruling out any further fixed positions.
	
	Since \(d(V)\ge N-K+1\), any word in \(V\) vanishing on
	at least \(K\) positions is zero. Let \(U\) be a union of
	cycles outside \(J\) with \(|U|\le K-2s-2\), and consider
	\[
	W_U=\{x\in V:\sigma x=\beta x
	\text{ and } x|_U=0\}.
	\]
	We first show that \(\dim W_U\ge s+2\).
	
	Indeed, requiring \(x\in V\) to vanish on \(U\) imposes at most
	\(|U|\) homogeneous linear conditions.
	For any such \(x\), the word \(y=\sigma x-\beta x\in V\)
	vanishes on \(U\) since \(\pi(U)=U\), and on \(J\) since
	\(c_i=\beta\) for every \(i\in J\).
	To ensure \(y=0\), it therefore suffices to require \(y\)
	to vanish on \(K-|J|-|U|\) further positions outside
	\(J\cup U\). Consequently,
	\[
	\dim W_U
	\ge k_0-|U|-(K-|J|-|U|)
	=|J|-s=s+2.
	\]
	
	For \(x\in W_U\), we can write \(\sigma x=\beta x\) coordinatewise as
	\[
	\beta x_{\pi(i)}=c_i x_i
	\qquad\text{for every }i.
	\]
	Thus a single zero entry forces all entries on the same
	cycle to vanish. Requiring \(x\) to vanish on a whole cycle
	therefore imposes at most one further linear condition.

	Now let \(S\) be a union of cycles outside \(J\) with \(|S|\ge K\).
	We claim that removing at most \(s+1\) cycles from \(S\)
	leaves at least \(K-2s-1\) positions.
	Otherwise the remaining set \(U\) would satisfy
	\(|U|\le K-2s-2\), so \(\dim W_U\ge s+2\).
	We could then choose a nonzero \(x\in W_U\) vanishing on
	all the removed cycles. Since \(x\) also vanishes on \(U\), it
	vanishes on all of \(S\). Thus \(\wt(x)\le N-|S|\le N-K<d(V)\),
	contradicting \(x\ne0\).

	To compare the cycle lengths, take the cycles outside \(J\)
	in nonincreasing order of length until their union \(S\)
	first contains at least \(K\) positions.
	This is possible since \(N-|J|\ge K\).
	As \(K-2s-1\ge1\), the preceding claim implies that
	\(S\) contains at least \(s+2\) cycles.
	Let \(B\) be the union of the first \(s+1\) cycles and
	\(L\) the length of the last selected cycle.
	
	Removing \(B\) leaves at least \(K-2s-1\) positions by the
	claim, whereas removing the last selected cycle leaves at
	most \(K-1\) positions by the choice of \(S\). Hence
	\[
	|B|+K-2s-1\le |S|\le K+L-1,
	\]
	so \(|B|\le L+2s\).
	
	We also have \(|B|\ge2s+2\).
	This is immediate if all \(s+1\) cycles in \(B\) are
	nontrivial. If \(B\) contains a fixed position, then it
	contains every nontrivial cycle, since these precede all
	fixed positions in the ordering. Thus \(B\) contains at least
	\(2s+1\) moved positions and at least one fixed position.
	
	It follows that \(L\ge2\). Since each cycle in \(B\) has
	length at least \(L\), we obtain
	\[
	L+2s\le(s+1)L\le |B|\le L+2s.
	\]
	Equality holds throughout. In particular, \(s(L-2)=0\)
	and all cycles in \(B\) have length \(L\).
	By the ordering, every cycle in \(S\) has length \(L\).
	With \(|B|=L+2s\), the two bounds on \(|S|\) coincide, so
	\[
	|S|=K+L-1
	\qquad\text{and}\qquad
	|S\setminus B|=K-2s-1.
	\]
	Since \(L\mid |S|\), we have \(L\mid K-1\).
	
	Every unselected cycle has length at most \(L\).
	If one were shorter, we could replace the last selected
	cycle by it to obtain a union \(S'\) satisfying
	\[
	K=|S|-L+1\le |S'|<|S|.
	\]
	The last selected cycle lies outside \(B\), so \(S'\) still
	contains \(B\). Removing \(B\) from \(S'\) leaves
	\[
	|S'\setminus B|<|S\setminus B|=K-2s-1,
	\]
	contrary to the claim.
	
	Thus every cycle outside \(J\) has length \(L\ge2\).
	In particular, \(J\) is the full set of fixed positions
	of \(\pi\), proving part~(i).
	Since all nontrivial cycles have length \(L\), we have
	\(t=L\). Part~(ii) now follows from \(L\mid K-1\) and
	\(s(L-2)=0\).
\end{proof}

For permutation automorphisms, all \(c_i=1\).
If \(b\le r-2\), the code obtained by shortening \(C\) to any
\(a+1\) groups is MDS with dimension \(r-b\ge2\) and codimension
\(d-1\ge4\) by \cref{lem:shortening}(i). Thus each nonidentity
permutation automorphism of this code fixes at most two positions
by \cref{lem:fixed}(i) with \(s=0\).

Now suppose \(b=r-1\), or equivalently \(r+1\mid d\) by
\eqref{eq:h}. Shortening \(C\) to any \(a+1\) groups then yields a
one-dimensional code. Since \(k=r(\ell-a-1)+1\ge r\), we have
\(\ell\ge a+2\). By \eqref{eq:short-dim}, shortening \(C\) to any
\(a+2\) groups yields a code of length \(N=(a+2)(r+1)\) and
dimension \(k_0=r+1\).
Its minimum distance is \(d=N-k_0\), since shortening cannot
decrease the distance and any \(a+1\) of these groups support
a \([d,1,d]_q\) subcode by \cref{lem:shortening}(i).
Here \(r\ge4\) by the hypotheses of \cref{thm:general}, so
\(4\le k_0+1\le N-4\). By \cref{lem:fixed}(i) with \(s=1\),
a permutation automorphism moving at least three positions
fixes at most four.

We use the roots of \(g_C\) to find invariant unions of a prescribed
number of groups.
Let \(\mu_j\) denote the \(j\)th roots of unity in
\(\overline{\F}_q\) and \(\mathcal D,\mathcal G\) the root sets of
\(D,G\) in \cref{prop:components}(ii). Since \(p\nmid n\),
\[
 \mu_{r+1}=\{\lambda\}\,\dot\cup\,\mathcal D\,\dot\cup\,\mathcal G,
 \qquad\text{where}\quad |\mathcal D|=r-b
 \quad\text{and}\quad |\mathcal G|=b.
\]
All three sets are invariant under the \(q\)th power map, since
\(\lambda\in\F_q\) and \(D,G\in\F_q[Y]\).

\begin{lemma}\label{lem:mult}
\pdfbookmark[3]{Lemma \thelemma. Fixed positions and orders of multipliers}{nav-lem:mult}
Under the hypotheses of \cref{thm:general}, let
\(T\in\mathbb Z_n^\times\) be such that \(\sigma_T(C)=C\).
If \(T\not\equiv1\pmod n\), then
\[
 \gcd(r+1,T-1)\le
 \begin{cases}
  2,&r+1\nmid d,\\
  4,&r+1\mid d.
 \end{cases}
\]
Consequently, \(\ord_n(T)=\ord_{r+1}(T)\).
\end{lemma}

\begin{proof}
Suppose the bound fails for a multiplier of order \(t_0>1\).
For any prime \(t\mid t_0\), its \((t_0/t)\)th power has order \(t\)
and fixes every position fixed by the original multiplier.
We may therefore assume that \(\sigma=\sigma_T\) is a
counterexample of prime order \(t\).
Put \(c=\gcd(r+1,T-1)\). Then \(c\ge3\) if \(b\le r-2\)
and \(c\ge5\) if \(b=r-1\).

We first show that no invariant union of \(a+1\) repair groups
can contain \(R_0\). Suppose otherwise, and write the union as
\(B_I\), where \(0\in I\), \(|I|=a+1\), and \(TI=I\).
Since \(|I|\ge\eta\), we have \(A=C+A_I\) by
\cref{lem:shortening}(ii). For each weight-two basis vector
\(w\) of \(A\) from \cref{lem:local-check}(ii), choose
\(x_w\in C\) with \(w-x_w\in A_I\). The \(x_w\) together with
\(C_I\) span \(C\). Indeed, expressing a word of \(C\) in the
basis of \(A\) and replacing each \(w\) by \(x_w\) changes
the word by an element of \(C\cap A_I=C_I\).

Let \(x\) be one of the words \(x_w\) or a word in \(C_I\).
Outside \(B_I\), each \(x_w\) agrees with \(w\) and each word in
\(C_I\) vanishes. Thus \(x\) has weight at most two outside
\(B_I\). Since \(TI=I\), the same holds for \(\sigma x\).
Hence \(y=x-\sigma x\in C\) has weight at most four outside \(B_I\).
If \(b\le r-2\), the restriction of \(\sigma\) to \(B_I\)
fixes at least three positions in \(R_0\) and hence is the
identity by \cref{lem:fixed}(i) with \(s=0\). Thus \(\wt(y)\le4<d\).
If \(b=r-1\), then \(|B_I|=(a+1)(r+1)=d\) and \(y\) vanishes
at the \(c\ge5\) fixed positions in \(R_0\), so \(\wt(y)\le d-c+4<d\).
In both cases \(y=0\). Since these words \(x\) span \(C\),
\(\sigma\) fixes every word in \(C\). If \(\sigma(j)\ne j\), then
\(x_j=x_{\sigma(j)}\) for all \(x\in C\), so
\(e_j-e_{\sigma(j)}\in C^\perp\), where \(e_j\) is the \(j\)th
standard basis vector. This contradicts \(d(C^\perp)=r+1\ge3\).

Since \(R_0\) itself is invariant, we must have \(a\ge1\).
Moreover, \(\sigma\) moves at least \(a+1\) groups.
Otherwise, we could extend
the moved groups and \(R_0\) to a union of \(a+1\) groups by adding
invariant groups, since \(\ell\ge a+1\).
Each cycle of moved groups has length \(t\). If \(t\mid a\),
then \(a/t\) such cycles together with \(R_0\) would form the
excluded union. Hence \(t\nmid a\).

To construct invariant unions containing \(R_0\), consider
the \(c\) elements \(\gamma\in\mu_{r+1}\) satisfying
\(\gamma^T=\gamma\). For any such \(\gamma\ne\lambda\) with
\(t\nmid j_\gamma\), we use the roots of \(F_\gamma\) to construct
an invariant union of \(j_\gamma\) groups containing \(R_0\).

Let \(Z_\gamma\) be the set of roots of
\(F_\gamma=\gcd(F,X^\ell-\gamma)\). By \eqref{eq:factor} and
\(\gamma\ne\lambda\), these are precisely the roots \(\alpha\)
of \(g_C\) with \(\alpha^\ell=\gamma\).
Since \(X^n-1\) is square-free, \(|Z_\gamma|=\deg F_\gamma=j_\gamma\).
Also \(g_C\mid g_C(X^T)\), since \(g_C(X^T)\) represents a
word of \(C\).
Hence \(g_C(\alpha^T)=0\) and
\((\alpha^T)^\ell=\gamma^T=\gamma\) for every \(\alpha\in Z_\gamma\).
Thus \(\alpha\mapsto\alpha^T\) permutes \(Z_\gamma\) in cycles
of length \(1\) or \(t\), since \(T^t\equiv1\pmod n\) and
\(t\) is prime.

If \(t\nmid j_\gamma\), some \(\alpha_0\in Z_\gamma\) is fixed.
For a primitive \(\ell\)th root of unity \(\zeta\), the roots of
\(X^\ell-\gamma\) are \(\alpha_0\zeta^i\), \(i\in\mathbb Z_\ell\).
Put
\[
 I=\{i\in\mathbb Z_\ell:\alpha_0\zeta^i\in Z_\gamma\}.
\]
Then \(0\in I\) and \(|I|=j_\gamma\). The identity
\((\alpha_0\zeta^i)^T=\alpha_0\zeta^{Ti}\) shows that the
action on these roots agrees with the action on the repair
group indices. Thus \(TI=I\), as required.

Suppose first that \(b\le r-2\). We claim that \(c>b+2\).
For \(b=0\), this follows from \(c\ge3\).
For \(1\le b\le r-2\), choose \(J\) with
\(0\in J\) and \(|J|=a+1\). By \cref{prop:components}(ii),
\(\rho_0(C_J)=\rho_0(C_{TJ})=P\).
Since \(\sigma(C_J)=C_{TJ}\) and \(\sigma(R_0)=R_0\),
the restriction of \(\sigma\) to \(R_0\) preserves \(P\)
even if \(TJ\ne J\).
As \(P\) is MDS with \(2\le\dim P=r-b\le r-1\), the \(c\ge3\)
fixed positions force this restriction to be the identity by
\cref{lem:fixed}(i) with \(s=0\). Hence \(c=r+1>b+2\).

Only \(b+1\) elements of \(\mu_{r+1}\) lie outside \(\mathcal D\),
so some \(\gamma\in\mathcal D\) satisfies \(\gamma^T=\gamma\).
Here \(j_\gamma=a\) by \eqref{eq:degrees}. Since \(t\nmid a\),
we can construct an invariant union \(B_I\) of \(a\) groups
containing \(R_0\) as above.

Choose \(i\in\mathbb Z_\ell\setminus I\). Since \(TI=I\),
we have \(Ti\notin I\). Also \(Ti\ne i\), for otherwise
\(B_I\cup R_i\) would be an invariant union of \(a+1\) groups
containing \(R_0\). By \cref{lem:shortening}(iii),
\(\rho_i(C_{I\cup\{i\}})\) has minimum distance \(b+2\).
Choose \(x\in C_{I\cup\{i\}}\) with \(\wt(\rho_i(x))=b+2\).
Outside \(B_I\), the words \(x\) and \(\sigma x\) have weight
\(b+2\) on the disjoint groups \(R_i\) and \(R_{Ti}\), respectively,
and vanish elsewhere. Thus \(y=x-\sigma x\in C\) has weight
\(2(b+2)\) outside \(B_I\) and vanishes at the \(c\) fixed
positions in \(R_0\). Hence
\[
 0<\wt(y)\le a(r+1)-c+2(b+2)=d+b+2-c<d,
\]
a contradiction.

It remains to consider \(b=r-1\).
Since \(c\ge5\) and \(|\mathcal D|=1\), some
\(\gamma\in\mathcal G\) satisfies \(\gamma^T=\gamma\).
Here \(j_\gamma=a+1\) by \eqref{eq:degrees}.
If \(t\nmid(a+1)\), we could again use the roots of \(F_\gamma\)
to construct an invariant union of \(a+1\) groups containing
\(R_0\), a contradiction. Thus \(t\mid(a+1)\).

As at least \(a+1\) groups are moved, we may take
\((a+1)/t\) cycles of moved groups together with \(R_0\).
The resulting union of \(a+2\) groups is invariant.
The induced permutation moves all \((a+1)(r+1)\) positions in
the moved groups and fixes \(c\ge5\) positions in \(R_0\).
This contradicts \cref{lem:fixed}(i) with \(s=1\) applied to the
code shortened to this union.

Thus every nonidentity multiplier automorphism fixes fewer
than \(r+1\) positions in \(R_0\), since \(r\ge2\) and
\(r+1\mid d\) requires \(r\ge4\).
For any multiplier automorphism \(\sigma_T\), the power
\(\sigma_T^{\ord_{r+1}(T)}\) fixes \(R_0\) pointwise and hence
is the identity. Thus \(\ord_n(T)\mid\ord_{r+1}(T)\), and
\(r+1\mid n\) implies the reverse divisibility.
\end{proof}

\subsection{Frobenius Orbits and Roots of Unity in Proper Subfields}\label{sec:orbits}

We next use Frobenius orbits on \(\mu_{r+1}\) to bound the
number of \(n\)th roots of unity in proper subfields of
\(E=\F_{q^e}\). Suppose \(e>1\).
By \cref{lem:mult} with \(T=q\), we have
\(\ord_n(q)=\ord_{r+1}(q)=e\), so \(\mu_n\subseteq E\).

The maximal proper subfields of \(E\) containing \(\F_q\) are
\(E_t=\F_{q^{e/t}}\) for primes \(t\mid e\).
Put \(T=q^{e/t}\) and
\[
 c_t=|\mu_{r+1}\cap E_t|=\gcd(r+1,T-1)
 \qquad\text{and}\qquad
 g_t=|\mu_n\cap E_t|=\gcd(n,T-1).
\]
Thus \(c_t\) and \(g_t\) count the positions fixed by \(\sigma_T\)
in \(R_0\) and in \(\mathbb Z_n\), respectively.
On both sets \(\sigma_q\) has order \(e\), so
\(\sigma_T=\sigma_q^{e/t}\) has order \(t\).
The upper bounds below follow from \cref{lem:mult} applied
to \(\sigma_T\).
\begin{equation}\label{eq:c-range}
 c_t\le2\quad\text{if } b\le r-2
 \qquad\text{and}\qquad
 2\le c_t\le4\quad\text{if } b=r-1.
\end{equation}
Here \(b=r-1\) is equivalent to \(r+1\mid d\) by \eqref{eq:h}.
In this case, \(\lambda\) and the unique root of \(D\) are
distinct elements of \(\F_q\), so \(c_t\ge2\).

\begin{lemma}\label{lem:orbits}
\pdfbookmark[3]{Lemma \thelemma. Frobenius orbits}{nav-lem:orbits}
Suppose \(e>1\). Then the following hold.
\begin{enumerate}
\setlength{\itemsep}{2pt}
\item[(i)] For every prime divisor \(t\) of \(e\),
\(|\mathcal G\cap E_t|=\max\{0,c_t-2\}\).
If \(c_t\ge2\), exactly one root of \(D\) lies in \(E_t\).

\item[(ii)] If \(b\le r-2\), then every root of \(G\) has
degree \(e\) over \(\F_q\). In particular, \(e\mid b\).

\item[(iii)] Suppose \(r\) is odd and put \(L=(r+1)/2\).
Then
\begin{equation}\label{eq:signs}
 \big|\{\gamma\in\mathcal G:\gamma^L\ne\lambda^L\}\big|
 \in\left\{\left\lfloor\frac{b+1}{2}\right\rfloor,
           \left\lceil\frac{b+1}{2}\right\rceil\right\}.
\end{equation}
If \(e>2\) and every root of \(G\) has degree \(e\) over
\(\F_q\), then exactly \(b/2\) roots \(\gamma\) of \(G\)
satisfy \(\gamma^L\ne\lambda^L\), and \(2e\mid b\).
\end{enumerate}
\end{lemma}

\begin{proof}
\emph{(i)}
Fix a prime divisor \(t\) of \(e\) and put \(T=q^{e/t}\).
The map \(\gamma\mapsto\gamma^T\) preserves \(\mathcal D\)
and \(\mathcal G\). Its orbits on \(\mu_{r+1}\) have size
\(t\) except for the \(c_t\) fixed roots in \(E_t\), one of
which is \(\lambda\).

If \(c_t=1\), only \(\lambda\) is fixed. Suppose \(c_t\ge2\).
We show that exactly one root of \(D\) is fixed.
For \(b=r-1\), the unique root of \(D\) lies in \(\F_q\).
Otherwise \(c_t=2\) by \eqref{eq:c-range}, so only one fixed
root differs from \(\lambda\). It belongs to \(\mathcal D\)
if \(b=0\), since then \(\mathcal G=\varnothing\).

It remains to consider \(1\le b\le r-2\) and \(c_t=2\).
The multiplier by \(T\) preserves the cyclic MDS code \(P\)
since \(T\) is a power of \(q\). Its permutation has order
\(t\) and fixes two positions. As
\(2\le\dim P=r-b\le r-1\), \cref{lem:fixed}(ii) with \(s=0\)
implies \(r-b\equiv1\pmod t\). Counting orbits on \(\mathcal D\),
we obtain
\[
 |\mathcal D\cap E_t|\equiv|\mathcal D|=r-b\equiv1\pmod t.
\]
Since \(|\mathcal D\cap E_t|\le1\), it equals one.
Thus whenever \(c_t\ge2\), the fixed roots consist of
\(\lambda\), one root of \(D\), and \(c_t-2\) roots of \(G\).

\emph{(ii)}
Suppose \(b\le r-2\). For each prime \(t\mid e\), we have
\(c_t\le2\) by \eqref{eq:c-range}, so
\(\mathcal G\cap E_t=\varnothing\) by part~(i).
Any root of \(G\) of degree less than \(e\) would generate
a proper subfield of \(E\) over \(\F_q\) and hence lie in
some \(E_t\). Thus all roots of \(G\) have degree \(e\).
Since \(G\in\F_q[Y]\) is square-free, its \(b\) roots form
Frobenius orbits of size \(e\), so \(e\mid b\).

\emph{(iii)}
Since \(r\) is odd and \(\gcd(n,q)=1\), \(q\) is odd.
Call \(\gamma^L\in\{1,-1\}\) the sign of \(\gamma\in\mu_{r+1}\).
Over \(E\), a parity-check matrix of \(P\) has rows
\((1,\gamma,\ldots,\gamma^r)\) for
\(\gamma\in\{\lambda\}\cup\mathcal G\) by \cref{prop:components}(ii).
Retain the columns \(j,j+L\) for
\(0\le j<\lceil(b+1)/2\rceil\). The rows remain independent
since \(P\) is MDS and we retain at least \(b+1\) columns.
In each row of sign \(\varepsilon\), the entries satisfy
\(x_{j+L}=\varepsilon x_j\). Such rows span a space of dimension
at most \(\lceil(b+1)/2\rceil\). Thus neither sign occurs more
than \(\lceil(b+1)/2\rceil\) times among the \(b+1\) rows,
proving \eqref{eq:signs}.

Now suppose \(e>2\) and every root of \(G\) has degree \(e\).
The two signs occur among the \(b+1\) rows with frequencies
differing by at most one. After removing the row indexed by
\(\lambda\), the two counts differ by at most two.
Frobenius preserves signs since \(q\) is odd, so each sign
class in \(\mathcal G\) is a union of orbits of size \(e\).
Both counts are therefore multiples of \(e>2\) and must be
equal. Each is \(b/2\), so \(2e\mid b\).
\end{proof}

To pass from the number \(c_t\) of fixed positions in \(R_0\)
to the total number \(g_t\), we shorten \(C\) to invariant
unions of repair groups.

\begin{lemma}\label{lem:subfields}
\pdfbookmark[3]{Lemma \thelemma. Roots of unity in proper subfields}{nav-lem:subfields}
Suppose \(d\ge r+3\), equivalently \(a\ge1\).
For each prime divisor \(t\) of \(e\), the following hold.
\begin{enumerate}
\setlength{\itemsep}{2pt}
\item[(i)] If \(r+1\nmid d\) and \(r\) is even, then
\[
 g_t\le 1+\bigl((a-1)\bmod t\bigr)\le\min\{a,t\}.
\]
\item[(ii)] If \(r+1\nmid d\) and \(r\) is odd, then \(g_t=2\).
\item[(iii)] If \(r+1\mid d\), then \(g_t\le4\).
\end{enumerate}
\end{lemma}

\begin{proof}
Fix a prime \(t\mid e\) and put \(T=q^{e/t}\).
By \eqref{eq:c-range} and the parity of \(r+1\), we have
\(c_t=1\) in part~(i), \(c_t=2\) in part~(ii), and \(2\le c_t\le4\)
in part~(iii).

The multiplier \(\sigma_T\) induces the permutation
\(\pi\colon i\mapsto Ti\bmod\ell\) on the group indices.
Thus \(f=\gcd(\ell,T-1)\) groups are invariant.
To count those containing a fixed position, reduce the subgroup
of \(g_t\) fixed positions modulo \(\ell\). The kernel consists of
the \(c_t\) fixed positions in \(R_0\). Hence exactly \(g_t/c_t\)
groups contain fixed positions, with \(c_t\) in each, and
\(g_t/c_t\le f\). Since \(c_t<r+1\) and \(t\) is prime, the restriction
of \(\sigma_T\) to any nonempty invariant union has order \(t\).

In part~(i), \(c_t=1\), so \(g_t=\gcd((r+1)\ell,T-1)=f\).
Thus every invariant group contains one fixed position.
Since \(\lambda\) is the only root in \(\mu_{r+1}\cap E_t\),
the \(T\)th power map partitions \(\mathcal D\) into orbits
of size \(t\). Hence \(t\mid(r-b)\).

No invariant union of \(a+1\) groups can contain two individually
invariant groups. Otherwise, by \cref{lem:shortening}(i), the
shortened code would be MDS of dimension \(r-b\ge2\) and
codimension \(d-1\ge4\). The induced permutation would fix
at least two positions. By \cref{lem:fixed}(i)--(ii) with \(s=0\),
it would fix exactly two and force \(r-b\equiv1\pmod t\),
contrary to \(t\mid(r-b)\).

Since moved groups occur in cycles of length \(t\), the number
of individually invariant groups in an invariant union of \(a+1\)
groups is congruent to \(a+1\) modulo \(t\).
Let \(j=2+((a-1)\bmod t)\), the smallest integer in this
residue class that is at least two.
Suppose \(f\ge j\). If there are at least \((a+1-j)/t\) cycles of
length \(t\), choose that many cycles and \(j\) invariant groups.
Otherwise, \(\ell-f<a+1-j\). Since \(\ell\ge a+1\), we have
\(j<a+1-(\ell-f)\le f\). We can therefore take all \(\ell-f\)
moved groups and \(a+1-(\ell-f)\) invariant groups. In either
case, the resulting invariant union of \(a+1\) groups contains at
least \(j\ge2\) individually invariant groups, a contradiction. Hence
\(g_t=f\le j-1\le\min\{a,t\}\).

For parts~(ii) and~(iii), put \(M=a+1\) and \(M=a+2\),
respectively.
In both cases \(M\le\ell\) since \(ar+b=h\le r(\ell-1)\)
and \(b=r-1\) in part~(iii).
As shown after \cref{lem:fixed}, the code shortened to any
\(M\) groups is MDS in part~(ii) and has Singleton defect one
in part~(iii). If the union of these groups is invariant,
at most two positions in it are fixed in part~(ii) and at most
four in part~(iii) by \cref{lem:fixed}(i).
In part~(iii), at least \(M(r+1-c_t)\ge M\ge3\)
positions are moved, as required for \(s=1\).

Since \(c_t\mid g_t\), we already have \(g_t\ge2\) in part~(ii).
Suppose \(g_t>2\) in part~(ii) or \(g_t>4\) in part~(iii). Then
\[
 2\le g_t/c_t\le f<M<\ell.
\]
Indeed, \(g_t/c_t\ge2\) since \(c_t\mid g_t\), and \(M=\ell\)
would make the bound apply to all \(n\) positions.
If \(f\ge M\), choose \(M\) invariant groups including as many
as possible of the \(g_t/c_t\) groups containing fixed positions.
Their union contains \(\min\{g_t,Mc_t\}\) fixed positions, exceeding
the bound in either case.

To obtain a contradiction, we seek an invariant union of
\(M\) groups containing all \(g_t\) fixed positions.
Since \(f<M\), we can retain all \(f\) invariant groups and
delete \((\ell-M)/t\) cycles of moved groups, provided that
\(t\mid(\ell-M)\).

We prove this divisibility using a constacyclic component of \(C\).
By \cref{lem:orbits}(i), we may choose
\(\gamma\in\mathcal D\cap E_t\) if \(c_t=2\) and
\(\gamma\in\mathcal G\cap E_t\) if \(c_t\ge3\).
By \eqref{eq:degrees}, \(j_\gamma=M-1\) except in part~(iii)
with \(c_t=2\). In that case \(j_\gamma=M-2\) and \(f\ge g_t/2\ge3\).
Thus \(2\le j_\gamma\le\ell-2\) in all cases.

Since \(\F_q(\gamma)\subseteq E_t\), raising to the \(T\)th power
in \(\F_q(\gamma)[X]/(X^\ell-\gamma)\) is \(\F_q(\gamma)\)-linear.
It sends \(X^i\) to \(X^{Ti}\), a nonzero multiple of
\(X^{\pi(i)}\) since \(X^\ell=\gamma\). Thus it is a monomial
map. It sends the ideal \(C_\gamma\) into itself and hence
onto itself by injectivity.
Here \(\pi\) has order \(t\) since \(f<\ell\) and \(\pi^t=\id\).
If \(i+j\ell\) is fixed by \(\sigma_T\), then
\(X^{i+j\ell}=\gamma^jX^i\) is fixed since \(X^n=1\).
Thus \(X^i\) is fixed, so all \(g_t/c_t\) corresponding indices
have scalar \(1\).

By \cref{prop:components}(i), \(C_\gamma\) is an
\([\ell,\ell-j_\gamma]\) MDS code. Since \(g_t/c_t\ge2\),
equality holds in \cref{lem:fixed}(i) with \(s=0\).
Thus, by part~(ii) of that lemma,
\[
 f=2 \qquad\text{and}\qquad \ell-j_\gamma\equiv1\pmod t.
\]
Since \(f=2\) rules out the exceptional case, \(j_\gamma=M-1\)
and \(t\mid(\ell-M)\). Deleting the indicated cycles now leaves
an invariant union of \(M\) groups containing all \(g_t\) fixed
positions, a contradiction.
\end{proof}

\subsection{Proofs of Theorem~\ref{thm:general} and Corollaries~\ref{cor:linear}--\ref{cor:quadratic}}\label{sec:proofone}

We use the bounds on \(g_t\) to prove \(n/g\mid\Phi_e(q)\)
and the orbit sizes to restrict \(e\) in the corollaries.

\begin{proof}[Proof of Theorem~\ref{thm:general}]
\prooftarget{thm:general}%
\pdfbookmark[3]{Proof of Theorem \ref{thm:general}}{nav-proof-general}
Our hypotheses exclude \((d,r)=(6,2)\), so \(p\nmid n\)
by \cref{prop:char}. Hence \(\sigma_q\) is a multiplier
automorphism of \(C\) by Section~\ref{sec:automorphisms}, and
\cref{lem:mult} with \(T=q\) yields \(\ord_n(q)=\ord_{r+1}(q)\).
Since \(p\nmid(r+1)\) and \(\F_{q^f}^*\) is cyclic,
\(X^{r+1}-1\) splits over \(\F_{q^f}\) if and only if
\(r+1\mid q^f-1\). The least such \(f\) is therefore
\(e=\ord_{r+1}(q)\). Thus \(n\mid q^e-1\), proving part~(i).
For part~(ii), assume \(d\ge r+3\) and \(e>1\).
Then \(a\ge1\) by \eqref{eq:h}, so \cref{lem:subfields} applies.
For each prime \(t\mid e\), we have \(g_t\le t\) if \(r+1\nmid d\)
and \(g_t\le4\) otherwise. Taking \(t=p_e\) proves the bounds on
\(g=g_{p_e}\).

Every proper subfield of \(\F_{q^e}\) containing \(\F_q\)
lies in some \(E_t\). Thus the \(n\)th roots of unity of degree
less than \(e\) form the union of the groups \(\mu_n\cap E_t=\mu_{g_t}\).
For \(t<p_e\), let \(\alpha\) generate \(\mu_{g_t}\).
Its Frobenius conjugates are also generators, so
\[
 [\F_q(\alpha):\F_q]\le\varphi(g_t)\le\max\{t-1,2\}<p_e.
\]
This degree divides \(e\) and is coprime to \(p_e\), so it
divides \(e/p_e\). Thus \(\mu_{g_t}\subseteq E_{p_e}\),
and the union is \(\mu_n\cap E_{p_e}=\mu_g\).

To prove \(n/g\mid\Phi_e(q)\), we count prime factors with
multiplicity. Fix \(u\ge1\). For each prime \(s\nmid q\),
the exponent of \(s\) in \(q^u-1\) is the number of positive
integers \(j\) for which \(s^j\mid q^u-1\), or equivalently,
\(\ord_{s^j}(q)\mid u\). Grouping these factors by order, we obtain
\[
 \prod_{i\mid u}\Phi_i(q)=q^u-1
 =\prod_{i\mid u}\ \prod_{\ord_{s^j}(q)=i}s.
\]
By induction on \(u\), the factors corresponding to proper
divisors of \(u\) cancel, leaving \(\Phi_u(q)=\prod_{\ord_{s^j}(q)=u}s\).
Now suppose \(s^j\mid n\) but \(s^j\nmid g\).
Every root of unity of order \(s^j\) lies in \(\mu_n\setminus\mu_g\),
so its degree \(\ord_{s^j}(q)\) equals \(e\). Since \(g\mid n\),
it follows that
\[
 \frac{n}{g}=\prod_{\substack{s^j\mid n\\s^j\nmid g}}s
 \qquad\text{and hence}\qquad
 \frac{n}{g}\mid\Phi_e(q).
\]

We have \(g\le r\) since \(p_e\le e\le\varphi(r+1)\le r\)
and \(r\ge4\) whenever \(r+1\mid d\) under our hypotheses.
Thus \(n\le r\Phi_e(q)\), also valid for \(e=1\) by part~(i).
Since \(e\le r\) and \(\deg\Phi_e=\varphi(e)\), we obtain
\(n=O_r(q^{\varphi(e)})\).
\end{proof}

\begin{proof}[Proof of Corollary~\ref{cor:linear}]
\pdfbookmark[3]{Proof of Corollary \ref{cor:linear}}{nav-proof-linear}
If \(e=1\), then \(n\mid q-1\) by \cref{thm:general}(i).
Suppose \(e>1\). In both parts \(r+1\nmid d\)
(for \(r=2\), this is a hypothesis of \cref{thm:general}).
Thus \(b\le r-2\) by \eqref{eq:h}. By \cref{lem:orbits}(ii),
every root of \(G\) has degree \(e\) over \(\F_q\) and \(e\mid b\).

\emph{(i)}
If \(d\equiv3\pmod{r+1}\), then \(b=1\), contradicting \(e\mid b\).
If \(d\) and \(r\) are odd, then \(b\) is odd by \eqref{eq:h}.
Since \(e>1\) divides \(b\), we have \(e\ge3\).
But then \(2e\mid b\) by \cref{lem:orbits}(iii), a contradiction.

\emph{(ii)}
If \(d\equiv4\pmod{r+1}\), then \(b=2\), so \(e=2\).
If \(3\mid(r+1)\) or \(4\mid(r+1)\), then
\(\gcd(r+1,q^2-1)>2\) since \(q\) is coprime to \(r+1\).
By \cref{lem:mult} with \(T=q^2\), we must have
\(q^2\equiv1\pmod n\), so again \(e=2\).
By \cref{thm:general}(ii), \(n/g\mid q+1\) and \(g\le2\),
whence \(n\mid2(q+1)\).
\end{proof}

\begin{proof}[Proof of Corollary~\ref{cor:quadratic}]
\pdfbookmark[3]{Proof of Corollary \ref{cor:quadratic}}{nav-proof-quadratic}
If \(e\mid2\), then \(n\mid q^2-1\) by \cref{thm:general}(i).
Suppose \(e>2\). Since every unit modulo \(3\), \(4\), \(6\),
or \(8\) has order at most two, \(r+1\notin\{3,4,6,8\}\).
Thus \(r+1\nmid d\) in both parts, so \(e\mid b\) by
\cref{lem:orbits}(ii).

\emph{(i)}
By \eqref{eq:h}, \(b\equiv4\pmod{r+1}\).
Since \(r+1\ge5\), we have \(b=4\) and hence \(e=4\).
By \cref{thm:general}(ii), \(n/g\mid q^2+1\) with
\(g=\gcd(n,q^2-1)\le2\).
It remains to consider \(g=2\). Then \(q\) is odd, so
\(4\mid q^2-1\) and hence \(4\nmid n\).
Thus \(n/2\) is an odd divisor of the even integer \(q^2+1\),
which implies \(n\mid q^2+1\).

\emph{(ii)}
Here \(b\equiv6\pmod{r+1}\).
If \(r+1=5\), then \(b=1\), contradicting \(e\mid b\).
Thus \(r+1\ge7\), so \(b=6\) and \(e\in\{3,6\}\).
By \cref{thm:general}(ii), \(g\le p_e=3\), so \(g\mid\gcd(n,6)\).
Conversely, every \(n\)th root of unity of order dividing \(6\)
has degree at most two, so it belongs to \(\mu_g\) by the same
theorem. Thus \(g=\gcd(n,6)\le3\) and \(6\nmid n\).
The claims now follow from \(n/g\mid\Phi_e(q)\), since
\(\Phi_3(q)=q^2+q+1\) and \(\Phi_6(q)=q^2-q+1\).
\end{proof}

\subsection{Linear Bounds for Odd Locality}\label{sec:odd-locality}

For odd \(r\), \cref{cor:linear}(i) settles the case of odd \(d\).
For even \(d\), we study codewords formed from two or four
scalar multiples of a common block to obtain a linear bound
with one possible exception.

\begin{theorem}\label{thm:odd-length}
\pdfbookmark[3]{Theorem \thetheorem. Linear bounds for odd locality}{nav-thm:odd-length}
Let \(C\) be a cyclic Singleton-optimal \((n,k,d;r)_q\)-LRC
with \(d\ge5\), odd \(r\ge3\), and the repair groups in \eqref{eq:groups}.
If \(d\) is odd, then \(n\mid q-1\).
For even \(d\), unless \((d,r)=(8,3)\) and \(q\equiv3\pmod4\),
we have
\[
 n\le
 \begin{cases}
  2q+d-4, & d\equiv2\pmod4,\\
  (d/2)(q+1), & 4\mid d.
 \end{cases}
\]
For \(d=6\), either \(n\mid q-1\) or \(n\mid2(q+1)\).
\end{theorem}

\begin{proof}
\prooftarget{thm:odd-length}%
\pdfbookmark[4]{Proof of Theorem \ref{thm:odd-length}}{nav-proof-odd-length}
If \(d\) is odd, then \(r+1\nmid d\), so \cref{cor:linear}(i)
applies. Assume that \(d\) is even and exclude the stated exception.
By \cref{prop:char}, \(\gcd(n,q)=1\). Thus \(X^n-1\) is square-free
and \(q\) is odd since \(2\mid n\).

When \(r=3\) and \(4\mid d\), we apply \cref{cor:basefield}.
If \(d=8\) and \(q\equiv1\pmod4\), then \(n\le4(q+1)\).
If \(d\ge12\), then \(n\le4q+d-8\le(d/2)(q+1)\).
In all other cases, \(\ord_n(q)=\ord_{r+1}(q)=e\)
by \cref{thm:general}(i). If \(e=1\), then \(n\mid q-1\),
so we may assume \(e>1\).

Let \(t\in\{2,4\}\) divide both \(r+1\) and \(d\), and put \(N=n/t\).
To bound \(N\), we look for words in \(C\) whose \(t\) blocks
are scalar multiples of a single word of length \(N\).
Choose \(\theta\in\F_q\) with \(\theta^t=1\) and
\(\theta\ne\lambda^{(r+1)/t}\), and put
\[
 W=\frac{X^n-1}{X^N-\theta}
   =\sum_{i=0}^{t-1}\theta^{t-1-i}X^{iN}
 \qquad\text{and}\qquad f=\gcd(g_C,X^N-\theta).
\]
For \(z\in\F_q[X]\) with \(\deg z<N\), the \(t\) blocks of \(zW\)
are \(\theta^{t-1-i}z\) for \(0\le i<t\), so \(\wt(zW)=t\wt(z)\).
Since \(X^n-1\) is square-free, \(g_C/\gcd(g_C,W)=f\).
Thus \(zW\in C\) if and only if \(f\mid z\).

If \(s=\deg f=d/t-1\ge2\), then the length-\(N\) code of multiples
of \(f\) has dimension \(N-s\ge1\). Every nonzero word \(z\) of
this code satisfies \(t\wt(z)=\wt(zW)\ge d\) since
\(0\ne zW\in C\). The code therefore has minimum distance at least
\(d/t=s+1\) and is MDS.
Shortening its dual on \(s-2\) coordinates yields an
\([N-s+2,2]_q\) MDS code. As in \cref{cor:basefield},
\(N-s+2\le q+1\), whence \(n\le tq+d-2t\).

To compute \(\deg f\), recall that each root \(\alpha\) of
\(F_\gamma\) satisfies \(\alpha^\ell=\gamma\), so
\(\alpha^N=\gamma^{(r+1)/t}\).
Exactly \((r+1)/t\) elements \(\gamma\in\mu_{r+1}\) satisfy
\(\gamma^{(r+1)/t}=\theta\), and our choice of \(\theta\)
excludes \(\lambda\). By \eqref{eq:factor} and \eqref{eq:degrees},
each such \(\gamma\) contributes \(a\) roots to \(f\), plus one
more if \(\gamma\in\mathcal G\). Thus
\[
 \deg f=\frac{a(r+1)}{t}+j,\qquad\text{where}\quad
 j=|\mathcal S|\quad\text{and}\quad
 \mathcal S=\{\gamma\in\mathcal G:\gamma^{(r+1)/t}=\theta\}.
\]

Suppose first that \(r+1\mid d\) and \(r+1\equiv4\pmod8\).
Then \(r+1\ge12\), \(b=r-1\), and \(d=(a+1)(r+1)\).
Let \(\beta\) be the unique root of \(D\), so \(j_\beta=a\)
whereas \(j_\gamma=a+1\) for \(\gamma\in\mathcal G\). We take
\(t=4\) and show that \(\beta^{(r+1)/4}\ne\lambda^{(r+1)/4}\).

By \cref{lem:mult} with \(T=q\), the group \(\mu_{r+1}\cap\F_q^*\)
containing \(\beta,\lambda\) has order two or four.
The odd power \((r+1)/4\) permutes it, so we can take
\(\theta=\beta^{(r+1)/4}\ne\lambda^{(r+1)/4}\).
It follows that \(j=(r+1)/4-1\), so \(\deg f=d/4-1\ge2\)
and \(n\le4q+d-8\le(d/2)(q+1)\).

In all remaining cases, take \(t=2\) and
\(\theta=-\lambda^{(r+1)/2}\).
Since \(b\) is even by \eqref{eq:h}, \eqref{eq:signs} reduces to
\(j\in\{b/2,b/2+1\}\).
If \(j=b/2\), then \(\deg f=d/2-1\ge2\), so
\(n\le2q+d-4\le(d/2)(q+1)\).
For \(d=6\), the bound \(n\le2(q+1)\) alone does not settle
the divisibility assertion.

To distinguish the two possible values of \(j\), we show
that \(e\mid j\). Let \(\gamma\) be any root of \(G\) of degree
less than \(e\) over \(\F_q\). Then \(\gamma\in E_{t'}\) for
some prime \(t'\mid e\), since \(\F_q(\gamma)\) is a proper
subfield of \(\F_{q^e}\).
Since \(\mathcal G\cap E_{t'}\ne\varnothing\),
\cref{lem:orbits}(i) implies \(c_{t'}>2\).
By \eqref{eq:c-range}, we must have \(b=r-1\) and \(c_{t'}\le4\).
Both \(r+1\) and \(q^{e/t'}-1\) are even, so their greatest
common divisor \(c_{t'}\) is even and hence equals four.

Thus \(4\mid(r+1)\), and \(b=r-1\) implies \(r+1\mid d\)
by \eqref{eq:h}. We have already treated \(r+1\equiv4\pmod8\)
in this case, so \(8\mid(r+1)\).
The group \(\mu_{r+1}\cap E_{t'}\) has order four and hence
equals \(\mu_4\). It contains both \(\gamma\) and \(\lambda\).
Since \(4\mid(r+1)/2\), we have
\(\gamma^{(r+1)/2}=\lambda^{(r+1)/2}=1\).
Hence \(\gamma^{(r+1)/2}\ne\theta\), so \(\gamma\notin\mathcal S\).
This excludes all roots of degree less than \(e\) from
\(\mathcal S\). Since \(G\in\F_q[Y]\) and
\(\theta\in\F_q\), Frobenius preserves \(\mathcal S\).
All \(j\) elements have degree \(e\), so their orbits have
size \(e\) and \(e\mid j\).

Suppose \(e>2\). Then \(\sigma_{q^2}\) is nonidentity since
\(\ord_n(q)=e\). As \(q\) is odd, \(8\mid q^2-1\).
If \(8\mid(r+1)\), this multiplier would fix at least eight
positions in \(R_0\), contradicting \cref{lem:mult}.
Thus \(8\nmid(r+1)\), so the preceding argument rules out
every root of \(G\) of degree less than \(e\).
By \cref{lem:orbits}(iii), \(j=b/2\) and \(2e\mid b\).
Hence \(n\le2q+d-4\) by the bound for \(j=b/2\) above.
The case \(d=6\) cannot occur here. Indeed, \(r+1\ne4\)
since \(\ord_4(q)\le2\), so \(r+1\ge6\). For \(d=6\),
\eqref{eq:h} would then imply \(b=4\), contrary to \(2e\mid b\).

It remains to consider \(e=2\). Then \(j\) is even, so
\(4\mid b\) forces \(j=b/2\).
Put \(g=\gcd(n,q-1)\), which is also even.
Since \(n\mid(q-1)(q+1)\) and \(\gcd(n/g,(q-1)/g)=1\),
we have \(n/g\mid q+1\).

Suppose first that \(a\ge1\), so \(d\ge r+3\).
If \(r+1\nmid d\), then \(g\le2\) by \cref{thm:general}(ii),
so \(n\mid2(q+1)\). If \(r+1\mid d\), the bound on \(g\) is
\(g\le4\), whence \(n\le4(q+1)\). This suffices when \(4\mid d\)
since \(d\ge2(r+1)\ge8\). Otherwise \(r+1\equiv2\pmod4\) and
\(b=r-1\) is divisible by four, so \(j=b/2\).

Finally, suppose \(a=0\). Then \(b=d-2\) and \(\deg f=j\).
If \(d\equiv2\pmod4\), then \(4\mid b\), so \(j=b/2\).
To handle \(4\mid d\) and the divisibility assertion for \(d=6\),
we prove \(g\le j\) by contradiction.

Since \(a=0\), only the elements of \(\mathcal S\) contribute
roots to \(f\) by \eqref{eq:degrees}. Thus each root \(\alpha\)
of \(f\) satisfies \(\alpha^\ell\in\mathcal S\), so
\(\alpha^\ell\notin\F_q\) by the degree calculation above.
Hence \(\alpha\in\mu_n\subseteq\F_{q^2}\) has degree two over
\(\F_q\).
Choose one root \(\alpha_i\) from each of the \(j/2\) conjugate
pairs. Since \(\alpha_i^{n/g}\in\mu_g\subseteq\F_q\),
the two roots in each pair have the same \((n/g)\)th power.
Hence \(f\) divides
\[
 z(X)=\prod_{i=1}^{j/2}(X^{n/g}-\alpha_i^{n/g})\in\F_q[X].
\]
If \(g>j\), then \(\deg z=jn/(2g)<N\).
As a polynomial in \(X^{n/g}\), \(z\) has at most \(j/2+1\)
terms. Thus \(0\ne zW\in C\) has weight at most
\(j+2\le d/2+2<d\), a contradiction.

Hence \(g\le j\le d/2\), so \(n\le(d/2)(q+1)\).
For \(d=6\), the even integer \(g\le3\) must equal two,
so \(n\mid2(q+1)\).
\end{proof}

\subsection{Exact Maximum Lengths When \texorpdfstring{\(r+1\mid q^2-1\)}{r+1 divides q squared minus 1}}\label{sec:exact}

We now combine \cref{thm:general} with known constructions
\cite{TBGC16,CXHF18,QZF21} to determine the maximum length in
several cases where \(r+1\mid q^2-1\), so \(e\in\{1,2\}\).

By \eqref{eq:h}, \(d-2=a(r+1)+b\) with \(0\le b<r\), so
\(d\not\equiv1\pmod{r+1}\). Since \(k\ge r\), equality in \eqref{eq:singleton} implies
\[
 n\ge d+r-1=(a+1)(r+1)+b.
\]

Fix \(n=(r+1)\ell\ge d+r-1\)
with \(\gcd(n,q)=1\), and let \(\alpha\) be a primitive \(n\)th root of unity. Put \(L=(r+1)\mathbb Z_n\). Suppose there is 
an interval \(I\) of \(d-1\) consecutive residues modulo \(n\)
such that \(qI=I\) and \(|I\cap L|=a+1\).
Since \(qL=L\), the set \(Z=L\cup I\) defines a cyclic code \(C\)
over \(\F_q\) with generator \(\prod_{j\in Z}(X-\alpha^j)\).

The factor \(X^\ell-1\) corresponding to \(L\) forces the
coordinates in each \(R_i\) to sum to zero, so the locality
is at most \(r\). Since \(|Z|=\ell+d-1-(a+1)\), we have
\[
 k=n-|Z|=r(\ell-a)-b \qquad\text{and}\qquad
 n-k-\lceil k/r\rceil+2=d.
\]
The BCH bound on \(I\) ensures \(d(C)\ge d\), while
\eqref{eq:singleton} rules out a larger distance.

If \(\mathbb Z_n\setminus Z\) contains \(r\) consecutive residues,
so does the defining set \(-(\mathbb Z_n\setminus Z)\) of
\(C^\perp\). The BCH bound then yields \(d(C^\perp)\ge r+1\), so
the locality is exactly \(r\).

\Needspace{5\baselineskip}
\begin{theorem}\label{thm:split}
\pdfbookmark[3]{Theorem \thetheorem. All possible lengths when r+1 divides q-1}{nav-thm:split}
Suppose \(r+1\mid q-1\), \(d\not\equiv1\pmod{r+1}\), and
either \(r\ge4\) or \(r+1\nmid d\).
A cyclic Singleton-optimal LRC over \(\F_q\) with minimum
distance \(d\), locality \(r\), and the repair groups
in \eqref{eq:groups} exists at length \(n\) if and only if
\[
 r+1\mid n\mid q-1 \qquad\text{and}\qquad n\ge d+r-1.
\]
In particular, such a code exists for some \(n\) if and only
if \(q\ge d+r\), in which case \(N_{\rm cyc}=q-1\).
\end{theorem}
\begin{proof}
\prooftarget{thm:split}%
\pdfbookmark[4]{Proof of Theorem \ref{thm:split}}{nav-proof-split}
Necessity follows from \eqref{eq:groups}, \cref{thm:general}(i)
with \(e=1\), and the lower bound on \(n\).

Conversely, take \(I=\{0,1,\ldots,d-2\}\).
Then \(qI=I\) since \(n\mid q-1\), and
\(I\cap L=\{j(r+1):0\le j\le a\}\).
The last \(r\) residues \(n-r,\ldots,n-1\) lie outside \(L\)
since \(r+1\mid n\), and outside \(I\) since \(n-r\ge d-1\).
Thus the construction applies. Finally, \(q-1\) meets
the lower bound if and only if \(q\ge d+r\).
\end{proof}

\begin{remark}\label{rem:exception}
The restriction \(r\ge4\) or \(r+1\nmid d\) in
\cref{thm:general,thm:split} is essential. Over \(\F_{41}\), let
\[
 g_C(X)=(X^{21}-1)(X-9)(X^2-8X-1)(X^2+16X+1).
\]
Since \(g_C\mid X^{84}-1\) and \(\deg g_C=26\), it generates
a cyclic \([84,58]_{41}\) code \(C\).
The factor \(X^{21}-1\) forces the coordinates in each \(R_i\)
to sum to zero. Thus the support of a nonzero word of weight
at most seven meets at most three groups, each in at least two
positions.

Extend the support to a set \(S\) of seven positions with
intersection sizes \((4,3)\) if the support meets at most two
groups, and \((3,2,2)\) otherwise. In either case, exactly one
repair group meets \(S\) in three positions. By a cyclic shift, we
may assume that these positions are \(\{0,21,42\}\).
The other four positions form a full group
or two pairs in distinct groups. This leaves
\(20+\binom{20}{2}\binom{4}{2}^2=6860\) sets \(S\).
For each \(S\), row reduction over \(\F_{41}\) shows that the
seven residues \(X^j\bmod g_C\) with \(j\in S\) are linearly
independent. Hence no such \(S\) supports a nonzero codeword,
so \(d(C)\ge8\). By \eqref{eq:singleton}, \(d(C)=8\) and the
locality is exactly three. Thus \(C\) is Singleton-optimal,
yet \(4\mid40\) and \(84>40\).
\end{remark}

Let \(N_{\rm gen}\) denote the maximum length for general
Singleton-optimal LRCs with disjoint repair groups of size \(r+1\).
Fix \(d,r\) with \(5\le d\le r+1\). As \(q\to\infty\) through
prime powers with \(r+1\mid q-1\),
\begin{equation}\label{eq:gap}
 \frac{N_{\rm gen}}{N_{\rm cyc}}
 =\Omega_{d,r}\bigl(q^{1/\lfloor(d-3)/2\rfloor}\bigr).
\end{equation}
Indeed, for \(q\ge d+r\), we have \(N_{\rm cyc}=q-1\) by \cref{thm:split},
whereas Guruswami et al.\ \cite[Theorem~16]{GXY19} construct
codes of length \(\Omega_{d,r}(q^{1+1/\lfloor(d-3)/2\rfloor})\).
Their locality is exactly \(r\) for sufficiently large \(q\),
since \(k\to\infty\) and eventually
\(\lceil k/(r-1)\rceil>\lceil k/r\rceil\) in \eqref{eq:singleton}.
For \(d\in\{5,6\}\), the ratio in \eqref{eq:gap} grows at least
linearly in \(q\).

We next consider \(e=2\). For \(n\mid q+1\), the condition
\(qI=I\) reduces to \(I=-I\).

\Needspace{11\baselineskip}
\begin{theorem}\label{thm:quad}
\pdfbookmark[3]{Theorem \thetheorem. Maximum lengths dividing q+1}{nav-thm:quad}
Suppose \(r+1\mid q^2-1\) and \(r+1\nmid q-1\).
Write \(d-2=a(r+1)+b\) with \(a\ge1\) and \(0\le b\le r-2\).
If \(d\) is even, assume \(q\not\equiv3\pmod4\) and put
\(N=q+1\). If \(d\) is odd, let \(N\) be the largest odd
divisor of \(q+1\).
\begin{enumerate}
\setlength{\itemsep}{2pt}
\item[(i)] If a cyclic Singleton-optimal \((n,k,d;r)_q\)-LRC
with the repair groups in \eqref{eq:groups} exists, then
\[
 2\mid b,\qquad r+1\mid n\mid N,\qquad\text{and}\qquad n\ge d+r-1.
\]
\item[(ii)] These conditions are sufficient if \(b=0\) or
\(\ell=n/(r+1)\ge a+3\).
\end{enumerate}
Whenever such a code exists, \(N_{\rm cyc}=N\).
\end{theorem}
\begin{proof}
\prooftarget{thm:quad}%
\pdfbookmark[4]{Proof of Theorem \ref{thm:quad}}{nav-proof-quad}
\emph{(i)}
We already have \(r+1\mid n\) and \(n\ge d+r-1\).
As \(e=2\) and \(b\le r-2\), \(b\) is even by
\cref{lem:orbits}(ii). It remains to prove \(n\mid N\).
Put \(g=\gcd(n,q-1)\). Since \(d\ge r+3\) and \(r+1\nmid d\),
we have \(n/g\mid q+1\) and \(g\le2\) by \cref{thm:general}(ii).

If \(d\) is odd, then \(a\) and \(r+1\) are odd by \eqref{eq:h}.
Thus \(r\) is even, and \cref{lem:subfields}(i) with \(t=2\)
yields \(g=g_2\le1+((a-1)\bmod2)=1\).
Whenever \(g=1\), we have \(n\mid q+1\) and \(\gcd(n,q-1)=1\),
so \(n\) is odd and divides \(N\).

If \(g=2\), then \(d\) is even and \(q\) is odd, so
\(q\equiv1\pmod4\) by hypothesis. Since \(4\mid q-1\) but
\(4\nmid n\), the integer \(n/2\) is an odd divisor of the
even integer \(q+1\). Hence \(n\mid q+1=N\).

\emph{(ii)}
Assume the conditions in part~(i). Since \(n\mid q+1\), we
seek an interval \(I=-I\) containing exactly \(a+1\) multiples
of \(r+1\). We extend the interval from \(j(r+1)\) to
\((j+a)(r+1)\) by \(b/2\) positions at each end and set
\[
 I=\{j(r+1)-b/2,\ldots,(j+a)(r+1)+b/2\}\subseteq\mathbb Z_n.
\]
This interval has \(d-1\) elements. Its endpoints sum to
\((2j+a)(r+1)\), so it suffices to solve \(2j+a\equiv0\pmod\ell\).

If \(\ell\) is odd, the congruence is solvable.
If \(\ell\) is even, then \(N\) is even, so \(d\) is even.
Since \(4\nmid N\) and \((r+1)\ell\mid N\), \(r+1\) is odd.
Thus \(a\) is even by \eqref{eq:h}, as \(b\) is even.
In either case we can choose \(j\) so that \(qI=-I=I\).

To show that the locality is exactly \(r\), it suffices to exhibit
\(r\) consecutive residues outside \(L\cup I\).
If \(b=0\), the last element of \(I\) belongs to \(L\),
so the next \(r\) residues suffice.
If \(b>0\) and \(\ell\ge a+3\), the complement of \(I\)
contains at least two multiples of \(r+1\). We take the
\(r\) residues between two successive such multiples.

Finally, suppose a length \(n<N\) is attainable.
Then \(n\mid N\) by part~(i), so
\(N/(r+1)\ge2\ell\ge2(a+1)\ge a+3\), since \(a\ge1\).
Thus \(N\) itself is attainable by part~(ii).
It follows that \(N_{\rm cyc}=N\) whenever defined.
\end{proof}

The conditions in \cref{thm:quad}(i) need not suffice when
\(b>0\) and \(\ell=a+2\). For example, if \((q,r,d)=(29,5,22)\),
then \(a=3\), \(b=2\), and only \(n=30\) satisfies these conditions.
Such a code would have dimension \(8\) by \eqref{eq:singleton}.
If \(X^6-1\mid g_C\), the five coordinates in each residue class
modulo \(6\) would sum to zero, contradicting locality \(5\).
Thus the check polynomial \((X^{30}-1)/g_C\) shares a factor
with \(X^6-1\). Since \(29\equiv-1\pmod{30}\), all irreducible
factors of \(X^{30}-1\) over \(\F_{29}\) are quadratic except
\(X-1\) and \(X+1\). The check polynomial has even degree,
so it contains both linear factors or neither. Hence it is
divisible by some \(f\in\{X^2-1,X^2+X+1,X^2-X+1\}\).
But the codeword \((X^{30}-1)/f\) has weight \(15\) if \(f=X^2-1\)
and \(20\) otherwise, since \(X^3\mp1=(X\mp1)(X^2\pm X+1)\).
This contradicts \(d=22\).

\section{Upper Bounds and Exact Maximum Lengths for
	\texorpdfstring{\(5\le d\le7\)}{5 ≤ d ≤ 7}}\label{sec:small}

For \(d=5\) and \(r=2\), Chen et al.\
\cite[Corollary~4(i)]{CFXHF21} proved \(n\le q+1\) for general
Singleton-optimal LRCs with disjoint repair groups.
The cyclic codes of Chen et al.\ \cite[Theorem~10]{CXHF18}
attain this bound for \(q=2^{2s+1}\), \(s\ge1\), by taking
\(n=q+1\) and \(k=2(n/3-1)\).

In this section, we study the maximum length of cyclic
Singleton-optimal LRCs for \(5\le d\le7\). When \(d\le r+1\),
\cref{thm:general}(ii) does not apply, so we derive further
restrictions on \(n\) from the syndromes of words of weight two.

For \(d=5\) and \(r=2\), we can determine all attainable
lengths. By \cref{prop:char}, no such cyclic code exists
if \(3\mid q\). Otherwise, let \(N=q-1\) if \(q\equiv1\pmod3\),
and let \(N\) be the largest odd divisor of \(q+1\) if
\(q\equiv-1\pmod3\). Since \(a=1\) and \(b=0\),
\cref{thm:split,thm:quad} imply that a length \(n\) is
attainable if and only if
\[
3\mid n\mid N \qquad\text{and}\qquad n\ge6.
\]

\subsection{Upper Bounds for Small Minimum Distances}\label{sec:pairs}

We first derive a common divisibility condition for \(d=5\)
and \(d=7\) when \(r\ge d-1\). For \(d\in\{5,6\}\), we then
focus on even \(r\ge6\), since no other locality admits
superlinear lengths (see the proof of \cref{thm:allfive}).

\begin{theorem}\label{thm:small}
\pdfbookmark[3]{Theorem \thetheorem. Length bounds for d = 5, 6, and 7}{nav-thm:small}
Let \(C\) be a cyclic Singleton-optimal \((n,k,d;r)_q\)-LRC
with the repair groups in \eqref{eq:groups}. Then the following hold.
\begin{enumerate}
\setlength{\itemsep}{2pt}
\item[\hyperlink{proof.small.i}{\textcolor{black}{(i)}}] Suppose \(d\in\{5,7\}\) and \(r\ge d-1\).
If \(r+1\) has a prime divisor \(s\not\equiv1\pmod{d-2}\),
then \(n\mid q-1\).

\item[\hyperlink{proof.small.ii}{\textcolor{black}{(ii)}}] Suppose \(d=5\) and \(r\ge6\) is even.
Then \(n\le(q^2+q+1)/7\). If \(r+1\nmid q-1\), then
\(n\mid q^2+q+1\) and \(\gcd(n,q-1)=1\).

\item[\hyperlink{proof.small.iii}{\textcolor{black}{(iii)}}] Suppose \(d=6\) and \(r\ge6\) is even.
If \(r+1\nmid q^2+1\), then
\[
 n\mid q^2-1 \qquad\text{and}\qquad n\le\frac{2(q^2-1)}{r}.
\]
The condition \(r+1\nmid q^2+1\) holds whenever \(r+1\) has
a prime divisor \(s\equiv3\pmod4\).
If \(r+1\mid q^2+1\), then \(n=O_r(q^{5/2})\).
\end{enumerate}
\end{theorem}

\begin{proof}
\prooftarget{thm:small}%
\pdfbookmark[3]{Proof of Theorem \ref{thm:small}}{nav-proof-small}
In all three parts, \(r\ge4\) and \(d\le r+1\).
By \cref{prop:char} and \eqref{eq:h}, we have \(p\nmid n\),
\(a=0\), and \(h=b=d-2\). By \cref{thm:general}(i),
\(e=\ord_{r+1}(q)=\ord_n(q)\), so \(n\mid q^e-1\).

We express syndromes in terms of the roots of \(F\).
Write \(F=\prod_{i=1}^{N_F} M_{\alpha_i}\), where
\(M_\alpha\) denotes the minimal polynomial of \(\alpha\) over \(\F_q\).
Since \(p\nmid n\), \(X^n-1\) is square-free, so these factors
are distinct and coprime to \(X^\ell-\lambda\).
For \(z\in A\), we have \(X^\ell-\lambda\mid z(X)\).
Thus \(z\in C\) if and only if \(F\mid z(X)\) by \eqref{eq:factor}.
Since \(M_{\alpha_i}\mid z(X)\) exactly when \(z(\alpha_i)=0\),
evaluation at the \(\alpha_i\) has kernel \(C\) on \(A\).
It therefore induces an injective \(\F_q\)-linear map
\[
 A/C\longrightarrow\prod_{i=1}^{N_F}\F_q(\alpha_i),
 \qquad z+C\longmapsto\bigl(z(\alpha_i)\bigr)_{i=1}^{N_F}.
\]
By linearity and injectivity, two syndromes are proportional
over \(\F_q\) if and only if their tuples are proportional over
\(\F_q\). We use these tuples to represent syndromes.
If \(F=M_\alpha\), then \(\alpha^n=1\) and
\(\alpha^j\notin\F_q^*\) for \(0<j<n\) by \eqref{eq:order}.
Hence \(\langle\alpha\rangle\cap\F_q^*=\{1\}\), so
\begin{equation}\label{eq:irred-order}
 \ord(\alpha)=n \qquad\text{and}\qquad \gcd(n,q-1)=1.
\end{equation}

Since \(a=0\), the map
\(\alpha\mapsto\alpha^\ell\) is a bijection from the roots of
\(F\) to those of \(G\) by \eqref{eq:degrees}.
It commutes with Frobenius, so for \(e>1\) and \(b\le r-2\)
all irreducible factors of \(F\) have degree \(e\) by \cref{lem:orbits}(ii).

\MakeLinkTarget*{proof.small.i}%
\pdfbookmark[4]{Theorem \ref{thm:small}(i), d = 5 and 7}{nav-proof-small-i}
\emph{(i)}
Let \(d\in\{5,7\}\) and \(r\ge d-1\).
If \(e=1\), then \(n\mid q-1\).

Suppose \(e>1\). If \(r=d-1\), then \(b=r-1\), so \(D\)
is linear by \cref{prop:components}(ii). Its root and
\(\lambda\) are distinct \(d\)th roots of unity in \(\F_q\).
Since \(d\) is prime, at least one has order \(d\), contrary
to \(e=\ord_d(q)>1\).

Thus \(r\ge d\) and \(b\le r-2\). By \cref{lem:orbits}(ii)
and the bijection above, every irreducible factor of \(F\)
has degree \(e\). Since \(\deg F=d-2\) is prime and \(e>1\), we have
\(e=d-2\) and \(F=M_\alpha\) for some \(\alpha\in\F_{q^e}\).
By \eqref{eq:irred-order}, \(\ord(\alpha)=n\) and
\(\gcd(n,q-1)=1\). Since \(n\mid q^e-1=(q-1)\Phi_e(q)\),
it follows that \(n\mid\Phi_e(q)\).
For each prime \(s\mid n\), we have \(\ord_s(q)\mid e\)
and \(\ord_s(q)>1\) since \(s\nmid q-1\). As \(e\) is prime,
\(d-2=e=\ord_s(q)\mid s-1\). In particular, every prime
divisor of \(r+1\) is congruent to \(1\) modulo \(d-2\),
which proves \cref{thm:small}(i).

\MakeLinkTarget*{proof.small.ii}%
\pdfbookmark[4]{Theorem \ref{thm:small}(ii), d = 5}{nav-proof-small-ii}
\emph{(ii)}
Let \(d=5\) and let \(r\ge6\) be even. If \(e=1\), then
\(q\ge r+2\ge8\), so \(n\le q-1\le\Phi_3(q)/7\).
Suppose \(e>1\), equivalently \(r+1\nmid q-1\).
By the proof of part~(i), \(e=3\), \(F=M_\alpha\),
\(n\mid\Phi_3(q)\), and \(\gcd(n,q-1)=1\).
It remains to prove that
\(\Phi_3(q)/n\ge7\). Put \(U=\F_q^*\langle\alpha\rangle\).
By \eqref{eq:irred-order}, the cyclic group \(\F_{q^3}^*/U\)
has order \(J=\Phi_3(q)/n\). We show that the \(q\)th power
map on this quotient has order three.

Indeed, \(\omega=\alpha^\ell\) has order \(r+1\), and
\(\lambda=1\) since \(\gcd(r+1,q-1)=1\).
If the map fixed \((1-\omega)U\), then
\(1-\omega^q=c\alpha^i(1-\omega)\) for some
\(c\in\F_q^*\) and \(i\in\mathbb Z_n\). The words
\(1-X^{q\ell}\) and \(cX^i(1-X^\ell)\) in \(A\) would then have
the same syndrome. By \cref{lem:pair-period}(i), their supports
\(\{0,q\ell\}\) and \(\{i,i+\ell\}\) would coincide modulo \(n\).
Consequently, \(q\ell\equiv\pm\ell\pmod n\), or equivalently,
\(q\equiv\pm1\pmod{r+1}\), contrary to \(e=3\).
Thus the map is nontrivial and its third iterate is the identity.
It follows that \(3\mid\varphi(J)\), since the quotient is cyclic.
Hence \(J\ge7\), as required.

\MakeLinkTarget*{proof.small.iii}%
\pdfbookmark[4]{Theorem \ref{thm:small}(iii), d = 6}{nav-proof-small-iii}
\emph{(iii)}
Let \(d=6\) and let \(r\ge6\) be even. Then \(h=b=4\).
If \(e=1\), then \(n\mid q-1\), so \(n\mid q^2-1\) and
\(n\le q-1\le2(q^2-1)/r\) since \(r\le q-2\).

Suppose \(e>1\). Since \(b=4\le r-2\), we have \(e\mid4\)
by \cref{lem:orbits}(ii). Thus \(e\in\{2,4\}\), and every
irreducible factor of \(F\) has degree \(e\).
Now \(c_2=\gcd(r+1,q^{e/2}-1)\) is odd and at most two
by \eqref{eq:c-range}, so \(c_2=1\).
Hence \(\lambda=1\) and \(r+1\mid q^{e/2}+1\).
Since \(r+1>2\), we have \(r+1\mid q^2+1\) if and only if
\(e=4\). In this case every prime \(s\mid(r+1)\) is odd and
satisfies \(\ord_s(q)=4\), so \(s\equiv1\pmod4\).

For \(e=2\), write \(F=M_\alpha M_\beta\).
To count syndromes up to multiplication by elements of
\(\F_q^*\), we first show that
\(\alpha^\ell\) and \(\beta^\ell\) both have order \(r+1\).
Otherwise, interchanging \(\alpha\) and \(\beta\) if necessary,
let \(s_0=\ord(\alpha^\ell)<r+1\). Then \(2s_0<r+1\) since \(r+1\) is odd.
Put \(u=X^{s_0\ell}-1\). Since \(k=r\ell-4\ge r\), we have
\(\ell\ge2\). Thus the words \(u\),
\(X^{s_0\ell}u\), and \(Xu\) in \(A\) are linearly independent and
supported on \(\{0,s_0\ell,2s_0\ell,1,1+s_0\ell\}\).
All three vanish at \(\alpha\). Since \(\beta\) has degree two,
some nonzero \(\F_q\)-linear combination also vanishes at \(\beta\).
This combination is a nonzero codeword of weight at most five, a contradiction.

Put \(g=\gcd(n,q-1)\). For \(0\le j<g\) and \(1\le t\le r/2\),
consider
\[
 w_{j,t}=X^{jn/g}(X^{t\ell}-X^{-t\ell})\in A,
\]
with exponents taken modulo \(n\). Since \(\gcd(g,r+1)=1\),
we have \(g\mid\ell\), and \(n/g=(r+1)\ell/g\) has additive
order \(g\) modulo \(\ell\). Thus distinct \(j\) correspond to
distinct groups.
Since the pairs \(\{t,-t\}\) are distinct modulo \(r+1\),
the \(gr/2\) syndromes are pairwise nonproportional by
\cref{lem:pair-period}(i).

Since \(g\mid q-1\) and \(r+1\mid q+1\), each
\(\xi\in\{\alpha,\beta\}\) satisfies
\(\xi^{n/g}\in\F_q^*\) and \((\xi^\ell)^q=\xi^{-\ell}\).
Hence \(w_{j,t}(\xi)^q=-w_{j,t}(\xi)\), and
\(w_{j,t}(\xi)\ne0\) since \(2t<r+1\).
Thus all entries lie in the same one-dimensional
\(\F_q\)-space \(\{z\in\F_{q^2}:z^q=-z\}\).
Scale each syndrome by an element of \(\F_q^*\) so that all
first entries coincide. Since the syndromes are pairwise
nonproportional, their second entries are then distinct.
These entries are nonzero, so \(gr/2\le q-1\).
Combining this inequality with \(n\mid(q-1)(q+1)\) and
\(g=\gcd(n,q-1)\), we obtain
\[
 \frac{n}{g}\mid q+1 \qquad\text{and}\qquad \frac{q-1}{g}\ge\frac r2.
\]
Hence \(n\le2(q^2-1)/r\), as required when \(r+1\nmid q^2+1\).

It remains to bound \(n\) when \(e=4\). In this case \(F=M_\alpha\)
is irreducible of degree four. We bound \(n\) by comparing
the number of syndromes on a particular projective line with
the average over multiplicative translates of that line. Put \(L=\F_{q^4}\) and
\(\omega=\alpha^\ell\).
By \eqref{eq:irred-order}, \(\ord(\alpha)=n\) and \(\gcd(n,q-1)=1\).
Thus \(\omega\) has order \(r+1\) and degree four over \(\F_q\).
Let \(U=\F_q^*\langle\alpha\rangle\) and
\(j=[L^*:U]=(q+1)(q^2+1)/n\).

We represent the syndrome \(z+C\) of \(z\in A\) by
\(z(\alpha)/(\omega-1)\). This common scaling preserves
proportionality over \(\F_q\).
Since \(r+1\) is odd and \(\lambda=1\), every word of weight two
in \(A\) has a unique expression \(cX^i(X^{t\ell}-1)\) with
\(c\in\F_q^*\), \(i\in\mathbb Z_n\), and \(1\le t\le r/2\).
As \(c\) and \(i\) vary, \(c\alpha^i\) runs through \(U\).
By \cref{lem:pair-period}(i), the set of these syndromes is
the disjoint union
\[
 B=\bigsqcup_{t=1}^{r/2} b_tU
 \qquad\text{where}\quad b_t=\frac{\omega^t-1}{\omega-1}.
\]

Consider the projective line spanned by \(1\) and \(\omega\),
with representatives \(\mathcal L=\{1\}\cup\{\omega+x:x\in\F_q\}\).
We claim that exactly three of these representatives lie in \(B\).
Indeed, \(X^\ell-1\) has syndrome \(1\), and
\[
 z_x=(X^\ell-1)(X^\ell+x)=X^{2\ell}+(x-1)X^\ell-x
\]
has syndrome \(\omega+x\). Any word of weight two in \(A\)
with this syndrome must equal \(z_x\), since their difference
lies in \(C\) and has weight at most five. Thus \(\omega+x\in B\)
if and only if \(x\in\{0,1\}\).

For each coset \(V\in L^*/U\), put \(\nu(V)=|\mathcal L\cap V|\).
We have
\begin{equation}\label{eq:coset-sums}
 \sum_{V\in L^*/U}\nu(V)=q+1
 \qquad\text{and}\qquad
 \sum_{t=1}^{r/2}\nu(b_tU)=3.
\end{equation}
For each \(x\in\mathcal L\), \(vx\) runs through \(L^*\) as
\(v\) does. Since \(B\) consists of \(r/2\) of the \(j\) cosets,
the mean of \(|v\mathcal L\cap B|\) is \(r(q+1)/(2j)\).
We bound the deviation from this mean at \(v=1\).

Lift each nontrivial character \(\chi\) of \(L^*/U\) to \(L^*\) and set
\(\chi(0)=0\). The Dirichlet character \(f\mapsto\chi(f(\omega))\)
modulo \(M_\omega\) is primitive because \(M_\omega\) is
irreducible. It is even because \(\F_q^*\subseteq U\) and \(\chi\)
is trivial on \(U\). As \(\deg M_\omega=4\),
we have \(L(u,\chi)=(1-u)(1-\beta_1u)(1-\beta_2u)\) with
\(|\beta_1|=|\beta_2|=\sqrt q\) by \cite[Eqs.~(3.34)--(3.36)]{KR14}.
The monic linear polynomials are \(X+x\) with \(x\in\F_q\).
Comparing coefficients of \(u\), we obtain
\(1+\sum_{x\in\F_q}\chi(\omega+x)=-(\beta_1+\beta_2)\).
Hence
\[
 \left|\sum_{V\in L^*/U}\nu(V)\chi(V)\right|
 =\left|1+\sum_{x\in\F_q}\chi(\omega+x)\right|\le2\sqrt q.
\]
By Parseval's identity on \(L^*/U\),
\[
 \sum_{V\in L^*/U}\left(\nu(V)-\frac{q+1}{j}\right)^2
 =\frac1j\sum_{\chi\ne1}
 \left|\sum_{V\in L^*/U}\nu(V)\chi(V)\right|^2\le4q.
\]
By Cauchy--Schwarz, the sum of the deviations over the \(r/2\)
distinct cosets in \eqref{eq:coset-sums} satisfies
\[
 \left|3-\frac{r(q+1)}{2j}\right|\le \sqrt{2qr}.
\]
Substituting \(j=(q+1)(q^2+1)/n\), we obtain
\[
 n\le(q^2+1)\left(\frac6r+2\sqrt{\frac{2q}{r}}\right)
 =O_r(q^{5/2}).\qedhere
\]
\end{proof}

In \cref{thm:small}(i), the existence of a prime divisor
\(s\not\equiv1\pmod{d-2}\) of \(r+1\) forces \(r+1\mid n\mid q-1\).
Since \(r\ge4\) and \(5\le d\le r+1\), \cref{thm:split} shows
that the possible lengths are precisely the integers
\(n\ge d+r-1\) satisfying \(r+1\mid n\mid q-1\).
Thus a code exists if and only if \(r+1\mid q-1\) and
\(q\ge d+r\), in which case the maximum length is \(q-1\).

\subsection{Possible Lengths for \texorpdfstring{\(d=6\) and \(r=2\)}{d = 6 and r = 2}}\label{sec:six-two}

We now determine all attainable lengths for \(d=6\) and \(r=2\),
including those of repeated-root codes.

\begin{proposition}\label{prop:six-two}
\pdfbookmark[3]{Proposition \theproposition. Attainable lengths for d = 6 and r = 2}{nav-prop:six-two}
Let \(q=p^\nu\), and let \(Q\) be the largest odd divisor of \(q+1\).
For \(d=6\) and \(r=2\), a cyclic Singleton-optimal LRC over \(\F_q\)
with the repair groups in \eqref{eq:groups} exists at length \(n\)
if and only if \(n=3\ell\) for some integer \(\ell\ge3\) satisfying
one of the following conditions.
\begin{enumerate}
\setlength{\itemsep}{1pt}
\item[(i)] \(p=3\) and \(\ell\mid q-1\).
\item[(ii)] \(q\equiv1\pmod3\) and \(\ell\) satisfies
\[
 3\ell\mid q-1,\qquad \ell\mid Q,\qquad\text{or}\qquad \ell=p.
\]
\end{enumerate}
No such code exists if \(q=3\) or \(q\equiv2\pmod3\).
In all other cases, the maximum length is
\[
 N_{\rm cyc}=
 \begin{cases}
  3(q+1),&\text{if }p=2\text{ and }2\mid\nu,\\
  3(q-1),&\text{if }p=3\text{ and }\nu\ge2,\\
  3q,&\text{if }\nu=1\text{ and }p\equiv1\pmod3,\\
  3(q+1)/2,&\text{if }\nu\ge2\text{ and }q\equiv1\pmod{12},\\
  q-1,&\text{if }\nu\ge2\text{ and }q\equiv7\pmod{12}.
 \end{cases}
\]
\end{proposition}

\begin{proof}
Suppose first that such a code exists. By \eqref{eq:groups}
and \eqref{eq:h}, we have \(n=3\ell\), \(a=b=1\), and
\(k=2\ell-3\ge2\), so \(\ell\ge3\).
If \(p=3\), then \(\ell\mid q-1\) by \cref{prop:char}(i).

Now suppose \(p\ne3\). By \cref{prop:components}(ii), both \(G\) and \(D\)
are linear over \(\F_q\). Together with \(\lambda\), their roots
are the three distinct cube roots of unity in \(\F_q\), so
\(q\equiv1\pmod3\). If \(p\mid n\), then \(\ell=p\) by \cref{prop:char}(ii).

Suppose \(p\nmid n\) and let \(\gamma\) be the root of \(G\).
By \eqref{eq:degrees}, \(F_\gamma\) is quadratic and \(F/F_\gamma\)
is linear.
If \(F_\gamma\) splits over \(\F_q\), then
\(F\mid X^{q-1}-1\) since \(F\) is square-free. Hence
\(3\ell=\ord(F)\mid q-1\) by \cref{lem:pair-period}(ii).

If \(F_\gamma\) is irreducible with root \(\beta\), its other
root is \(\beta^q\). Since \(\gamma\in\F_q\), the proof of
\cref{cor:basefield}(ii) shows that their ratio \(\beta^{q-1}\)
has order \(\ell\), so \(\ell\mid q+1\).
If \(\ell\) were even, then \(q\) would be odd and
\(-1=(\beta^{q-1})^{\ell/2}=\gamma^{(q-1)/2}\).
But then \(6\mid q-1\), so \(\gamma^3=1\) implies
\(\gamma^{(q-1)/2}=1\), a contradiction. Hence \(\ell\mid Q\).

Conversely, we construct a code for each admissible \(\ell\).
In (i), choose \(\zeta\in\F_q^*\) of order \(\ell\).
In (ii), choose \(\xi\in\F_q^*\) of order three.
For the first two alternatives in (ii), we have \(3\ell\mid q^2-1\),
so we may also choose \(\alpha\in\F_{q^2}^*\) of order \(3\ell\).
Set
\[
 (\beta_1,\beta_2,\beta_3)=
 \begin{cases}
 (1,\zeta,1),&\text{in (i)},\\
 (\alpha,\alpha^4,\alpha^2),&\text{in (ii) if }3\ell\mid q-1,\\
 (\alpha,\alpha^q,\alpha^{q+1}),&\text{in (ii) if }\ell\mid Q,\\
 (\xi^2,\xi^2,\xi),&\text{in (ii) if }\ell=p.
 \end{cases}
\]
Put \(B(X)=(X-\beta_1)(X-\beta_2)\) and \(F(X)=(X-\beta_3)B(X)\).
Both polynomials lie in \(\F_q[X]\), since Frobenius preserves
the pair of roots of \(B\) and fixes \(\beta_3\). The common value
\(\gamma=\beta_1^\ell=\beta_2^\ell\) equals \(1\) in (i) and has
order three in (ii). We have \(B\mid X^\ell-\gamma\) even when
\(\beta_1=\beta_2\), since then \(\ell=p\). As \(\beta_3^\ell=\gamma^2\),
we may take the generator
\[
 g_C(X)=(X^\ell-1)F(X)\mid
 (X^\ell-1)(X^\ell-\gamma)(X^\ell-\gamma^2)=X^{3\ell}-1.
\]
Moreover, \(F\nmid X^\ell-\gamma\). Indeed, in (i), \(F\) has
a repeated root and \(X^\ell-1\) is square-free. In (ii),
\(\beta_3^\ell=\gamma^2\ne\gamma\).

To prove \(d(C)\ge6\), we first show that every nonzero multiple
of \(B\) of degree less than \(\ell\) has weight at least three.
Since \(B(0)\ne0\), it suffices
to exclude \(B\mid X^j-c\) for \(0<j<\ell\) and \(c\in\F_q^*\).
If \(\beta_1\ne\beta_2\), then \(B\mid X^j-c\) would imply
\((\beta_2/\beta_1)^j=1\). The ratio has order \(\ell\) in each
case. Indeed, \(\zeta\) and \(\alpha^3\) have order \(\ell\) by
construction. In the remaining case,
\(\beta_2/\beta_1=\alpha^{q-1}\). Since \(\ell\mid Q\), we have
\(\ell\mid q+1\) and \(\ell\) is odd, so \(\gcd(\ell,q-1)=1\). As
\(3\mid q-1\), it follows that \(\gcd(3\ell,q-1)=3\) and
\(\ord(\alpha^{q-1})=3\ell/\gcd(3\ell,q-1)=\ell\). Thus
\(\ell\mid j\), contradicting \(0<j<\ell\).
If \(\beta_1=\beta_2\), then \(p=\ell\), so \(X^j-c\) is square-free.

Suppose that \(C\) contains a nonzero word \(z\) of weight at most five.
Write \(z=(X^\ell-1)u\), where \(\deg u<2\ell\) and \(F\mid u\).
Since \(\rho_i(z)=(-u_i,u_i-u_{i+\ell},u_{i+\ell})\), each
nonzero pair \((u_i,u_{i+\ell})\) contributes weight at least two.
Thus at most two such pairs are nonzero.
The remainder of \(u\) modulo \(X^\ell-\gamma\) has coefficients
\(u_i+\gamma u_{i+\ell}\) and hence weight at most two.
Since \(B\) divides both \(u\) and \(X^\ell-\gamma\), it divides
the remainder, which must therefore vanish.
Writing \(u=(X^\ell-\gamma)v\) with \(\deg v<\ell\), we obtain
\[
 \wt(z)=\wt\bigl((X^{2\ell}-(1+\gamma)X^\ell+\gamma)v\bigr)
 =3\wt(v)
\]
since \(1+\gamma\ne0\). Thus \(v\) is a monomial. As \(F(0)\ne0\),
\(F\mid u\) implies \(F\mid X^\ell-\gamma\), a contradiction.

The factor \(X^\ell-1\) imposes a zero-sum check on each group.
For \(k=2\ell-3\), the bound in \eqref{eq:singleton} reads
\(d(C)\le n-k-\lceil k/2\rceil+2=6\). Thus \(d(C)=6\), and the
locality is exactly two since locality one would imply
\(d(C)\le n-2k+2=8-\ell\le5\).

It remains to maximize \(n=3\ell\).
In (i), \(\ell=q-1\) is admissible exactly when \(q\ge9\).
In (ii), the maximum is \(\max\{q-1,3Q,3p\}\), since each
candidate is attainable whenever it is at least \(9\).
If \(q\) is even, then \(Q=q+1\), so \(3Q\) is largest.
If \(q\) is prime, then \(Q\le(q+1)/2<q\), so \(3p=3q\) is largest.
Finally, suppose \(q\) is odd and \(\nu\ge2\). Then \(3p\le q-1\)
since \(p\ge5\). If \(q\equiv1\pmod{12}\), then \(Q=(q+1)/2\).
Otherwise, \(q\equiv7\pmod{12}\) and \(3Q\le3(q+1)/4\le q-1\).
\end{proof}

Taking \(\ell=Q\ge3\) in \cref{prop:six-two}(ii) recovers the
constructions in \cite[Theorems~1--2 and Remark~2]{FFCX23}.
The two families in those theorems attain the maximum over their
respective fields except for primes \(q\equiv1\pmod{12}\).
The codes obtained for \(\ell=p\) belong to the class of
repeated-root codes studied in \cite{DWLY21}.

\subsection{Codes of Maximum Length for \texorpdfstring{\(d=6\)}{d = 6} and Odd Locality}\label{sec:odd}

For every odd \(r\ge3\), we attain the bound \(2(q+1)\) in
\cref{thm:odd-length} over infinitely many prime fields.
For \(r\ge5\), we use a distance criterion that also applies
to even \(r\) in \cref{lem:even}.

Label position \(j\) by \(x=\alpha^j\), where \(\alpha\in\F_{q^2}\)
has order \(n=(r+1)\ell\), and denote its entry by \(c_x\).
Under this labeling, we identify \(R_i\) with
\(\alpha^i\langle\omega\rangle\), where \(\omega=\alpha^\ell\).
If \(r+1\mid q+1\), all labels in \(R_i\) have norm
\(\alpha^{i(q+1)}\).

\begin{lemma}\label{lem:d6-two-groups}
	\pdfbookmark[3]{Lemma \thelemma. Two quadratic factors}{nav-lem:d6-two-groups}
	Suppose that \(r\ge5\), \(r+1\mid q+1\), \(n=(r+1)\ell\mid q^2-1\),
	and \(\ell(r-3)\ge r+1\). Let \(\alpha\in\F_{q^2}\) have order
	\(n\). The cyclic code \(C\) generated by
	\begin{equation}\label{eq:twoquad}
		g_C(X)=(X^\ell-1)M_\alpha(X)M_{\alpha^2}(X)
	\end{equation}
	has dimension \(r\ell-4\), locality \(r\), and minimum distance
	\(4\) or \(6\). A set is the support of a nonzero codeword
	of weight at most five if and only if it is the union of two
	pairs \(\{x_1,x_2\}\) and \(\{y_1,y_2\}\) in distinct repair
	groups with distinct norms \(N_x=x_1^{q+1}=x_2^{q+1}\) and
	\(N_y=y_1^{q+1}=y_2^{q+1}\), and the pairs satisfy
	\begin{equation}\label{eq:twopairs}
		x_1+x_2=y_1+y_2 \qquad\text{and}\qquad y_1y_2=\frac{N_y}{N_x}x_1x_2.
	\end{equation}
\end{lemma}
\begin{proof}
	The \(\ell\)th powers of \(\alpha,\alpha^q,\alpha^2,\alpha^{2q}\)
	are \(\omega,\omega^{-1},\omega^2,\omega^{-2}\).
	Since \(\ord(\omega)=r+1\ge6\), these are distinct and none
	equals \(1\). Thus \(g_C\) has \(\ell+4\) distinct \(n\)th
	roots of unity as zeros, so \(g_C\mid X^n-1\) and \(k=r\ell-4\).
	
	Every codeword is divisible by \(X^\ell-1\), so
	\(\sum_{x\in R_i}c_x=0\) for each \(i\). To prove exact locality,
	we show that \(d(C^\perp)=r+1\). Over \(\F_{q^2}\), the local checks
	and the four evaluation rows form a basis of the extended dual,
	since their common kernel consists of the multiples of \(g_C\).
	On \(R_i\), write \(x=\alpha^i Z\) with \(Z\in\langle\omega\rangle\).
	The four rows restrict to nonzero multiples of
	\(Z,Z^{-1},Z^2,Z^{-2}\). Any dual word involving one of these
	rows with nonzero coefficient therefore restricts, after
	multiplication by \(Z^2\), to a nonzero polynomial of degree
	at most four on each group. Its weight is at least
	\(\ell(r-3)\ge r+1\). The local checks have disjoint supports
	of size \(r+1\), so \(d(C^\perp)=r+1\) and the locality is \(r\).
	Since \(\lceil k/r\rceil=\ell\), we have \(d(C)\le6\) by \eqref{eq:singleton}.
	
	The norm \(x^{q+1}\) is constant on each group, so the equations
	for \(j=0\) and \(j=q+1\) follow from the local checks. Combining
	them with the four evaluation equations, we have
	\[
	\sum_x c_x x^j=0
	\qquad\text{for }j\in\{0,1,2,q,q+1,2q\}.
	\]
	The checks for \(j=0,1,2\) form a Vandermonde matrix,
	so \(d(C)\ge4\). A codeword \(c\) of weight four or five meets at
	most two groups, each in at least two positions. We may therefore
	write its support as \(\{x_1,x_2,y_1,\ldots,y_w\}\), with
	\(w\in\{2,3\}\), so that the \(x_i\) lie in a group of norm
	\(N_x\) and the \(y_j\) in a group of norm \(N_y\), possibly the
	same group.
	
	To eliminate \(x_1,x_2\), put
	\(L(Z)=Z+(x_1x_2/N_x)Z^q-(x_1+x_2)\).
	Then \(L(x_i)=0\) since \(x_i^q=N_x/x_i\).
	Since \(L,ZL,Z^qL\) involve only the six exponents above
	and \(y_j^q=N_y/y_j\), we obtain
	\[
	\sum_{j=1}^w c_{y_j}L(y_j)(1,y_j,N_y/y_j)=0.
	\]
	The vectors \((1,y_j,N_y/y_j)\) are linearly independent.
	Indeed, scaling the \(j\)th vector by \(y_j\) puts it in the
	form \((y_j,y_j^2,N_y)\), and the claim follows from the Vandermonde
	determinant since \(N_y\ne0\) and \(w\le3\).
	Thus \(L(y_j)=0\), so the \(y_j\) are roots of
	\(Y^2-(x_1+x_2)Y+(N_y/N_x)x_1x_2\). Hence \(w=2\) and
	\eqref{eq:twopairs} holds. We have \(N_x\ne N_y\), since otherwise
	the pairs would coincide. This excludes weight five, so \(d(C)\in\{4,6\}\).
	
	Conversely, given such pairs, put \(\xi=(x_1-x_2)/(y_1-y_2)\).
	Using \(x_i^q=N_x/x_i\), \(y_i^q=N_y/y_i\), and \eqref{eq:twopairs},
	we find that \(\xi^{q-1}=\frac{N_x y_1y_2}{N_y x_1x_2}=1\), so \(\xi\in\F_q\).
	The word with entries \(1,-1,-\xi,\xi\) at \(x_1,x_2,y_1,y_2\)
	and zeros elsewhere satisfies the local checks and vanishes
	at \(\alpha\) and \(\alpha^2\) by the equality of the pair sums.
\end{proof}

\begin{theorem}\label{thm:odd}
	\pdfbookmark[3]{Theorem \thetheorem. Maximum length for d = 6 and odd r}{nav-thm:odd}
	Let \(d=6\) and let \(r\ge3\) be odd. Then \(N_{\rm cyc}=2(q+1)\)
	in each of the following cases.
	\begin{enumerate}
		\setlength{\itemsep}{1pt}
		\item[(i)] \(r=3\) and \(q\equiv-1\pmod{12}\).
		\item[(ii)] \(r\ge5\) and \(q\equiv-1\pmod{2(r+1)}\).
	\end{enumerate}
	For each fixed odd \(r\ge3\), the corresponding congruence
	holds for infinitely many primes \(q\).
\end{theorem}
\begin{proof}
	\prooftarget{thm:odd}%
	\pdfbookmark[4]{Proof of Theorem \ref{thm:odd}}{nav-proof-odd}
	By \cref{thm:odd-length}, it suffices to attain \(n=2(q+1)\).
	In both cases \(q\) is odd, \(r+1\mid q+1\), and \(n\mid q^2-1\).
	Choose \(\alpha\in\F_{q^2}\) of order \(n\) and put
	\(\ell=n/(r+1)\) and \(\omega=\alpha^\ell\).
	Then \(\alpha^{q+1}=-1\).
	
	\emph{(i)}
	For \(r=3\), we have \(\ell=(q+1)/2\), \(\omega^2=-1\), and
	\(\omega^q=-\omega\). Take
	\[
	g_C(X)=(X^\ell+1)(X-1)(X-\alpha)(X-\alpha^q).
	\]
	The \(\ell\)th powers of \(1,\alpha,\alpha^q\) are
	\(1,\omega,-\omega\), respectively. Thus \(g_C\mid X^n-1\)
	and \(k=3\ell-3\). On each \(R_i=x\langle\omega\rangle\),
	the factor \(X^\ell+1\) imposes the local check
	\[
	c_x+c_{-x}=c_{\omega x}+c_{-\omega x}=:t_i.
	\]
	Thus the locality is at most three. Since \(q\) is odd,
	\(0=c(1)=2\sum_i t_i\) implies \(\sum_i t_i=0\).
	
	Suppose that \(0\ne c\in C\) has weight at most five.
	If all \(t_i\) vanish, the support consists of one or two
	pairs \(\{x,-x\}\), each contributing \(2x c_x\ne0\) to
	\(c(\alpha)\). Cancellation with a second pair \(\{y,-y\}\)
	would force
	\(x/y\in\langle\alpha\rangle\cap\F_q^*=\{\pm1\}\), since
	\(q\equiv3\pmod4\) implies \(\gcd(n,q-1)=2\). The pairs
	would then coincide.
	
	Otherwise, at least two of the \(t_i\) are nonzero. Since
	\(\wt(c)\le5\) and each group meeting \(\supp(c)\) contains at
	least two nonzero entries, exactly two groups meet \(\supp(c)\).
	Label them so that \(c\) has weight two on the first, and denote
	the corresponding values of \(t_i\) by \(t\) and \(-t\),
	respectively. Since the entries in each opposite pair in the first
	group sum to \(t\ne0\), each pair contains exactly one nonzero
	entry. The two positions are therefore adjacent and can be written
	as \(x,\omega x\), with \(c_x=c_{\omega x}=t\). In the second
	group, choose \(y\) so that \(c_{-\omega y}=0\), which is possible
	since \(c\) has weight at most three there. The local check then
	implies \(c_{\omega y}=-t\).
	Put \(z=(c_{-y}-c_y)/t\in\F_q\). Evaluating at \(\alpha\)
	and then taking norms, we obtain
	\[
	\frac{x}{y}(1+\omega)=z+\omega
	\qquad\text{and}\qquad
	z^2+1=2(x/y)^{q+1}\in\{2,-2\}.
	\]
	If \(z^2=-3\), then \((z-1)/2\) would be a root of \(X^2+X+1\) in
	\(\F_q\). Such a root would have order three, which is impossible
	because \(q\equiv2\pmod3\).
	Hence \(z=\pm1\), so
	\(x/y\in\{1,\omega\}\), contrary to the choice of distinct groups.
	
	Thus \(d(C)\ge6\). If \(\rho\le3\) denotes the actual locality,
	then by \eqref{eq:singleton},
	\(6\le d(C)\le n-k-\lceil k/\rho\rceil+2\le n-k-k/3+2=6\).
	Since \(3\mid k\), equality forces \(\rho=3\) and \(d(C)=6\).
	
	\emph{(ii)}
	For \(r\ge5\), we use the generator in \eqref{eq:twoquad}.
	Since \(2(r+1)\mid q+1\),
	we have \(4\mid\ell\) and \(\ell(r-3)\ge4(r-3)\ge r+1\).
	By \cref{lem:d6-two-groups}, the code has dimension \(r\ell-4\),
	locality \(r\), and \(d(C)\in\{4,6\}\).
	
	Suppose that \(d(C)=4\). The two pairs in \eqref{eq:twopairs}
	have distinct norms \(N_x,N_y\in\{1,-1\}\), so \(y_1y_2=-x_1x_2\).
	Put \(s=(q+1)/2\). Since \(r+1\) is an even divisor of \(s\),
	\(s\) is even and \(x^s\) is constant on each group.
	Hence
	\[
	N_y=y_1^{2s}=(y_1y_2)^s=(-x_1x_2)^s=(x_1x_2)^s=x_1^{2s}=N_x,
	\]
	a contradiction. Thus \(d(C)=6\), attaining \eqref{eq:singleton}
	since \(\lceil k/r\rceil=\ell\).
	
	By Dirichlet's theorem on primes in arithmetic progressions,
	each of the stated residue classes contains infinitely many primes.
\end{proof}

\section{Superlinear Lengths for \texorpdfstring{\(d=5\) and \(d=6\)}{d = 5 and d = 6}}\label{sec:classification}

In this section, we characterize the localities that admit
superlinear lengths for \(d=5\) and \(d=6\). For each locality
left open by Section~\ref{sec:small}, we attain quadratic
length in fixed characteristic.

\begin{theorem}\label{thm:allfive}
\pdfbookmark[2]{Theorem \thetheorem. Classification of superlinear lengths}{nav-thm:allfive}
Fix \(d\in\{5,6\}\) and \(r\ge2\). There exists a sequence of
cyclic Singleton-optimal \((n,k,d;r)_q\)-LRCs with the repair
groups in \eqref{eq:groups} such that \(q\to\infty\) and
\(n/q\to\infty\) if and only if one of the following holds.
\begin{enumerate}
\setlength{\itemsep}{1pt}
\item[\hyperlink{proof.family.i}{\textcolor{black}{(i)}}]
\(d=5\) and every prime divisor of \(r+1\) is congruent to
\(1\) modulo \(3\).
\item[\hyperlink{proof.family.ii}{\textcolor{black}{(ii)}}]
\(d=6\), \(r\) is even, and \(r\ge6\).
\end{enumerate}
In either case, there exists such a sequence with \(n=\Theta(q^2)\)
and \(q=p^\nu\) for a fixed prime \(p\).
\end{theorem}

\Needspace{15\baselineskip}
For \(r=6\), both quadratic bounds in \cref{thm:small}(ii)
and~(iii) are sharp.

\begin{corollary}\label{cor:sharp}
\pdfbookmark[2]{Corollary \thecorollary. Two families of maximum length for r = 6}{nav-cor:sharp}
Let \(\nu\) be a positive integer.
\begin{enumerate}
\setlength{\itemsep}{2pt}
\item[\hyperlink{proof.sharp.i}{\textcolor{black}{(i)}}]
If \(q=263^\nu\) and \(\gcd(\nu,42)=1\), then there exists
a cyclic Singleton-optimal LRC over \(\F_q\) with minimum
distance \(5\), locality \(6\), and length
\[
 n=\frac{q^2+q+1}{7}.
\]
\item[\hyperlink{proof.sharp.ii}{\textcolor{black}{(ii)}}]
If \(q=13^\nu\) and \(\gcd(\nu,6)=1\), then there exists
a cyclic Singleton-optimal LRC over \(\F_q\) with minimum
distance \(6\), locality \(6\), and length
\[
 n=\frac{q^2-1}{3}.
\]
\end{enumerate}
Both codes have the repair groups in \eqref{eq:groups} and
attain the quadratic bounds in \cref{thm:small}(ii) and~(iii),
respectively.
Thus each has maximum length \(N_{\rm cyc}\).
\end{corollary}

\subsection{Distance Criteria for Even Localities}\label{sec:criteria}

We reduce both distance tests to conditions on the
\((r+1)\)st roots of unity.
For \(d=5\), we multiply \(X^\ell-1\) by one irreducible cubic.

\begin{lemma}\label{lem:cubictest}
\pdfbookmark[3]{Lemma \thelemma. One irreducible cubic}{nav-lem:cubictest}
Let \(r\ge6\) be even and let \(n=(r+1)\ell\) with \(\ell>3\).
Suppose that \(n\mid q^2+q+1\) and \(\gcd(n,q-1)=1\).
Let \(\alpha\in\F_{q^3}\) have order \(n\), and put
\(\omega=\alpha^\ell\) and \(J=(q^2+q+1)/n\).
The cyclic code \(C\) generated by \((X^\ell-1)M_\alpha(X)\)
is a Singleton-optimal \((n,r\ell-3,5;r)_q\)-LRC if and only
if both of the following conditions hold.
\begin{enumerate}
\setlength{\itemsep}{2pt}
\item[(i)] Any four columns of
\(\big(\omega^{ij}\big)_{i\in\{0,1,q,q^2\},\,0\le j\le r}\)
are linearly independent over \(\F_{q^3}\).
\item[(ii)] The following elements are pairwise distinct.
\begin{equation}\label{eq:diff}
 (1-\omega^t)^{(q^3-1)/J}
 \qquad\text{for }1\le t\le r/2.
\end{equation}
\end{enumerate}
\end{lemma}
\begin{proof}
Since \(\ord(\omega)=r+1\) and \(\gcd(n,q-1)=1\), neither
\(\alpha\) nor \(\omega\) lies in \(\F_q\), so both have degree
three. As \(\alpha^\ell\ne1\), the two factors are coprime
divisors of \(X^n-1\), whence \(k=r\ell-3\).
The factor \(X^\ell-1\) imposes a zero-sum check on each group,
so the locality is at most \(r\). As \(\lceil k/r\rceil=\ell\),
we have \(d(C)\le5\) by \eqref{eq:singleton}.
Locality at most \(r-1\) would force \(d(C)\le4\)
because \(\ell>3\) implies \(k>(r-1)\ell\).

It remains to determine when \(C\) has no nonzero codeword
of weight at most four. By the local checks, such a word lies
in one group or meets two groups in two positions each.
A word \(X^if(X^\ell)\) on \(R_i\), with \(f\in\F_q[X]\)
and \(\deg f\le r\), lies in \(C\) precisely when
\(f(1)=f(\omega)=0\). Since \(f\) has coefficients in \(\F_q\),
this is equivalent to its coefficient vector lying in the kernel
of the matrix in (i). Any minimal dependence over \(\F_{q^3}\)
is defined over \(\F_q\) after one coefficient is normalized
to \(1\). Indeed, the normalized relation is unique and hence
fixed by Frobenius, which permutes the rows.
Thus (i) is equivalent to excluding the first case.

Assume (i). In the second case the codeword is a sum \(u+v\)
of two weight-two words supported on distinct groups.
Then \(u(\alpha)=(-v)(\alpha)\). Conversely, two distinct
weight-two words satisfying the local checks and agreeing
at \(\alpha\) differ by a nonzero codeword of weight at most
four. Hence \(d(C)=5\) if and only if evaluation at \(\alpha\)
is injective on the weight-two words satisfying the local checks.

Since \(r+1\) is odd, exactly one ordering of each pair has
local index difference in \(\{1,\ldots,r/2\}\) modulo \(r+1\).
Thus each such word has a unique representation modulo \(X^n-1\)
of the form
\[
 cX^j(1-X^{t\ell}),\qquad\text{where}\quad
 c\in\F_q^*,\quad 0\le j<n,\quad\text{and}\quad 1\le t\le r/2.
\]
Put \(U=\F_q^*\langle\alpha\rangle\). Since \(\gcd(n,q-1)=1\),
the two factors intersect trivially. For fixed \(t\), the
values \(c\alpha^j(1-\omega^t)\) therefore run through
\((1-\omega^t)U\) exactly once. As \(\F_{q^3}^*\) is cyclic
and \(|U|=(q-1)n=(q^3-1)/J\), the map \(x\mapsto x^{(q^3-1)/J}\)
has kernel \(U\). Thus the cosets are pairwise disjoint
if and only if (ii) holds.
\end{proof}

For even \(r\), we use \cref{lem:d6-two-groups} to determine
when the code in \eqref{eq:twoquad} has minimum distance \(6\).

\Needspace{6\baselineskip}
\begin{lemma}\label{lem:even}
\pdfbookmark[3]{Lemma \thelemma. Quadratic factors for even r}{nav-lem:even}
Let \(r\ge6\) be even and let \(n=(r+1)\ell\).
Suppose that \(r+1\mid q+1\), \(n\mid q^2-1\), and
\(\ell(r-3)\ge r+1\).
Let \(\alpha\in\F_{q^2}\) have order \(n\), and put
\(\omega=\alpha^\ell\) and \(g=\gcd(n,q-1)\).
The cyclic code \(C\) generated by \eqref{eq:twoquad} is a
Singleton-optimal \((n,r\ell-4,6;r)_q\)-LRC if and only if
the following elements are pairwise distinct.
\begin{equation}\label{eq:traces}
 \big(\omega^t+\omega^{-t}\big)^g
 \qquad\text{for }1\le t\le r/2.
\end{equation}
\end{lemma}
\begin{proof}
By \cref{lem:d6-two-groups}, \(C\) has dimension \(r\ell-4\),
locality \(r\), and minimum distance \(4\) or \(6\).
Since \(\lceil(r\ell-4)/r\rceil=\ell\), the code is
Singleton-optimal precisely when \(d(C)=6\).

With the labels of Section~\ref{sec:odd}, each pair of positions
in a repair group has a unique representation
\(\{z\omega^t,z\omega^{-t}\}\) with \(z\in\langle\alpha\rangle\)
and \(1\le t\le r/2\). Indeed, \(2\) is invertible modulo
\(r+1\), so the average of the local indices determines \(z\)
and half their difference determines \(t\) up to sign.
The sum is \(z\kappa_t\), where \(\kappa_t=\omega^t+\omega^{-t}\in\F_q\)
since \(\omega^q=\omega^{-1}\). Also \(\kappa_t\ne0\), since
otherwise \(r+1\mid4t\) and hence \(r+1\mid t\).

By \cref{lem:d6-two-groups}, \(d(C)=4\) requires two distinct
pairs with the same sum. Conversely, let
\(\{x_1,x_2\}=\{z\omega^t,z\omega^{-t}\}\) and
\(\{y_1,y_2\}=\{z'\omega^u,z'\omega^{-u}\}\).
If \(z\kappa_t=z'\kappa_u\),
then \(z'/z\in\F_q^*\), so the norms \(N_x=z^{q+1}\) and
\(N_y=(z')^{q+1}\) satisfy
\[
 \frac{N_y}{N_x}=(z'/z)^{q+1}=\frac{(z')^2}{z^2}.
\]
This is the second identity in \eqref{eq:twopairs}, since
\(x_1x_2=z^2\) and \(y_1y_2=(z')^2\). Equal norms would
imply equal products and hence identical pairs. Thus distinct
pairs with the same sum lie in groups of different norms and
support a codeword of weight four by \cref{lem:d6-two-groups}.

For fixed \(t\), the sums run through \(\kappa_t\langle\alpha\rangle\)
exactly once. Two such cosets coincide precisely when
\(\kappa_t/\kappa_u\) lies in the subgroup \(\F_q^*\cap\langle\alpha\rangle\)
of order \(g\), equivalently, when \(\kappa_t^g=\kappa_u^g\).
This proves the criterion.
\end{proof}

\subsection{Proofs of Theorem~\ref{thm:allfive} and Corollary~\ref{cor:sharp}}\label{sec:proofseven}

We use the following identity to reduce the tests in
\eqref{eq:diff} and \eqref{eq:traces} over infinitely many
extensions to computations over fixed finite fields.
Let \(q=p^\nu\) with \(\nu\ge1\). If \(J\mid p^w-1\) for
positive integers \(w,J\), then for \(x\in\F_{p^w}^*\),
\begin{equation}\label{eq:liftpowers}
 x^{(q^w-1)/J}=\left(x^{(p^w-1)/J}\right)^\nu .
\end{equation}
Indeed, \(x^{(p^w-1)/J}\) is a \(J\)th root of unity and
\((q^w-1)/(p^w-1)=1+p^w+\cdots+p^{w(\nu-1)}\equiv\nu\pmod J\).
Thus distinct values of \(x^{(p^w-1)/J}\) remain distinct
whenever \(\gcd(\nu,J)=1\).

\begin{proof}[Proof of Theorem~\ref{thm:allfive}]
\prooftarget{thm:allfive}%
\pdfbookmark[3]{Necessity in Theorem \ref{thm:allfive}}{nav-proof-necessity}
For \(d=5\), the classification at the beginning of
Section~\ref{sec:small} implies \(n\le q+1\) when \(r=2\),
and \eqref{eq:h} excludes \(r=3\).
For \(r\ge4\), we have \(n\mid q-1\) by \cref{thm:small}(i)
unless every prime divisor of \(r+1\) is congruent to \(1\)
modulo \(3\).
For \(d=6\), \cref{cor:basefield}(ii) and \cref{thm:odd-length}
rule out superlinear lengths for \(r=2\) and odd \(r\), respectively,
while \eqref{eq:h} excludes \(r=4\).

For sufficiency, we fix \(p\) and \(J\) for each admissible
pair \((d,r)\) and vary \(\nu\).

\MakeLinkTarget*{proof.family.i}%
\pdfbookmark[3]{Theorem \ref{thm:allfive}(i), d = 5}{nav-proof-allfive-i}%
\emph{(i)}
Let \(d=5\). Since every prime divisor of \(r+1\) is congruent
to \(1\) modulo \(3\), \(r\) is even and \(r\ge6\). We first
choose \(p\) so that all \(4\times4\) minors in
\cref{lem:cubictest}(i) are nonzero for \(q=p\).

For each prime power \(s^j\) exactly dividing \(r+1\), choose
an element of order three modulo \(s^j\). This is possible
since the unit group is cyclic of order \(s^{j-1}(s-1)\).
The element retains order three modulo \(s\) since the
reduction kernel has order \(s^{j-1}\). Its difference from
\(1\) is therefore a unit, so it is a root of \(\Phi_3\)
modulo \(s^j\). By the Chinese remainder theorem, there is
a unit \(\theta\) modulo \(r+1\) with
\(\Phi_3(\theta)\equiv0\pmod{r+1}\) and \(\gcd(\theta-1,r+1)=1\).

\MakeLinkTarget*{use.four}%
Let \(f(X)\in\mathbb Z[X]\) be the product of the \(4\times4\) minors of
\[
 \big(X^{ij}\big)_{i\in\{0,1,\theta,\theta^2\},\,0\le j\le r},
\]
using nonnegative representatives for the row indices.
By \cref{lem:four} in Appendix~\ref{app:four} with \(s=r+1\),
\(f\) is nonzero at every primitive complex \((r+1)\)st root
of unity. Thus \(f\) and \(\Phi_{r+1}\) are coprime over
\(\mathbb Q\). After clearing denominators in B\'ezout's identity,
we can write \(A(X)f(X)+B(X)\Phi_{r+1}(X)=N\)
for some \(A(X),B(X)\in\mathbb Z[X]\)
and some nonzero integer \(N\).

Since \(3\nmid r+1\), the congruences
\[
 p\equiv\theta\pmod{r+1}
 \qquad\text{and}\qquad p\equiv-1\pmod3
\]
define a reduced residue class modulo \(3(r+1)\).
By Dirichlet's theorem, we can choose a prime \(p\ge5\)
in this class with \(p\nmid N\).
Then \(r+1\mid\Phi_3(p)\) and \(\gcd(p-1,r+1)=1\).
Let \(\omega\) be any element of \(\F_{p^3}\) of order \(r+1\).
Since \(p\nmid r+1\), we have \(\Phi_{r+1}(\omega)=0\),
so \(f(\omega)\ne0\). As \(p\equiv\theta\pmod{r+1}\), this
proves the required column independence over \(\F_{p^3}\).

Set \(J=\Phi_3(p)/(r+1)\). Column independence also implies
that the values \(z_t=(1-\omega^t)^{(p^3-1)/J}\), \(1\le t\le r/2\),
are distinct. Indeed, the exponent is \((p-1)(r+1)\), so
the power map has kernel \(\F_p^*\langle\omega\rangle\)
since \(\gcd(p-1,r+1)=1\). If \(z_t=z_u\) for \(t\ne u\),
then \(1-\omega^t=c\omega^i(1-\omega^u)\) for some
\(c\in\F_p^*\) and \(0\le i\le r\).
Write \(v_j\) for column \(j\) of the matrix over \(\F_{p^3}\),
with indices modulo \(r+1\). Applying Frobenius once and twice
to the equality above and using the constant first row, we obtain
\(v_0-v_t=c(v_i-v_{i+u})\).
Since \(t\not\equiv\pm u\pmod{r+1}\), the pairs \(\{0,t\}\)
and \(\{i,i+u\}\) are distinct. The relation is therefore a
nontrivial dependence among at most four columns, a contradiction.

At \(q=p\), we have \(\Phi_3(p)/J=r+1\), so \(\ell=1\).
We therefore take \(\nu>1\) coprime to \(6J\) and set
\(n=\Phi_3(q)/J\). Since \(p^3\equiv1\pmod{\Phi_3(p)}\)
and \(3\nmid\nu\), we have \(q\equiv p\) or \(p^2\)
modulo \(\Phi_3(p)\). Hence \(\Phi_3(p)\mid\Phi_3(q)\), so
\[
 \ell=\frac{n}{r+1}=\frac{\Phi_3(q)}{\Phi_3(p)}
 \ge\frac{\Phi_3(p^2)}{\Phi_3(p)}=p^2-p+1>3.
\]
Since \(\nu\) is odd, \(q\equiv-1\pmod3\) and
\(\gcd(\Phi_3(q),q-1)=\gcd(3,q-1)=1\).
Modulo \(r+1\), the indices \(q,q^2\) are \(p,p^2\) in some
order, so the same minors remain nonzero over \(\F_{q^3}\).
By \eqref{eq:liftpowers} with \(w=3\), the values in
\eqref{eq:diff} are \(z_t^\nu\), which remain distinct.
For every \(\alpha\in\F_{q^3}\) of order \(n\), the element
\(\alpha^\ell\) has order \(r+1\) and lies in \(\F_{p^3}\).
Thus both conditions of \cref{lem:cubictest} hold with
\(\omega=\alpha^\ell\).

\MakeLinkTarget*{proof.family.ii}%
\pdfbookmark[3]{Theorem \ref{thm:allfive}(ii), d = 6}{nav-proof-allfive-ii}%
\emph{(ii)}
Let \(d=6\) and let \(r\ge6\) be even. By Dirichlet's theorem,
choose a prime \(p\equiv-1\pmod{4(r+1)}\) and set \(J=(p-1)/2\),
which is odd. Take \(\nu>1\) with \(\gcd(\nu,2J)=1\) and put
\(n=(q^2-1)/J\). Since \(\nu\) is odd and \(J\mid q-1\),
we have \(r+1\mid q+1\mid n\) and \(\ell=n/(r+1)\ge(q-1)/J>3\).
Hence \(\ell(r-3)\ge r+1\). Since \(J\) is an odd divisor
of \(q-1\), we have \(\gcd(J,q+1)=1\) and hence
\(g=\gcd(n,q-1)=(q-1)/J\).

Let \(\omega\) be any element of \(\F_{p^2}\) of order \(r+1\).
Since \(\omega^p=\omega^{-1}\), we have
\(\kappa_t=\omega^t+\omega^{-t}\in\F_p^*\) for \(1\le t\le r/2\)
as in \cref{lem:even}. By \eqref{eq:liftpowers} with \(w=1\),
\[
 \kappa_t^g=\big(\kappa_t^{(p-1)/J}\big)^\nu=(\kappa_t^2)^\nu.
\]
It remains to show that the squares \(\kappa_t^2\) are distinct.
The pair \(\{\omega^{2t},\omega^{-2t}\}\) is determined by
its sum \(\kappa_t^2-2\) and product \(1\).
Thus \(\kappa_t^2=\kappa_u^2\) implies \(2t\equiv\pm2u\pmod{r+1}\),
so \(t=u\) since \(r+1\) is odd. As \(\gcd(\nu,J)=1\), the
values in \eqref{eq:traces} remain distinct.
For any \(\alpha\in\F_{q^2}\) of order \(n\), we can therefore
apply \cref{lem:even} with \(\omega=\alpha^\ell\), since this
element has order \(r+1\) and lies in \(\F_{p^2}\).

In either case, fix \(p\) and \(J\) and let \(\nu=6Jt+1\)
for positive integers \(t\). As \(t\to\infty\), we have
\(q=p^\nu\to\infty\) and \(n/q^2\to1/J>0\). Thus
\(n=\Theta(q^2)\) in fixed characteristic and \(n/q\to\infty\).
\end{proof}

\Needspace{5\baselineskip}
\begin{proof}[Proof of Corollary~\ref{cor:sharp}]
\pdfbookmark[3]{Proof of Corollary \ref{cor:sharp}. Attaining both quadratic bounds}{nav-proof-sharp}%
Since \(7\equiv3\pmod4\), we have \(7\nmid q^2+1\).
Thus both quadratic bounds in \cref{thm:small}(ii) and~(iii)
apply for \(r=6\). We verify the distance criteria directly,
using \(J=7\) and \(J=3\), respectively, in \eqref{eq:liftpowers}.

\MakeLinkTarget*{proof.sharp.i}%
\emph{(i)}
Let \(p=263\), \(q=p^\nu\), and \(n=\Phi_3(q)/7\).
Since \(3\nmid\nu\), we have \(\Phi_3(p)\mid\Phi_3(q)\)
as in the proof of \cref{thm:allfive}(i).
Now \(\Phi_3(p)=49\cdot1417\), so \(7\mid n\) and
\(\ell=n/7\ge1417\). Also \(q\equiv-1\pmod3\) since
\(\nu\) is odd, whence \(\gcd(n,q-1)=1\).

As \(p\equiv4\pmod7\) and \(3\nmid\nu\), the row indices
in \cref{lem:cubictest}(i) are \(0,1,2,4\) modulo \(7\).
If a \(4\times4\) submatrix were singular, a nontrivial linear
combination of its rows would vanish. The corresponding nonzero
polynomial with exponents in \(\{0,1,2,4\}\) would vanish at
four distinct seventh roots of unity. Its degree must be four, so
the missing cubic term forces these roots to sum to zero.
The other three roots \(x,y,z\) therefore also sum to zero.
Raising \(x+y+z=0\) to the \(p^2\)th power, we obtain
\(x^2+y^2+z^2=0\) since \(p^2\equiv2\pmod7\). As \(p\ne2\), it follows that
\(xy+yz+zx=0\). Thus \(x,y,z\) are roots of \(X^3-xyz\), so
\(x^3=y^3=z^3\). Since \(\gcd(3,7)=1\), the cube map is injective
on the seventh roots of unity, contradicting the distinctness of
\(x,y,z\).

Over \(\F_p\), the polynomial \(f(X)=X^3+124X^2+123X-1\)
divides \(\Phi_7(X)\). Let \(\omega\in\F_{p^3}\) be a root of
\(f\), so \(\ord(\omega)=7\). By repeated squaring modulo \(f\),
we compute
\[
 \big((1-\omega^t)^{(p^3-1)/7}\big)_{t=1}^3
 =(\omega^3,\omega^6,\omega^5).
\]
By \eqref{eq:liftpowers} with \(w=3\), the values in
\eqref{eq:diff} are the \(\nu\)th powers of these three
elements. They are distinct since \(7\nmid\nu\).
Choose \(\beta\in\F_{q^3}^*\) of order \(n\).
Since \(\beta^\ell\) has order seven, we can write
\(\omega=(\beta^\ell)^j\) with \(7\nmid j\).
By the Chinese remainder theorem, choose \(j'\equiv j\pmod7\)
with \(j'\equiv1\pmod s\) for every prime \(s\ne7\) dividing \(n\).
Then \(\gcd(j',n)=1\), so \(\alpha=\beta^{j'}\) has order \(n\)
and satisfies \(\alpha^\ell=\omega\).
Part~(i) follows from \cref{lem:cubictest}.

\MakeLinkTarget*{proof.sharp.ii}%
\emph{(ii)}
Let \(p=13\), \(q=p^\nu\), and \(n=(q^2-1)/3\).
Since \(\nu\) is odd and \(3\mid q-1\), we have
\(7\mid q+1\mid n\) and \(\ell=n/7\ge8\).
Also \(g=\gcd(n,q-1)=(q-1)/3\) since \(3\nmid q+1\).
Let \(\omega\) have order seven. The sums
\(\kappa_t=\omega^t+\omega^{-t}\), \(1\le t\le3\), are distinct
since each determines the pair \(\{\omega^t,\omega^{-t}\}\).
Dividing \(\Phi_7(\omega^t)=0\) by \(\omega^{3t}\) shows that
these sums are the roots of
\[
 X^3+X^2-2X-1=(X-8)(X-10)(X-7)
 \qquad\text{over }\F_{13}.
\]
The fourth powers of \(8,10,7\) are \(1,3,9\), respectively.
By \eqref{eq:liftpowers} with \(w=1\), we have \(\kappa_t^g=(\kappa_t^4)^\nu\).
Since \(3\nmid\nu\), these values are distinct.
This verifies the criterion in \cref{lem:even} and proves (ii).
\end{proof}

\section{Conclusion}\label{sec:conclusion}

We studied how cyclicity restricts the maximum length of
\(q\)-ary Singleton-optimal LRCs with \(d\ge5\), \(r\ge2\),
and the repair groups in \eqref{eq:groups}.
When \(\gcd(q,r+1)=1\), we proved that all nonzero constacyclic
components are MDS codes and related their dimensions to a
common cyclic MDS code obtained by shortening and projection.
Using this structure and multiplier automorphisms, we derived
divisibility conditions on \(n\) for general \(d\) and \(r\).
From these conditions, we obtained linear and quadratic upper
bounds in several parameter ranges. In some of these cases,
we determined the exact maximum length by constructing codes
that attain the bounds.

For \(d=5\) and \(d=6\), we characterized the localities that
admit superlinear lengths. For every such pair \((d,r)\), we
constructed an infinite family of length \(\Theta(q^2)\) in
fixed characteristic. The maximum length can have different
orders of growth even for the same \(d\) and \(r\).
For \(r=6\) and either distance, \(N_{\rm cyc}=q-1\) along
one infinite sequence of fields and \(N_{\rm cyc}=\Theta(q^2)\)
along another (see \cref{thm:split,cor:sharp}).

We conclude with two interesting questions for future research.
For each fixed \(d\ge7\), which localities \(r\) admit
families of cyclic Singleton-optimal LRCs with superlinear
length in \(q\)?
Our constructions attain quadratic length for \(d=5\)
and \(d=6\). Can cyclic Singleton-optimal LRCs attain
superquadratic length in \(q\) for some fixed \(d\ge5\)
and \(r\ge2\)?

\appendices

\section{Proof of Proposition~\ref{prop:char}}\label{app:struct}

\begin{proof}
Suppose \(p\mid n\). We construct a nonzero word of \(C\)
of weight at most \(2(\eta+1)\), where
\(\eta=\lceil h/r\rceil<\ell\).
This suffices to determine \(d\) and \(r\).
Indeed, \(5\le d\le2(\eta+1)\) implies \(\eta\ge2\) and hence
\(a\ge1\). Substituting \(d=a(r+1)+b+2\) from \eqref{eq:h}
into the upper bound on \(d\), we obtain
\[
 a(r-1)+b\le2(\eta-a).
\]
Thus \(\eta>a\), so \(b>0\) and \(\eta=a+1\). Both terms on
the left must equal one. Hence \(a=b=1\), \(r=2\), and \(d=6\).

Suppose first that \(p\mid(r+1)\). Write \(r+1=P_0t\), where
\(P_0>1\) is a power of \(p\) and \(p\nmid t\).
Since \(Y^{r+1}-1=(Y^t-1)^{P_0}\), we have \(\lambda^t=1\),
and every \(t\)th root of unity is a root of \(Q_\lambda\).

To prove that \(t=1\), suppose \(t>1\) and consider the cyclic
code of length \(t\ell\) generated by
\[
 g'=\gcd(g_C,X^{t\ell}-1)=(X^\ell-\lambda)U,
 \qquad\text{where}\quad
 U=\prod_{\substack{\gamma^t=1\\ \gamma\ne\lambda}}F_\gamma .
\]
The equality follows from \eqref{eq:factor} since the factors
\(X^\ell-\gamma\) of \(X^{t\ell}-1\) are pairwise coprime.
In particular, \(U\) divides \(F\) in \(\F_q[X]\), and
\(h'=\deg U\le(t-1)\eta\) by \cref{lem:lift}.

Since \(g_C\mid(X^{t\ell}-1)^{P_0}\), we have \(g_C\mid(g')^{P_0}\)
by comparison of root multiplicities.
For every word \(x(X)\) of the shorter code, \(x(X)^{P_0}\)
therefore belongs to \(C\). Its weight is unchanged, since
multiplication by \(P_0\) keeps the exponents distinct and
below \(n\). Thus the shorter code has distance at least \(d\).
Its dimension is \((t-1)\ell-h'>0\) since \(\eta<\ell\).
The factor \(X^\ell-\lambda\) imposes the check
\((1,\lambda,\ldots,\lambda^{t-1})\) on each group of \(t\)
positions spaced \(\ell\) apart. The locality is therefore at most
\(t-1\). Applying \eqref{eq:singleton} to the shorter code, we obtain
\[
 P_0ta+b=d-2\le h'+\left\lfloor\frac{h'}{t-1}\right\rfloor
 \le t\eta .
\]
If \(a\ge1\), then \(P_0ta+b\ge2ta+b>t\eta\) whether
\(b=0\) or \(b>0\). Hence \(a=0\), \(h=b\), and \(\eta=1\).
Since \(h'\le t-1\), we have
\(\deg(F/U)=b-h'\le\lfloor h'/(t-1)\rfloor\le1\).
Thus \((X^{t\ell}-1)F/U\) is a nonzero
multiple of \(g_C=g'F/U\) of degree at most \(t\ell+1<n\)
and weight at most four, contradicting \(d\ge5\).

Hence \(t=1\), so \(\lambda=1\) and \(r+1=P_0\).
Put \(W=X^\ell-1\) and \(M=\gcd(F,W)\).
By \eqref{eq:factor}, \(F\mid W^r\), so \(F\mid M^r\)
by comparison of multiplicities. Hence \(\deg M\ge\lceil h/r\rceil=\eta\),
with equality by \cref{lem:lift} since \(M=F_1\). The word
\[
 z=WM^{r+1}\bmod(X^n-1)
\]
lies in \(C\) since \(g_C=WF\). As \(r+1\) is a power of \(p\),
\(M^{r+1}\) has at most \(\eta+1\) terms, so \(\wt(z)\le2(\eta+1)\).

To prove \(z\ne0\), put \(V=W/M\). If \(z=0\), then
\(W^{r+1}=X^n-1\) divides \(WM^{r+1}\), so \(V^r\mid M\).
Thus \(V^r\mid M^{r-1}\) since \(r\ge2\). As
\(\gcd(V,F/M)=1\) by the definition of \(M\), it follows that
\[
 V^r\mid\frac{M^{r-1}}{F/M}=\frac{M^r}{F}.
\]
But \(\deg V\ge1\), whereas \(\deg(M^r/F)=r\eta-h<r\),
a contradiction.

Thus \(a=b=1\), \(r=2\), \(d=6\), and \(p=3\).
Now \(\deg M=2\) and \(\deg F=3\). Since \(F\mid M^2\),
the linear polynomial \(F/M\) divides \(M\), so both \(M\)
and \(F\) split over \(\F_q\). As \(F(0)\ne0\), we have
\(F\mid(X^{q-1}-1)^3=X^{3(q-1)}-1\).
Hence \(n\mid3(q-1)\) by \cref{lem:pair-period}(ii).

Suppose now that \(p\nmid(r+1)\), so \(p\mid\ell\).
Since \(\ord(F)=n\) by \cref{lem:pair-period}(ii),
\(F\) divides \((X^{n/p}-1)^p\) but not \(X^{n/p}-1\).
Hence \(F\) has a repeated root. The factors \(F_\gamma\)
in \eqref{eq:degrees} are pairwise coprime, so at least one
has degree at least two.

We claim that \(\ell=p\). By Pedersen and Dahl \cite{PD91},
a constacyclic MDS code of length \(L\) with dimension and
redundancy both at least two satisfies \(L=p\) if \(p\mid L\).
This also follows from the cyclic case \cite{Zeh83}.
Indeed, for a \(\gamma\)-constacyclic code, extend the field to
contain \(\xi\) with \(\xi^L=\gamma\). Substituting \(X=\xi Y\)
takes \(X^L-\gamma\) to \(\gamma(Y^L-1)\) and scales coordinate
\(i\) by \(\xi^i\). The resulting cyclic code is MDS since field
extension and nonzero coordinate scalings preserve the ranks
of all column submatrices of a parity-check matrix.

If \(\ell>p\), then \(\ell\ge2p\ge4\), and every nonzero MDS
component in \cref{prop:components}(i) has redundancy \(0\),
\(1\), or \(\ell-1\). The repeated root forces at least one
redundancy to be \(\ell-1\ge3\). Since the redundancies differ
by at most one, they all equal \(\ell-1\). Thus \(h=r(\ell-1)\)
and \(k=r\), so equality in \eqref{eq:singleton} makes \(C\)
an \([n,r,n-r+1]_q\) MDS code. Since \(r\ge2\) and \(n-r=d-1\ge4\),
the same classification forces \(n=p\), contradicting \(n>\ell\).

Thus \(\ell=p\). For each root \(\gamma\) of \(Q_\lambda\),
we have \(X^\ell-\gamma=(X-\alpha)^p\), where
\(\alpha^p=\gamma\). As the \(p\)th power map permutes
\(\mu_{r+1}\), the factors \(F_\gamma\) in \eqref{eq:degrees}
are powers of distinct linear factors of \(X^{r+1}-1\).
By \cref{lem:lift}, their degrees are at most \(\eta\), so
\(F\mid(X^{r+1}-1)^\eta\). Hence
\[
 z=(X^\ell-\lambda)(X^{r+1}-1)^\eta\bmod(X^n-1)
\]
lies in \(C\) and has weight at most \(2(\eta+1)\).
At any \(\alpha\in\mu_{r+1}\) with \(\alpha^p\ne\lambda\),
the product has multiplicity \(\eta<p\), whereas \(X^n-1\)
has multiplicity \(p\). Thus \(z\ne0\), and again \(r=2\)
and \(d=6\). Now \(p\ne3\) and \(n=3p\).
In both cases \(n\le3q\).
\end{proof}

\section{Fourier Minors for the Construction with \texorpdfstring{\(d=5\)}{d = 5}}\label{app:four}

We prove the nonvanishing of the Fourier minors used in the
\hyperlink{use.four}{proof of Theorem~\ref*{thm:allfive}(i)}.
Let \(s>1\) be an integer whose prime divisors are all
congruent to \(1\) modulo \(3\). Fix a primitive complex \(s\)th root of unity
\(\zeta\) and \(\theta\in\mathbb Z_s\) with \(\theta^2+\theta+1=0\).
Put \(K=\{1,\theta,\theta^2\}\) and \(T=\{0\}\cup K\).
For every prime \(p_1\mid s\), we have \(p_1\ge7\) and
\(\ord_{p_1}(\theta)=3\), since \(\theta^3=1\) and
\(\theta\equiv1\pmod{p_1}\) would imply \(p_1\mid3\).
Thus distinct elements of \(T\) differ by a unit modulo \(s\).

We first show how to match the terms of opposite signs in
a vanishing \(4\times4\) minor by their exponents.

\begin{lemma}\label{lem:shortsum}
\pdfbookmark[2]{Lemma \thelemma. Vanishing sums}{nav-lem:shortsum}
Let \(c_j\in\mathbb Z\), \(j\in\mathbb Z_s\), satisfy
\[
 \sum_j c_j\zeta^j=0,\qquad \sum_j c_j=0,\qquad\text{and}\qquad
 \sum_j|c_j|\le24.
\]
If \(c_{\theta j}=c_j\) for every \(j\), then \(c_j=0\)
for every \(j\).
\end{lemma}
\begin{proof}
Count signed terms with multiplicity. There are equally many
of each sign, at most twelve of each. We separate the prime
powers in decreasing order of the primes.

Initially we have one vanishing sum of \(s\)th roots.
Write the product of the remaining prime powers as \(PM\),
where \(P=p_1^k\) is the full power of the largest remaining
prime \(p_1\). Fix primitive roots \(\xi_P,\xi_M\) of orders \(P,M\).
Each \(PM\)th root is uniquely of the form \(\xi_P^i\xi_M^j\)
with \(0\le i<P\) and \(0\le j<M\).
Write each current sum as \(\sum_{i=0}^{P-1}B_i\xi_P^i=0\),
where \(B_i\) is a signed sum of powers of \(\xi_M\).
Since \([\mathbb Q(\xi_P,\xi_M):\mathbb Q(\xi_M)]=\varphi(PM)/\varphi(M)
=\varphi(P)\), the polynomial \(\sum_i B_iX^i\) is divisible
by \(\Phi_P(X)=\sum_{h=0}^{p_1-1}X^{hP/p_1}\).
The quotient has degree less than \(P/p_1\) if nonzero, so
\[
 B_i=B_{i+P/p_1}=\cdots=B_{i+(p_1-1)P/p_1}
 \qquad\text{for }0\le i<P/p_1.
\]
Call each such list a block. If all \(B_i\) vanish and \(M>1\),
we repeat the argument on each nonempty sum \(B_i\) of
\(M\)th roots, keeping the earlier indices separate.
This partitions the original terms without changing their signs.

Suppose \(p_1\ge13\) and some block has nonzero value.
It is the only such block across all current sums since
\(2p_1>24\). At least \(2p_1-24\) of its entries consist of a
single term, since each other entry uses at least two.
These single terms are equal and thus have the same sign
because \(M\) is odd. Hence \(2p_1-24\le12\), forcing \(p_1=13\).

Now \(M\) is a power of \(7\), possibly \(1\).
The sum of all the \(B_i\) at this stage is \(\pm13\xi_M^j\)
for some \(j\), since the nonzero block has a single-term entry.
Reducing modulo \(7\) with \(\xi_M\mapsto1\) is well defined on
\(\mathbb Z[\xi_M]\), since \(\Phi_M(1)=7\) for \(M>1\) and
\(\xi_M=1\) for \(M=1\). Under this reduction,
\(0=\sum_j c_j\equiv\pm13\pmod7\), a contradiction.
Thus all \(B_i\) vanish whenever \(p_1\ge13\).

If \(7\nmid s\), all indices are now fixed, so \(c_j=0\)
for each \(j\). Otherwise the last stage has \(p_1=7\) and \(M=1\).
Successive roots in each block differ by a factor of order
seven, so \(c_j\) is constant on each coset of the subgroup
\(H\) of order seven in \(\mathbb Z_s\). A nonzero relation
would consist of two cosets with coefficients \(1\) and
\(-1\), since each sign occurs at most twelve times and
the counts agree. Since \(c_{\theta j}=c_j\), multiplication
by \(\theta\) preserves each coset. But \(\theta(u+H)=u+H\)
implies \((\theta-1)u\in H\) and hence \(u\in H\), since
\(\theta-1\) is a unit. Both cosets would equal \(H\),
a contradiction.
\end{proof}

\begin{lemma}\label{lem:four}
\pdfbookmark[2]{Lemma \thelemma. Nonvanishing of Fourier minors}{nav-lem:four}
Any four columns of \((\zeta^{ij})_{i\in T,\,0\le j<s}\)
are linearly independent over \(\mathbb C\).
\end{lemma}
\begin{proof}
Suppose the minor on distinct columns \(x_0,x_1,x_2,x_3\)
vanishes. Its expansion has terms
\(\operatorname{sgn}(\pi)\zeta^{E(\pi)}\), where
\(E(\pi)=\sum_{i=0}^3t_ix_i\) and
\(\pi=(t_0,t_1,t_2,t_3)\) permutes \((0,1,\theta,\theta^2)\).
Let \(c_j\) be the signed count of terms with exponent \(j\)
modulo \(s\). Then \(\sum_jc_j=0\) and \(\sum_j|c_j|\le24\).
Multiplication by \(\theta\) cycles the three nonzero labels
and preserves signs, so \(c_{\theta j}=c_j\).
By \cref{lem:shortsum}, the even and odd permutations have
identical multisets of exponents modulo \(s\).
Yet a transposition changes an exponent by
\(\pm(t_i-t_j)(x_i-x_j)\ne0\) modulo \(s\), since
\(t_i-t_j\) is a unit.

Choose the smallest prime \(p_1\mid s\) for which the four
indices are not all congruent modulo \(P=p_1^{v_{p_1}(s)}\).
Such a prime exists by the Chinese remainder theorem.
The two multisets also agree modulo \(P\).

If all four indices are distinct modulo \(P\), this agreement
implies \(\det(\xi_P^{t_i x_j})_{i,j=0}^3=0\) for a primitive
\(P\)th root \(\xi_P\). But the least nonnegative representatives
\(t_i\) modulo \(P\) are distinct modulo \(p_1\) and \(p_1\ge7\), so
\[
 p_1\nmid\frac{\prod_{0\le i<j\le3}(t_j-t_i)}{1!\,2!\,3!}.
\]
Hence the determinant is nonzero by \cite[Lemma~11]{ACM12}
(see also \cite[Lemma~2]{OSW12}), a contradiction.

Suppose \(x_0,x_1,x_2,x_3\) occupy exactly two residue classes
modulo \(P\), represented by \(x\) and \(y\). Choose \(x\) so that
\(I=\{i:x_i\equiv x\pmod P\}\) has size one or two. Since the
labels sum to zero,
\(E(\pi)\equiv(x-y)\sum_{i\in I}t_i\pmod P\).
The six sums of two distinct labels form \(K\cup(-K)\)
and are distinct modulo \(p_1\) since \(K\) has order three.
For either size of \(I\), different label sets on \(I\) thus
have sums differing by a unit modulo \(P\). As \(x\ne y\)
modulo \(P\), the exponent determines the label set on \(I\).
Two permutations of opposite parity with the same exponent
modulo \(s\) must therefore differ by an odd permutation
preserving both classes. For class sizes \(1,3\) or \(2,2\),
this can only be a transposition, which changes the exponent
modulo \(s\), a contradiction.

It remains to consider three classes. Relabel the columns
so that \(x_0\equiv x_1\pmod P\), and put \(U=x_2-x_0\)
and \(V=x_3-x_0\) modulo \(P\). Then \(U,V\) are distinct
and nonzero, and \(E(\pi)\equiv t_2U+t_3V\pmod P\).
Each ordered pair of distinct labels \(t_2,t_3\) occurs
in exactly one even permutation.

We claim that \(E(\pi)\) takes at least six values modulo \(P\)
on the twelve even permutations. When one of \(t_2,t_3\) is
zero, the residues run through \(KU\) and \(KV\).
Each orbit has size three since distinct elements of \(K\)
differ by a unit. If the orbits are disjoint, the claim follows.
Otherwise \(KU=KV\), so \(U=\theta^iV\) for \(i=1\) or \(2\).
For \((t_2,t_3)=(1,\theta^{-i})\), we have
\(E(\pi)\equiv(\theta^i+\theta^{-i})V\equiv-V\pmod P\).
Scaling both labels by elements of \(K\), we obtain all of
\(-KV\), which is disjoint from \(KV\) since each \(1+\theta^j\)
is a unit modulo \(P\).

Thus some residue modulo \(P\) occurs for exactly one or two even
permutations. Since \(x_0\equiv x_1\pmod P\), interchanging
\(t_0\) and \(t_1\) maps these permutations bijectively onto the
odd permutations with the same residue. As \(P\mid s\), the
exponent multisets modulo \(s\) remain equal on this residue
class. If only one even permutation had this residue, the
transposition would preserve its exponent modulo \(s\), a
contradiction. Let \((t_i)\) and \((t_i')\) be the two even
permutations. Equating the sums of their exponents modulo \(s\)
before and after the transposition, we obtain
\[
 (x_0-x_1)(t_0+t_0'-t_1-t_1')\equiv0\pmod s.
\]
Since \(x_0\ne x_1\) modulo \(s\), choose a prime \(p_2\)
dividing \(s/\gcd(s,x_0-x_1)>1\). After cancellation, we have
\(t_0+t_0'\equiv t_1+t_1'\pmod{p_2}\).
For every prime \(w\mid s\) with \(w\le p_1\), the choice of
\(p_1\) and \(x_0\equiv x_1\pmod P\) imply
\(w^{v_w(s)}\mid x_0-x_1\). Thus \(p_2>p_1\), so \(p_2\ge13\).

Modulo \(p_2\), the sum of two labels determines the unordered
pair even with repetitions. Indeed, the six sums of distinct
labels form \(K\cup(-K)\) and have cubes \(\pm1\).
The four additional sums \(0,2,2\theta,2\theta^2\) are distinct
and have cubes \(0\) or \(8\), neither of which is \(\pm1\)
modulo \(p_2\). As \(t_0\ne t_1\), the first two labels must
therefore be interchanged. Since both permutations are even,
the last two labels must also be interchanged. Their exponents
then differ by \((t_2-t_3)(U-V)\ne0\) modulo \(P\),
contradicting the choice of the residue.
\end{proof}

 \section*{Acknowledgment}
In preparing this manuscript, the authors used OpenAI’s ChatGPT (GPT-6, GPT-6.2, GPT-6.3 Astra) for exploratory discussions of mathematical questions and for assistance in checking some of the proofs and refining the exposition. The authors independently verified the mathematical content and take full responsibility for the manuscript.

\hypersetup{urlcolor=black}


\begin{thebibliography}{99}

\bibitem{Gopalan12}
P. Gopalan, C. Huang, H. Simitci, and S. Yekhanin, ``\href{https://doi.org/10.1109/TIT.2012.2208937}{On the locality of codeword symbols},'' \emph{IEEE Trans. Inf. Theory}, vol.~58, no.~11, pp.~6925--6934, 2012.

\bibitem{LXY19}
Y. Luo, C. Xing, and C. Yuan, ``\href{https://doi.org/10.1109/TIT.2018.2854717}{Optimal locally repairable codes of distance 3 and 4 via cyclic codes},'' \emph{IEEE Trans. Inf. Theory}, vol.~65, no.~2, pp.~1048--1053, 2019.

\bibitem{GXY19}
V. Guruswami, C. Xing, and C. Yuan, ``\href{https://doi.org/10.1109/TIT.2019.2891765}{How long can optimal locally repairable codes be?}'' \emph{IEEE Trans. Inf. Theory}, vol.~65, no.~6, pp.~3662--3670, 2019.

\bibitem{XY19}
C. Xing and C. Yuan, ``\href{https://doi.org/10.4230/LIPIcs.ICALP.2019.98}{Construction of optimal locally recoverable codes and connection with hypergraph},'' in \emph{Proc. 46th Int. Colloq. Automata, Languages, and Programming (ICALP)}, LIPIcs, vol.~132, 2019, pp.~98:1--98:13.

\bibitem{LWXY24}
S. Liu, T.-Y. Wu, C. Xing, and C. Yuan, ``\href{https://doi.org/10.1109/TCOMM.2023.3307142}{On lengths of Singleton-optimal locally repairable codes},'' \emph{IEEE Trans. Commun.}, vol.~72, no.~1, pp.~3--12, 2024.

\bibitem{TamoBarg14}
I. Tamo and A. Barg, ``\href{https://doi.org/10.1109/TIT.2014.2321280}{A family of optimal locally recoverable codes},'' \emph{IEEE Trans. Inf. Theory}, vol.~60, no.~8, pp.~4661--4676, 2014.

\bibitem{JMX20}
L. Jin, L. Ma, and C. Xing, ``\href{https://doi.org/10.1109/TIT.2019.2946637}{Construction of optimal locally repairable codes via automorphism groups of rational function fields},'' \emph{IEEE Trans. Inf. Theory}, vol.~66, no.~1, pp.~210--221, 2020.

\bibitem{LMX19}
X. Li, L. Ma, and C. Xing, ``\href{https://doi.org/10.1109/TIT.2018.2844216}{Optimal locally repairable codes via elliptic curves},'' \emph{IEEE Trans. Inf. Theory}, vol.~65, no.~1, pp.~108--117, 2019.

\bibitem{MX23}
L. Ma and C. Xing, ``\href{https://doi.org/10.1016/j.jcta.2022.105686}{The group structures of automorphism groups of elliptic curves over finite fields and their applications to optimal locally repairable codes},'' \emph{J. Combin. Theory Ser. A}, vol.~193, Art. no.~105686, 2023.

\bibitem{Jin19}
L. Jin, ``\href{https://doi.org/10.1109/TIT.2019.2901492}{Explicit construction of optimal locally recoverable codes of distance 5 and 6 via binary constant weight codes},'' \emph{IEEE Trans. Inf. Theory}, vol.~65, no.~8, pp.~4658--4663, 2019.

\bibitem{CMST20}
H. Cai, Y. Miao, M. Schwartz, and X. Tang, ``\href{https://doi.org/10.1109/TIT.2020.2977647}{On optimal locally repairable codes with super-linear length},'' \emph{IEEE Trans. Inf. Theory}, vol.~66, no.~8, pp.~4853--4868, 2020.

\bibitem{MQW26}
L. Ma, Y. Qi, and Y. Wang, ``Optimal \((r,\delta)\)-locally repairable codes of quadratic length from Kummer extensions,'' arXiv preprint 2612.03075, 2026.

\bibitem{CFXHF21}
B. Chen, W. Fang, S.-T. Xia, J. Hao, and F.-W. Fu, ``\href{https://doi.org/10.1109/TIT.2020.3036279}{Improved bounds and Singleton-optimal constructions of locally repairable codes with minimum distance 5 and 6},'' \emph{IEEE Trans. Inf. Theory}, vol.~67, no.~1, pp.~217--231, 2021.

\bibitem{FTFCX24}
W. Fang, R. Tao, F.-W. Fu, B. Chen, and S.-T. Xia, ``\href{https://doi.org/10.1109/TIT.2024.3448265}{Bounds and constructions of Singleton-optimal locally repairable codes with small localities},'' \emph{IEEE Trans. Inf. Theory}, vol.~70, no.~10, pp.~6842--6856, 2024.

\bibitem{XL26}
Y. Xiong and J. Lu, ``The constructions of Singleton-optimal locally repairable codes with minimum distance 6 and locality 3,'' arXiv preprint 2602.21494, 2026.

\bibitem{IZ26}
F. Ihringer and Y. Zhou, ``\href{https://doi.org/10.1016/j.jcta.2026.106257}{On the construction of large local arcs},'' \emph{J. Combin. Theory Ser. A}, vol.~226, Art. no.~106257, 2027.

\bibitem{TBGC16}
I. Tamo, A. Barg, S. Goparaju, and A.~R. Calderbank, ``\href{https://doi.org/10.1504/IJICOT.2016.079496}{Cyclic LRC codes, binary LRC codes, and upper bounds on the distance of cyclic codes},'' \emph{Int. J. Inf. Coding Theory}, vol.~3, no.~4, pp.~345--364, 2016.

\bibitem{CXHF18}
B. Chen, S.-T. Xia, J. Hao, and F.-W. Fu, ``\href{https://doi.org/10.1109/TIT.2017.2761120}{Constructions of optimal cyclic $(r,\delta)$ locally repairable codes},'' \emph{IEEE Trans. Inf. Theory}, vol.~64, no.~4, pp.~2499--2511, 2018.

\bibitem{QZF21}
J. Qiu, D. Zheng, and F.-W. Fu, ``\href{https://doi.org/10.1109/TIT.2020.3043759}{New constructions of optimal cyclic $(r,\delta)$ locally repairable codes from their zeros},'' \emph{IEEE Trans. Inf. Theory}, vol.~67, no.~3, pp.~1596--1608, 2021.

\bibitem{CFXF19}
B. Chen, W. Fang, S.-T. Xia, and F.-W. Fu, ``\href{https://doi.org/10.1109/TCOMM.2019.2916085}{Constructions of optimal $(r,\delta)$ locally repairable codes via constacyclic codes},'' \emph{IEEE Trans. Commun.}, vol.~67, no.~8, pp.~5253--5263, 2019.

\bibitem{FF20}
W. Fang and F.-W. Fu, ``\href{https://doi.org/10.1016/j.ffa.2020.101650}{Optimal cyclic $(r,\delta)$ locally repairable codes with unbounded length},'' \emph{Finite Fields Appl.}, vol.~63, Art. no.~101650, 2020.

\bibitem{TZ22}
F. Tian and S. Zhu, ``\href{https://doi.org/10.1016/j.disc.2022.112978}{Optimal cyclic locally repairable codes with unbounded length from their zeros},'' \emph{Discrete Math.}, vol.~345, no.~9, Art. no.~112978, 2022.

\bibitem{QZ20}
J. Qian and L. Zhang, ``\href{https://doi.org/10.1109/TIT.2019.2942304}{New optimal cyclic locally recoverable codes of length $n=2(q+1)$},'' \emph{IEEE Trans. Inf. Theory}, vol.~66, no.~1, pp.~233--239, 2020.

\bibitem{MZZ26}
S. Mesnager, Y. Zhang, and D. Zheng, ``\href{https://doi.org/10.1007/s10623-026-01968-x}{New constructions of LRCs and qLRCs with good parameters from cyclic codes},'' \emph{Des. Codes Cryptogr.}, vol.~94, no.~11, Art. no.~219, 2026.

\bibitem{ZK26}
R. Zengin and M.~E. K\"oro\u{g}lu, ``\href{https://doi.org/10.1007/s40314-026-03898-9}{Two classes of locally recoverable codes from cyclic codes with low locality},'' \emph{Comput. Appl. Math.}, vol.~46, no.~2, Art. no.~50, 2027.

\bibitem{FFCX23}
W. Fang, F.-W. Fu, B. Chen, and S.-T. Xia, ``\href{https://doi.org/10.1016/j.ffa.2023.102273}{Singleton-optimal LRCs and perfect LRCs via cyclic and constacyclic codes},'' \emph{Finite Fields Appl.}, vol.~91, Art. no.~102273, 2023.

\bibitem{CS23}
H. Cai and M. Schwartz, ``\href{https://doi.org/10.1109/TIT.2022.3225953}{A bound on the minimal field size of LRCs, and cyclic MR codes that attain it},'' \emph{IEEE Trans. Inf. Theory}, vol.~69, no.~4, pp.~2240--2260, 2023.

\bibitem{Hao20}
J. Hao, S.-T. Xia, K.~W. Shum, B. Chen, F.-W. Fu, and Y. Yang, ``\href{https://doi.org/10.1109/TIT.2020.3021707}{Bounds and constructions of locally repairable codes: Parity-check matrix approach},'' \emph{IEEE Trans. Inf. Theory}, vol.~66, no.~12, pp.~7465--7474, 2020.

\bibitem{LS01}
S. Ling and P. Sol\'e, ``\href{https://doi.org/10.1109/18.959257}{On the algebraic structure of quasi-cyclic codes I: Finite fields},'' \emph{IEEE Trans. Inf. Theory}, vol.~47, no.~7, pp.~2751--2760, 2001.

\bibitem{LCLL26}
G. Luo, X. Cao, S. Li, and Y. Li, ``On the maximum length of cyclic MDS codes,'' arXiv preprint 2610.29810v1, 2026.

\bibitem{KR14}
J.~P. Keating and Z. Rudnick, ``\href{https://doi.org/10.1093/imrn/rns220}{The variance of the number of prime polynomials in short intervals and in residue classes},'' \emph{Int. Math. Res. Not. IMRN}, vol.~2014, no.~1, pp.~259--288, 2014.

\bibitem{DWLY21}
H.~Q. Dinh, X. Wang, H. Liu, and W. Yamaka, ``\href{https://doi.org/10.1016/j.ffa.2020.101794}{Hamming distances of constacyclic codes of length \(3p^s\) and optimal codes with respect to the Griesmer and Singleton bounds},'' \emph{Finite Fields Appl.}, vol.~70, Art. no.~101794, 2021.

\bibitem{PD91}
J.~P. Pedersen and C. Dahl, ``\href{https://doi.org/10.1109/18.75254}{Classification of pseudo-cyclic MDS codes},'' \emph{IEEE Trans. Inf. Theory}, vol.~37, no.~2, pp.~365--370, 1991.

\bibitem{Zeh83}
E. Zehendner, ``A non-existence theorem for cyclic MDS-codes,'' \emph{Atti Sem. Mat. Fis. Univ. Modena}, vol.~32, pp.~203--205, 1983.

\bibitem{ACM12}
B. Alexeev, J. Cahill, and D.~G. Mixon, ``\href{https://doi.org/10.1007/s00041-012-9235-4}{Full spark frames},'' \emph{J. Fourier Anal. Appl.}, vol.~18, no.~6, pp.~1167--1194, 2012.

\bibitem{OSW12}
B. Osgood, A. Siripuram, and W. Wu, ``\href{https://doi.org/10.1109/TIT.2012.2193871}{Discrete sampling and interpolation: Universal sampling sets for discrete bandlimited spaces},'' \emph{IEEE Trans. Inf. Theory}, vol.~58, no.~7, pp.~4176--4200, 2012.

\end{thebibliography}
\end{document}